\documentclass[11pt,a4paper]{article}

\usepackage[margin=1in]{geometry}
\usepackage{graphicx}
\usepackage{amsmath,amssymb,mathtools}
\usepackage{array}
\usepackage{xcolor}
\usepackage[linktoc=page,bookmarks=false,colorlinks=true]{hyperref}
\usepackage{fontawesome5}
\usepackage[sort&compress,numbers,merge]{natbib}
\usepackage[normalem]{ulem}


\definecolor{zima_blue}{HTML}{1393C1}
\hypersetup{
    linkcolor=zima_blue,
    filecolor=zima_blue,
    urlcolor=zima_blue,
    citecolor=zima_blue,
}

\newcommand{\be}{\begin{equation}}
\newcommand{\ee}{\end{equation}}
\newcommand{\bea}{\begin{equation}\begin{aligned}}
\newcommand{\eea}{\end{aligned}\end{equation}}
\newcommand{\td}{{\rm d}}

\begin{document}

\begin{flushright}
\footnotesize
\end{flushright}

\begin{center}

{\LARGE \bf Linear Perturbation Theory for Cosmological\\[0.2cm] First-Order Phase Transitions}

\medskip
\bigskip\color{black}\vspace{0.5cm}

\renewcommand{\thefootnote}{\textcolor{zima_blue}{\fnsymbol{footnote}}}

{\large Yann Gouttenoire$^{1}$\footnote{\texttt{yann.gouttenoire@iap.fr}}, Marek Lewicki$^{2,3}$\footnote{\texttt{marek.lewicki@fuw.edu.pl}}, Piotr Toczek$^{3}$\footnote{\texttt{piotr.toczek@fuw.edu.pl}}, Ville Vaskonen$^{4}$\footnote{\texttt{ville.vaskonen@kbfi.ee}}}

\renewcommand{\thefootnote}{\arabic{footnote}}
\setcounter{footnote}{0}

\vspace{0.3cm}

{\it \small $^{1}$ Institut d'Astrophysique de Paris (IAP), CNRS, Sorbonne Universit\'e, FR-75014, France}

{\it \small $^{2}$ International Institute for Particle Astrophysics of the Polish Academy of Sciences, \\ ul. Rektorska 4, 00-614, Warsaw, Poland}

{\it \small $^{3}$ Faculty of Physics, University of Warsaw, ul. Pasteura 5, 02-093 Warsaw, Poland}

{\it \small $^{4}$ Keemilise ja bioloogilise f\"u\"usika instituut, R\"avala pst. 10, 10143 Tallinn, Estonia}

\end{center}

\bigskip

\centerline{\bf Abstract}
\begin{quote}
\noindent
We develop linear cosmological perturbation theory for slow first-order phase transitions, in which the randomness of bubble nucleation sources the density and metric perturbations. We average the linearised Einstein and energy-momentum conservation equations over comoving spherical volumes and solve them for each nucleation history. The walls carry energy across the boundary of these volumes, a contribution that earlier semi-analytical calculations left out. After the walls collide, we bracket their evolution between free streaming and instant thermalisation. We reconstruct the curvature power spectrum as a broken power law and compute the abundance of primordial black holes, comparing each nucleation history, at the scale where its compaction peaks, with a threshold set by the shape of its profile.
\end{quote}

\vspace*{5pt} \noindent \textit{Code}: The {\tt deltaPT\,3.0} code to compute cosmological perturbations generated during strongly supercooled first-order phase transitions \href{https://github.com/Ptoczek/deltaPT3.0}{\faGithub\;deltaPT\,3.0}.

\newpage
\noindent\makebox[\linewidth]{\rule{\textwidth}{1pt}}
\setcounter{tocdepth}{2}
\tableofcontents
\noindent\makebox[\linewidth]{\rule{\textwidth}{1pt}}
\newpage

\section{Introduction}
\label{sec:intro}

Cosmological first-order phase transitions proceed through the nucleation of bubbles of the true vacuum, which expand, collide and release their latent heat into the plasma~\cite{Guth:1981uk,Turner:1992tz}. If the transition is strongly supercooled, the vacuum energy comes to dominate the energy density, driving a short period of thermal inflation~\cite{Guth:1980zm,Guth:1981uk}. The plasma is then too diluted to prevent the bubble walls from accelerating, and they run away, approaching the speed of light~\cite{Bodeker:2009qy,Bodeker:2017cim,Ellis:2018mja,Ellis:2019oqb,Gouttenoire:2021kjv,Lewicki:2022nba}. Most of the released energy is carried by the bubble walls and redshifts as radiation once the bubbles have merged~\cite{Ellis:2019oqb,Lewicki:2023ioy,Gouttenoire:2023naa}.

We take the nucleation rate per unit physical volume to be
\be \label{eq:Gamma}
    \Gamma(t) = H_\star^4\,e^{\beta t}\,,
\ee
where $H_\star$ is the Hubble rate at $t=0$, when one bubble nucleates per Hubble volume and Hubble time, and time is measured in units of $H_\star^{-1}$. We focus on slow transitions, with $\beta/H_\star \lesssim 10$, for which the transition can take a significant fraction of a Hubble time.

Supercooled transitions are strong sources of gravitational waves (GWs), from the bubble walls and from the plasma motion they induce~\cite{Kosowsky:1992vn,Caprini:2009fx,Konstandin:2017sat,Cutting:2018tjt,Jinno:2019jhi,Lewicki:2022pdb,Caprini:2024gyk,Correia:2025qif,Lewicki:2025hxg}. They provide one of the leading explanations~\cite{NANOGrav:2023hvm,EPTA:2023xxk,Bringmann:2023opz,Madge:2023dxc,Fujikura:2023lkn,Addazi:2023jvg,Figueroa:2023zhu,Salvio:2023blb,Gouttenoire:2023bqy,Ellis:2023oxs,Winkler:2024olr,Conaci:2024tlc,Lewicki:2024ghw,Ghoshal:2025dmi,Balan:2025uke,Bringmann:2026xcx,Puchades-Ibanez:2026ksh} of the nanohertz gravitational wave background observed by pulsar timing arrays~\cite{NANOGrav:2023gor,EPTA:2023fyk,Reardon:2023gzh,Xu:2023wog}, although this interpretation is subject to constraints from percolation, nucleosynthesis and dark matter searches~\cite{Kierkla:2025vwp, Athron:2023mer,Elahi:2026ldn,Gouttenoire:2025wxc}.

A slow transition generates inhomogeneities on scales comparable to the Hubble radius at percolation. The stochastic nature of bubble nucleation induces spatial fluctuations in the transition dynamics, which source cosmological perturbations. This is the mechanism by which delayed vacuum decay forms primordial black holes
(PBHs)~\cite{Liu:2021svg,Hashino:2021qoq,Kawana:2022olo,Gouttenoire:2023naa,Lewicki:2023ioy,Baldes:2023rqv,Salvio:2023ynn,Gouttenoire:2023bqy,Gouttenoire:2023pxh,Conaci:2024tlc,Flores:2024lng,Balaji:2024rvo,Lewicki:2024ghw,Kanemura:2024pae,Cai:2024nln,Goncalves:2024vkj,Banerjee:2024cwv,Lewicki:2024sfw,Hashino:2025fse,Ghoshal:2025dmi,Kierkla:2025vwp,Ning:2026nfs,Ai:2026zrs,Banerjee:2026tgr,Ghosh:2026gmp}, alongside bubble collisions~\cite{Hawking:1982ga,Jung:2021mku}, particle trapping~\cite{Baker:2021nyl,Kawana:2021tde,Lewicki:2023mik} and inverted bubbles~\cite{Murai:2025hse}, in a line of work going back to the 1980s~\cite{Sato:1981bf,Kodama:1981gu,Hawking:1982ga,Kodama:1982sf,Hsu:1990fg,Banerjee:2025qji}. The fluctuations source curvature perturbations~\cite{Sasaki:1982fi,Liu:2022lvz,Elor:2023xbz,Cai:2024nln,Greene:2026gnw,Ho:2026xas}, as well as isocurvature perturbations if the transition reheats into a dark sector~\cite{Buckley:2024nen,Ho:2026xas}. Regions where the perturbations are sufficiently large collapse into PBHs~\cite{Carr:1975qj,Carr:2020gox,Carr:2026hot}. The perturbations also induce GWs at second order~\cite{Matarrese:1992rp,Matarrese:1997ay,Acquaviva:2002ud,Ananda:2006af,Baumann:2007zm,Kohri:2018awv,Espinosa:2018eve,Inomata:2019yww,Domenech:2021ztg}, as computed for first-order phase transitions in Refs.~\cite{Lewicki:2024ghw,Sui:2025epg,Franciolini:2025ztf,Wang:2026zvz,Li:2026hef}. The induced GWs scale as the square of the power spectrum, while PBHs probe the far tail of the distribution~\cite{Saito:2008jc}.

Converting a nucleation history into cosmological perturbations is technically challenging. Most estimates compare the local and global completion times of the transition~\cite{Liu:2022lvz,Elor:2023xbz,Gouttenoire:2023naa,Cai:2024nln,Greene:2026gnw}, or estimate the density contrast from the local false-vacuum fraction and evaluate it at horizon re-entry~\cite{Lewicki:2024ghw,Lewicki:2024sfw}. Both approaches effectively treat each patch as a separate universe, even though the relevant modes are not necessarily well outside the horizon. Reference~\cite{Franciolini:2025ztf} showed that a covariant treatment reduces both the induced GW signal and the PBH abundance. This has been followed by gauge-invariant formalisms~\cite{Wang:2026zvz} and a lattice simulation with linear metric perturbations~\cite{Li:2026hef}. What is still missing is a treatment that incorporates the full stress-energy tensor of the bubble walls into the Einstein equations, including their momentum density and anisotropic stress, and follows its evolution for each nucleation history.

\begin{figure}
\centering
\includegraphics[width=\textwidth]{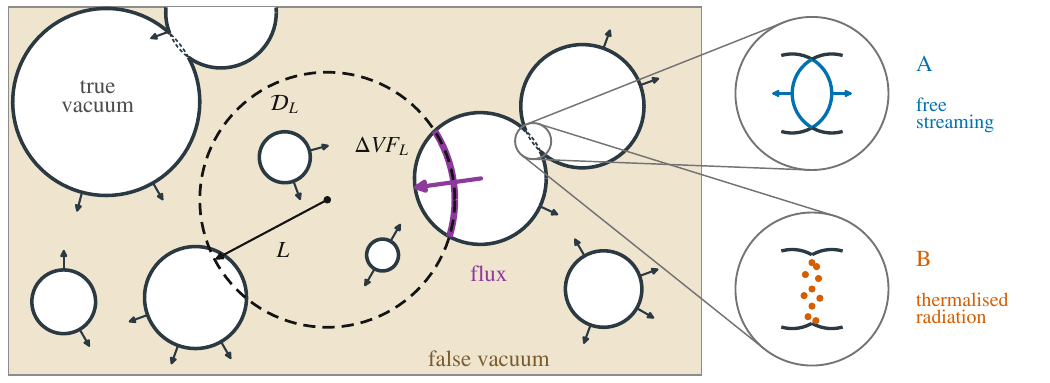}
\caption{Sources of the perturbations of one comoving ball. Bubbles of true vacuum (white) nucleate in the false vacuum (beige), expand and collide, and their walls (black, dashed where they overlap) carry the released vacuum energy. The ball $\mathcal D_L$ of radius $L$ (dashed circle) is perturbed by the vacuum energy it still holds, $\Delta V F_L$ of Eq.~\eqref{eq:rhocomp}, and by the energy and momentum that walls carry across its boundary (purple), Eq.~\eqref{eq:sources}. The two circles show a magnified view of a collision. Its fragments keep free streaming in scenario~A or thermalise into radiation in scenario~B, the two closures of the linearised Einstein equations for $\delta^{(C)}$, $\mathcal R$, $\Phi$ and $\Psi$ (Sec.~\ref{sec:wall_closures}).}
\label{fig:big_picture}
\end{figure}

This paper provides such a treatment, generalising Ref.~\cite{Lewicki:2024ghw}, and makes the code publicly available as {\tt deltaPT\,3.0}~\cite{deltaPT3}. Section~\ref{sec:system} coarse-grains the bubble stress-energy over comoving balls (Fig.~\ref{fig:big_picture}), Sec.~\ref{sec:perturbations} derives the linearised Einstein equations in Newtonian gauge~\cite{Bardeen:1980kt,Kodama:1984ziu,Mukhanov:1990me,Ma:1995ey,Malik:2008im}, and Sec.~\ref{sec:nucleation} describes the statistics of nucleation histories. Section~\ref{sec:PR_spectrum} fits the curvature power spectrum, and Sec.~\ref{sec:pbh_abundance} computes the PBH abundance. A companion Letter~\cite{Gouttenoire:2026yyy} presents the resulting PBH abundance and compares it with the calculation without the wall terms. Here we give the derivation, the nucleation statistics, the curvature power spectrum and the full treatment of the collapse criterion and its uncertainties.

Two results stand out. First, we derive in closed form the energy density, velocity and anisotropic stress sourced by the bubble walls for each nucleation history, including the energy and momentum flux across the boundaries of comoving patches. After collisions, however, the momentum density inferred from the bubble geometry no longer satisfies the Euler equation, as the collided fragments free-stream and develop anisotropic stress. We therefore bracket the dynamics using two limiting prescriptions for the evolution of the collided fragments: continued free streaming and instantaneous thermalisation. Second, each nucleation history has its own characteristic collapse scale, set by the maximum of its compaction profile, and its own profile-dependent collapse threshold. Accounting for this history dependence changes the PBH abundance by orders of magnitude at the faster transition rates.

We work in conformal time $\eta$, with $\mathcal{H}\equiv a'/a$, $'\equiv{\rm d}/{\rm d}\eta$ and metric $\td s^2 = -a^2 \td \eta^2 + a^2 \td \vec{x}^2$. Table~\ref{tab:notation} lists recurring symbols.

\section{Bubble ensembles as a coarse-grained fluid}
\label{sec:system}

In this section, we derive an effective fluid description of the system of bubbles at a given nucleation history. In a general picture, such a system consists of $N$ bubbles, each described by its nucleation time $\eta_j$ and the position $\vec x_j$ at which it nucleates.\footnote{Since the bulk motion of the bubbles relative to the comoving fluid is negligible compared with their expansion, we take their centres to remain at their nucleation positions.} We compute the full energy-momentum tensor generated by the bubble ensemble and decompose it as an imperfect fluid.

\subsection{Bubbles as an imperfect fluid}

We develop a framework to study the coupled evolution of bubbles and gravity at linear order in perturbation theory. To describe the bubble ensemble as an effective imperfect fluid, we first construct its stress-energy tensor and decompose it into the corresponding fluid variables: energy density, pressure, velocity, and anisotropic stress.

\paragraph{Thin-wall bubbles.} We model the bubble profiles in the thin-wall approximation~\cite{Coleman:1977py,Linde:1981zj,Darme:2017wvu,Ellis:2019oqb,Ellis:2020nnr,Maeso:2021xvl,Lewicki:2022nba}. Although this approximation does not accurately describe the tunnelling-field profile at nucleation, the thin-wall regime is reached quickly as the bubbles expand~\cite{Ellis:2019oqb}. The bubble surface is thus treated as a thin membrane with tension $\sigma$, separating the two vacua with a pressure difference $\Delta V = V_{\rm false} - V_{\rm true} > 0$. We consider strongly supercooled transitions, for which the vacuum energy density dominates over the radiation energy density of the thermal bath at the onset of the transition. The strength of the transition is quantified by $\alpha = \Delta V/\rho_R \gg 1$. In the thin wall approximation the Lagrangian for a bubble of comoving radius $R$ is
\be \label{eq:L_thin_wall}
    \mathcal L = -4\pi \frac{\sigma}{\gamma} (a R)^2 + \frac{4\pi}{3} \Delta V (a R)^3 \,,
\ee
where $\gamma = 1 /\sqrt{1-R'^2}$ is the wall Lorentz factor.

For $N$ such bubbles nucleated at $\vec{x}_j$ the stress-energy tensor is (see Appendix~\ref{app:Tbubble} and Refs.~\cite{Megevand:2023nin, Megevand:2025bip})
\be \label{eq:Tbub}
	T_\mu^{\,\nu}(\vec{x}) = -\Delta V \delta_\mu^\nu \prod_{j=1}^N \Theta(|\vec{x}-\vec{x}_j|-R_j) - \sum_{j=1}^N \frac{\sigma}{a \gamma_j} (\delta_\mu^\nu - n_\mu^{(j)} n_{(j)}^\nu) \delta(R_j-|\vec{x}-\vec{x}_j|) \,, 
\ee
where $R_j = R(\eta;\eta_j)$ is the comoving radius of the bubble nucleated at $\eta_j$, $\gamma_j$ its Lorentz factor, and
\be \label{eq:normal_j}
	n_{(j)}^\mu = \frac{\gamma_j}{a} \left(R'_j, \hat n_j\right) \,, \qquad n^{(j)}_\mu = a \gamma_j \left(-R'_j, \hat n_j\right) \,, \qquad \hat n_j = \frac{\vec{x}-\vec{x}_j}{|\vec{x}-\vec{x}_j|}
\ee
is the outward-pointing unit normal to the $j$th bubble's surface. The first term in Eq.~\eqref{eq:Tbub} describes the vacuum energy in regions of space that have not yet been reached by a true-vacuum bubble. The second term accounts for the surface energy of the propagating bubble walls. It does not capture the local effects of bubble collisions on the membrane tension and Lorentz factor, which are discussed in Sec.~\ref{sec:wall_dyn}.

\paragraph{Fluid variables.} We decompose Eq.~\eqref{eq:Tbub} as an imperfect fluid,
\be \label{eq:T_decomp}
    T_\mu{}^\nu = (\rho + p)\,u_\mu u^\nu + p\,\delta_\mu{}^\nu + \Pi_\mu{}^\nu \,,
\ee
where the four-velocity $u^\mu = a^{-1} \gamma (1,v^m)$ with $\gamma = 1/\sqrt{1-v^2}$, $u_\mu u^\mu = -1$\footnote{The normalization constraint is a direct consequence of the choice of metric signature}, and $u^\mu \Pi_\mu{}^\nu = 0$. Matching the components of the two expressions gives
\bea \label{eq:rho}
    &\rho = -T_0^0 = \Delta V \prod_{j=1}^N \Theta\!\left(|\vec x-\vec x_j|-R_j\right)  + \sum_{j=1}^N \frac{\sigma \gamma_j}{a}\, \delta\!\left(R_j-|\vec x-\vec x_j|\right) \,, \\
    &p = \frac13 T_m^m = -\Delta V \prod_{j=1}^N \Theta\!\left(|\vec x-\vec x_j|-R_j\right) + \sum_{j=1}^N \frac{\sigma \gamma_j}{a} \left( \frac13 - \frac{1}{\gamma_j^2} \right) \delta\!\left(R_j-|\vec x-\vec x_j|\right) \,, \\
    &v^m = -\frac{T_0^{\,m}}{ \rho +  p} = \frac{1}{ \rho +  p}\sum_{j=1}^N \frac{\sigma\gamma_jR'_j}{a}\,\hat n_j^m\,\delta\!\bigl(R_j - |\vec x - \vec x_j|\bigr) \,, \\
    &\Pi_m^{\,m'} = T_m^{\,m'} - \tfrac{1}{3}\delta_m^{\,m'}\, T_l{}^l = \sum_{j=1}^N \frac{\sigma\gamma_j}{a}\!\left(\hat n_m^{(j)}\hat n_{(j)}^{\,m'} - \tfrac{1}{3}\delta_m^{\,m'}\right)\delta\!\bigl(R_j - |\vec x - \vec x_j|\bigr) \,.
\eea

The energy density receives contributions from the false-vacuum energy and the bubble walls. The false vacuum contributes a pressure $-\Delta V$ which drives the expansion of the bubbles, while the pressure exerted by the wall itself depends on the wall velocity. It interpolates between $-2\sigma/(3a)$ for static walls ($\gamma_j=1$) and $\sigma\gamma_j/(3a)$ for ultrarelativistic walls. The momentum density $v^m$ and anisotropic stress $\Pi_m^{\,m'}$ arise solely from the moving walls, with the momentum directed along each wall's normal $\hat n_j$.

\paragraph{Scalar potentials.} Since each bubble is spherical, $v^m$ and $\Pi^l{}_m$ have no vector or tensor contributions and are fully described by the scalar potentials $v$ and $\Pi$,
\be \label{eq:vPi_decomp}
    v^m = \frac{\partial^m v}{\mathcal{H}} \,, \qquad \Pi^l{}_m = \frac{\rho + p}{\mathcal{H}^2} \left(\partial_m\partial^l - \tfrac{1}{3}\delta^l_m\nabla^2\right)\Pi \,.
\ee
The prefactors are chosen to make the scalar potentials dimensionless, using $\mathcal{H}$ as the characteristic inverse length scale and $\rho+p$ as the characteristic energy density. The potentials follow from the identity
\be \label{eq:grad_theta}
    \hat n_j^m\,\delta\!\bigl(R_j - |\vec x - \vec x_j|\bigr) = -\partial^m \Theta\!\bigl(R_j - |\vec x - \vec x_j|\bigr) \,,
\ee
which turns each term of $v^m$ and $\Pi_m^{\,m'}$ into a total gradient. Integrating gives
\bea \label{eq:potentials}
	&v = -\frac{\mathcal{H}}{\rho + p}\sum_{j=1}^N \frac{\sigma\gamma_jR'_j}{a}\,\Theta\!\bigl(R_j - |\vec x - \vec x_j|\bigr) + C_v \,, \\
	&\Pi = \frac{\mathcal{H}^2}{\rho + p}\sum_{j=1}^N \frac{\sigma\gamma_j}{2aR_j}\,\bigl(R_j^2 - |\vec x - \vec x_j|^2\bigr)\,\Theta\!\bigl(R_j - |\vec x - \vec x_j|\bigr) + C_\Pi \,.
\eea
The integration constants $C_v$ and $C_\Pi$, which are functions of time, remain unconstrained by Eq.~\eqref{eq:vPi_decomp}. They are fixed in Sec.~\ref{sec:background} by requiring the homogeneous modes to vanish.

\subsection{Wall dynamics}
\label{sec:wall_dyn}

All source terms associated with the bubble walls in Eqs.~\eqref{eq:rho} and~\eqref{eq:potentials} depend on the comoving radius $R_j = R(\eta;\eta_j)$ of each bubble, its conformal-time derivative $R'_j$, and its Lorentz factor $\gamma_j$. Within the context of supercooled phase transitions, bubble walls propagate in a cosmological background that evolves as the transition proceeds. Thus, we solve for the wall dynamics in a Universe expanding according to the background evolution during the transition. In the thin-wall limit, the wall equation of motion follows from stress-energy conservation, $\nabla_\mu T^{\mu\nu} = 0$, applied to a single bubble ($N=1$) in Eq.~\eqref{eq:Tbub}:
\be \label{eq:EOM_wall}
    \frac{\td \gamma}{\td R} + \frac{2\gamma}{R}\left[1 + \frac{3}{2} \mathcal{H} R \sqrt{1-\frac{1}{\gamma^2}}\right] = \frac{a\,\Delta V}{\sigma} \,.
\ee
The energy density of the false vacuum is thus accumulated in the expanding bubble walls. In the subhorizon limit $\mathcal{H} R \ll 1$, the gravitational effects associated with the expansion of the Universe are negligible, and the Lorentz factor grows linearly with radius, $\gamma \simeq a\Delta V R/(3\sigma)$, and since $R'' = \gamma^{-3}\, \td\gamma/\td R \propto \gamma^{-3}$, the wall trajectory approaches the null trajectory for $\gamma \gg 1$,
\be \label{eq:Rapprox}
    R(\eta;\eta_n) \simeq \eta - \eta_n \,.
\ee
After bubbles collide, the pressure difference driving the acceleration of the walls disappears. Defining $\eta_c$ as the conformal time at which a given bubble fragment collides with another bubble and using~\eqref{eq:Rapprox}, Eq.~\eqref{eq:EOM_wall} becomes
\be \label{eq:EOM_wall_UR}
    \frac{\td \gamma}{\td \eta} + \frac{2 \gamma}{\eta - \eta_j} + 3 \gamma \mathcal{H} = 
    \begin{cases}
        \dfrac{a\,\Delta V}{\sigma} \,, & \eta < \eta_c \\
        0 \,, & \eta \geq \eta_c
    \end{cases} \,,
\ee
so that after the collision, the Lorentz factor decreases as $\gamma \propto R^{-2}$ in the subhorizon limit. This additionally confirms that the energy density contained in bubble walls scales as radiation with the expansion of the Universe~\cite{Lewicki:2023ioy, Gouttenoire:2023naa}. Writing this equation, we also exploit the fact that $\gamma \gg 1$ when the bubble radius grows to a size comparable with the Hubble radius $\mathcal H^{-1}$. This lets us approximate $\sqrt{1 - 1/\gamma^2}\approx 1$ when the term proportional to $\mathcal H R$ is relevant. Given $\eta_j$ and $\eta_c$, we numerically solve the equation~\eqref{eq:EOM_wall_UR}, obtaining $\gamma(\eta,\eta_j,\eta_c)$. We also derive the first-order corrections arising from metric perturbations in Appendix~\ref{app:wall_EOM}.

\subsection{Coarse-graining and approximations}
\label{sec:coarsegraining}

The propagation of the bubble walls continuously changes the spatial distribution of the energy-momentum, coupling different Fourier modes. A Fourier-space treatment is possible, but accounting for this mode coupling for each nucleation history would be computationally challenging. Instead, we adopt a real-space approach, coarse-graining the perturbations of each nucleation history over spherical comoving domains of varying radii. This allows us to directly determine the compaction profiles relevant for PBH formation.

We coarse-grain the system by averaging over a spherical comoving domain $\mathcal{D}_L = \{\vec{x}:\, |\vec{x} - \vec{x}_\mathcal{D}| < L \}$ of radius $L$ centered at $\vec{x}_\mathcal{D}$:
\be \label{eq:spatial_avg}
    \langle f \rangle_L \equiv \frac{1}{V_L}\int_{\mathcal{D}_L} \! \td^3 x \, f(\vec{x}) \,, \qquad V_L = \frac{4\pi}{3} L^3 \,.
\ee
We apply the coarse-graining to the Einstein equations and local stress-energy conservation, obtaining the relations
\be \label{eq:cgevol}
    \langle G^\mu_{\;\nu}\rangle_L = M_{\rm P}^{-2} \langle T^\mu_{\;\nu}\rangle_L \,, 
    \qquad 
    \langle \nabla_\mu T^\mu_{\;\nu}\rangle_L = 0 \,.
\ee
where $M_{\rm P}$ is the reduced Planck mass. These relations control the evolution of matter and spacetime perturbations inside a patch with a given nucleation history, which we discuss in Sec.~\ref{sec:perturbations}. We also use these equations to recover the background evolution during the transition (Sec.~\ref{sec:background}).

\paragraph{Approximations.} Equations~\eqref{eq:cgevol} hold exactly for the stress-energy of the bubbles in the perturbed metric, which Appendix~\ref{app:Tbubble_pert} gives to linear order. However, evaluating $\langle T^\mu{}_\nu\rangle_L$ exactly requires the full geometry of every bubble in and around $\mathcal{D}_L$. Precise computation of $\langle T^\mu{}_\nu\rangle_L$ would therefore require tracking not only the positions and nucleation times for each individual bubble, but also their collisions with other bubbles as well as the evolution of the Lorentz factor for each collided fragment, according to Eq.~\eqref{eq:EOM_wall_UR}. This level of precision is too expensive computationally to probe a satisfactory number of individual patches, each having a different nucleation history. Therefore, we simplify our formulation of $\langle T^\mu_{\;\nu} \rangle_L$ by making the following three approximations, which let us sample around $10^6$ nucleation histories per single benchmark point in $\beta/H_\star$:
\begin{enumerate}
    \item We approximate the false-vacuum fraction in the domain as a product of the contributions from individual bubbles overlapping with $\mathcal D_L$ (see Eq.~\eqref{eq:Fk}). This approximation amounts to treating bubble nucleation events as statistically independent, following Ref.~\cite{Lewicki:2024ghw}.
    \item We approximate the wall energy per unit area of each bubble, $\sigma \gamma_j$, by averaging it over collision times (see Eq.~\eqref{eq:sigmgamma_avg}). The collision rate for a given bubble is estimated from the fraction of $\mathcal D_L$ occupied by other bubbles. Within this approximation, we further assume that bubbles retain their spherical symmetry after collisions.
    \item We approximate the contribution of bubbles beyond the first $j_c$ by their ensemble average (see Sec.~\ref{sec:Fk}). This approximation is motivated by the Poissonian nature of bubble nucleation. The fluctuations within a patch are expected to be dominated by the first few bubbles nucleated there, whereas the contribution from later bubbles is expected to approach the ensemble average (see the left panel of Fig.~\ref{fig:nuc_walls}). For these late bubbles we also evaluate the collision-averaged wall energy, Eq.~\eqref{eq:sigmgamma_avg}, with the background false-vacuum fraction $\bar F$ instead of $F_L^{\neq j}$ of the ball.
\end{enumerate}

Without these approximations, the sources read off directly from the system of bubbles would be consistent with the Einstein equations. With the collision time of every segment resolved and the metric perturbations included in the stress-energy tensor, as in Appendix~\ref{app:Tbubble_pert}, the stress-energy of each history would be conserved identically. The density, velocity and anisotropic stress could then be read off the bubble configuration at every time, and used directly as sources while the metric perturbations are evolved alongside. The second approximation, averaging over the collision times, breaks this. Without precise knowledge of the spatial properties of the sources, we lose control over the momentum balance. This affects the evolution of the velocity and anisotropic-stress potentials, and thereby also the density perturbations. To close the system, we therefore use the Euler equation. This equation would be redundant if the fluid variables were known exactly, but here it provides an additional closure condition, as discussed in Sec.~\ref{sec:wall_closures}.

\paragraph{Averaged fluid variables.} Having defined the microscopic description of the energy-momentum tensor and its approximations, we compute $T^\mu_{\;\nu}$ averaged over the patch $\mathcal D_L$. Coarse-graining $\rho$ and $p$ of Eq.~\eqref{eq:rho} gives
\be \label{eq:cgrho}
    \langle\rho\rangle_L = \Delta V F_L + \sum_{j=1}^N \frac{\sigma\gamma_j}{a} \frac{A_j^{(L)}}{V_L} \,, 
    \qquad
    \langle p\rangle_L = -\Delta V F_L + \sum_{j=1}^N \frac{\sigma\gamma_j}{a} \left(\frac{1}{3}-\frac{1}{\gamma_j^2}\right)\frac{A_j^{(L)}}{V_L} \,,
\ee
where $A_j^{(L)}$ is the wall area of bubble $j$ intersected with $\mathcal{D}_L$, and the false vacuum fraction averaged over the domain, $F_L(\eta)$, is
\be \label{eq:Fk}
    F_L = \left\langle \prod_{j=1}^N \Theta\!\left(|\vec x-\vec x_j|-R_j(\eta)\right)\right\rangle_{\! L} 
    \simeq \prod_{j=1}^N\left(1-\frac{V_j^{(L)}}{V_L}\right)\,,
\ee
where $V_j^{(L)}$ is the volume of bubble $j$ intersected with $\mathcal{D}_L$. The last approximation replaces the exact fraction of covered volume by the factorised expression expected if different bubbles were positioned independently within $\mathcal{D}_L$. In the coarse-grained pressure in Eq.~\eqref{eq:cgrho}, the volume terms scale as vacuum energy and the wall terms as $w_{\rm wall} = 1/3 - \gamma^{-2}$, interpolating between the behaviour of domain walls ($w_{\rm wall}=-2/3$, non-relativistic) and of radiation ($w_{\rm wall}=1/3$, ultra-relativistic). For $\gamma_j\gg 1$ the walls scale as radiation, and we get
\be \label{eq:rhoRV}
    \langle \rho \rangle_L = \langle \rho_R \rangle_L + \langle \rho_V \rangle_L \,, \qquad
    \langle p \rangle_L = \frac{\langle \rho_R \rangle_L}{3} - \langle \rho_V \rangle_L \,,
\ee
where the vacuum and radiation energy densities are
\be \label{eq:rhocomp}
    \langle \rho_V \rangle_L \equiv \Delta V F_L \,, \qquad \langle \rho_R \rangle_L \equiv \sum_{j=1}^N \frac{\sigma\gamma_j}{a} \frac{A_j^{(L)}}{V_L} \,.
\ee
The overlap volume and wall area within $\mathcal{D}_L$ are
\be \label{eq:D_eq}
    V_j^{(L)} = \frac{4\pi}{3}
    \begin{cases}
        \min(R_j^3,L^3) \,, & d_j \leq |L - R_j| \\
        \dfrac{(R_j+L-d_j)^2\bigl[d_j^2+2d_j(R_j+L)-3(R_j-L)^2\bigr]}{16 d_j} \,, & |L-R_j| < d_j < L+R_j \\
        0 \,, & d_j \geq L + R_j
    \end{cases} \,,
\ee
and
\be \label{eq:Euler_q}
    A_j^{(L)} = 4\pi
    \begin{cases}
        R_j^2 \,, & d_j \leq L - R_j \\
        \dfrac{R_j \bigl[L^2-(d_j-R_j)^2\bigr]}{4 d_j} \,, & |L-R_j| < d_j < L+R_j \\
        0 \,, & d_j \geq L + R_j \quad{\rm or}\quad d_j \leq R_j - L
    \end{cases} \,.
\ee
where $d_j \equiv |\vec{x}_j - \vec{x}_\mathcal{D}|$ is the distance between the nucleation point of the $j$th bubble and the center of the domain $\mathcal{D}_L$. It is worth noting that $A_j^{(L)} = \partial_{R_j}V_j^{(L)}$.

\begin{figure}
\centering\includegraphics[width=\textwidth]{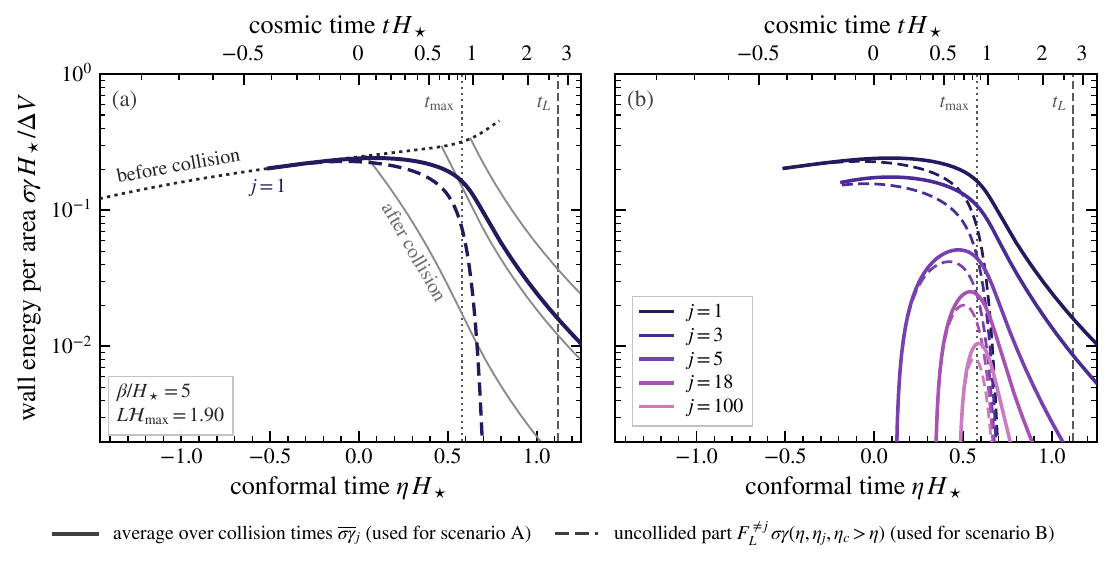}
\caption{Energy per unit area $\sigma\gamma$ of the bubble walls. It grows while the vacuum energy drives a wall and falls once a collision removes the driving force, Eq.~\eqref{eq:EOM_wall_UR}. Solid curves average over collision times, Eq.~\eqref{eq:sigmgamma_avg}, and dashed curves keep only the uncollided part. (a) The first wall to reach the ball, uncollided (dotted) or collided (grey). (b) Walls numbered by order of arrival in $\mathcal D_L$. Walls $1$ and $3$ enter from outside with $\sigma\gamma$ already grown, while $5$, $18$ and $100$ nucleate inside and start from zero.}
\label{fig:sigmagamma_avg}
\end{figure}

Once a wall segment collides with another bubble, it no longer separates the two vacua, and its energy per unit area starts decreasing following the solution of Eq.~\eqref{eq:EOM_wall_UR}. Rather than tracking the collision time of each wall segment, which would be computationally expensive, we approximate the wall energy density by averaging $\sigma\gamma_j$ over the collision times of the wall segments of bubble $j$:
\bea \label{eq:sigmgamma_avg}
	\overline{\sigma \gamma}_j(\eta; \eta_j) &= - \int_{\eta_{j}}^\infty \td \eta_c \, {F_L^{\neq j}}'(\eta_c) \, \sigma \gamma(\eta,\eta_{j},\eta_c) \\ 
    &= F_L^{\neq j}(\eta) \, \sigma \gamma(\eta,\eta_{j},\eta_c > \eta) - \int_{\eta_{j}}^\eta \td \eta_c \, {F_L^{\neq j}}'(\eta_c) \, \sigma \gamma(\eta,\eta_{j},\eta_c) \,, 
\eea
with $\gamma(\eta,\eta_j,\eta_c)$ the solution of Eq.~\eqref{eq:EOM_wall_UR} and
\be \label{eq:FLneqj}
    F_L^{\neq j}(\eta) = \frac{F_L(\eta)}{1-V_j^{(L)}(\eta)/V_L}
\ee
the false-vacuum fraction of $\mathcal{D}_L$
with bubble $j$ itself removed from the product in Eq.~\eqref{eq:Fk}, giving the fraction of the patch that is not occupied by bubbles at all, or occupied only by bubble $j$. This gives the collision rate of bubble $j$ as being equal to $-{F_L^{\neq j}}'$, assuming that the fraction of $j$th bubble wall that has collided is given by $1-F_L^{\neq j}$. Figure~\ref{fig:sigmagamma_avg} presents the evolution of the collision-averaged wall energy density Eq.~\eqref{eq:sigmgamma_avg}.

\subsection{Background evolution}
\label{sec:background}
 
Increasing the size $L$ of the averaging domain $\mathcal D_L$, we expect to recover the evolution of the homogeneous background during the transition. In the limit $L \to \infty$, the averaged scalar potentials $\langle v\rangle_L$ and $\langle \Pi\rangle_L$ vanish, since their homogeneous modes are removed by fixing the integration constants $C_v$ and $C_\Pi$, as discussed below. The averaged Einstein equations, $\langle \nabla_\mu T^\mu_{\;0} \rangle_L = 0$ and $\langle G^0_{\;0}\rangle_L = 8\pi G\langle T^0_{\;0}\rangle_L$, then reduce to the continuity and Friedmann equations,
\be \label{eq:Friedmann}
    \bar\rho' + 3\mathcal{H} (\bar\rho + \bar{p}) = 0 \,, \qquad 3 M_{\rm P}^2 \mathcal{H}^2 = a^2 \bar\rho \,,
\ee
where the bar denotes the $L \to \infty$ averages. Using the decomposition of Eq.~\eqref{eq:rhoRV}, the continuity equation can be expressed as
\be \label{eq:continuity_bkg}
    \bar\rho_R' + 4\mathcal{H}\,\bar\rho_R = -\bar\rho_V' \,,
    \qquad
    \bar\rho_V = \bar F\,\Delta V \,,
\ee
where $\bar F = \lim_{L \to \infty} F_L$. In the continuum limit,
\be \label{eq:deltaC_from_q}
    \ln F_L = \sum_{j=1}^N \ln\!\left(1 - \frac{V_j^{(L)}}{V_L}\right) \simeq - \sum_{j=1}^N \frac{V_j^{(L)}}{V_L} \to -\int_{-\infty}^{\eta} \mathrm{d}\eta_n\, \Gamma(\eta_n) a(\eta_n)^4 V(\eta,\eta_n) \,,
\ee
with a bubble nucleated at $\eta_n$ occupying comoving volume $V(\eta,\eta_n) = 4\pi R(\eta,\eta_n)^3/3$, giving the probability that a given point remains in the false vacuum~\cite{Guth:1981uk}
\be \label{eq:F_bkg}
    \bar F(\eta) = \exp\!\left[ -\frac{4\pi}{3}\!\int_{-\infty}^{\eta}\! \td\eta_n\, \Gamma(\eta_n)\, a(\eta_n)^4\, R(\eta,\eta_n)^3 \right] \,.
\ee

\begin{figure}
\centering\includegraphics[width=\textwidth]{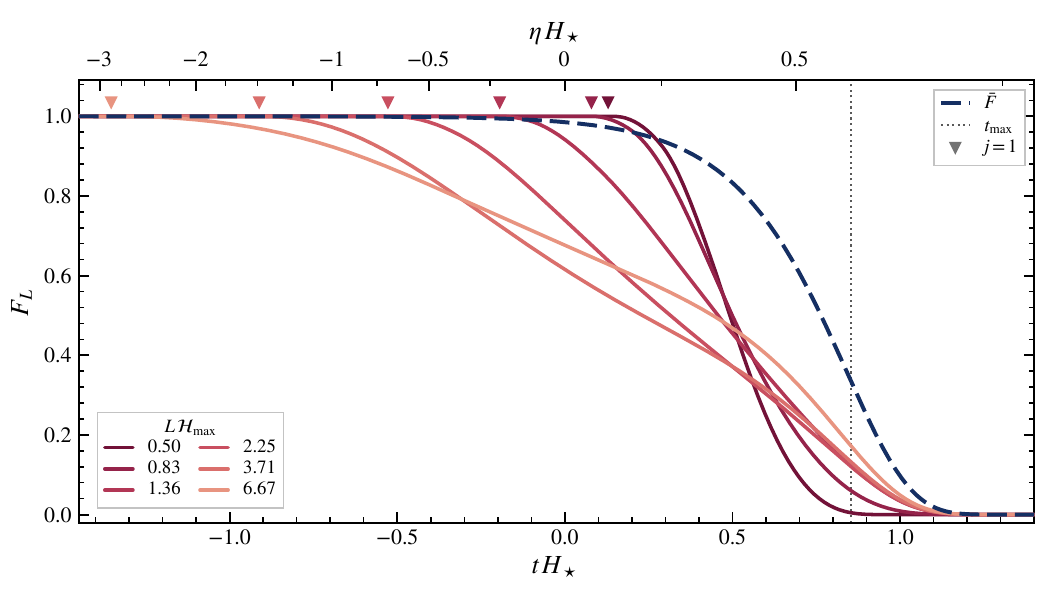}
\caption{False-vacuum fraction $F_L$, Eq.~\eqref{eq:Fk}, evaluated from every bubble of the history,  on one history at $\beta/H_\star=5$, for six radii $L\mathcal H_{\max}$, against $\bar F$, Eq.~\eqref{eq:F_bkg}, in dashed. Triangles mark the arrival time of the first bubble in each ball. The top axis gives the conformal time $\eta$, normalised to $a=1$ and $\eta=0$ at $t=0$.}
\label{fig:cg_window}
\end{figure}

Figure~\ref{fig:cg_window} compares the false-vacuum fraction $F_L$ in concentric balls of six different radii for a single nucleation history with the ensemble average $\bar F$. The triangles mark the time at which the first bubble reaches each ball. Before this time, the ball remains entirely in the false vacuum. Once bubbles begin to enter the ball, $F_L$ decreases as the false-vacuum volume is converted into the true vacuum. The evolution depends on the radius of the ball, reflecting the different sets of bubbles that contribute to the coarse-grained false-vacuum fraction. In this particular realization, the bubbles arrive unusually early, and $F_L$ remains below $\bar F$ even for the largest ball. These deviations from $\bar F$ source the perturbations of Sec.~\ref{sec:perturbations}.

A residual homogeneous mode in $\langle v\rangle_L$ or $\langle \Pi\rangle_L$ would source homogeneous modes in $\langle\Phi\rangle_L$ and $\langle\Psi\rangle_L$, redefining the FLRW background rather than describing physical perturbations. We therefore require $\langle v\rangle_L \to 0$ and $\langle \Pi\rangle_L \to 0$ as $L \to \infty$. These conditions fix the integration constants $C_v$ and $C_\Pi$ in Eq.~\eqref{eq:potentials}. Evaluating the averaged potentials in this limit, with $\sigma\gamma_j$ replaced by the wall energy per unit area averaged over collision histories, $\overline{\sigma\gamma}(\eta;\eta_n)$, defined in Eq.~\eqref{eq:sigmgamma_avg}, we obtain
\bea \label{eq:CvCPi}
    &C_v(\eta) = \frac{4\pi \mathcal{H}}{3 (\bar\rho+\bar p) a} \int_{-\infty}^\eta \td \eta_n \Gamma(\eta_n) \overline{\sigma \gamma}(\eta;\eta_n) {R'}(\eta;\eta_n) a(\eta_n)^4 R(\eta;\eta_n)^3 \,, \\
    &C_{\Pi}(\eta) = -\frac{4\pi \mathcal{H}^2}{15 (\bar\rho+\bar p) a} \int_{-\infty}^\eta \td  \eta_n \Gamma(\eta_n) \overline{\sigma \gamma}(\eta;\eta_n) a(\eta_n)^4 R(\eta;\eta_n)^4 \,.
\eea
With these choices of $C_v$ and $C_\Pi$, all perturbations vanish as $L \to \infty$, and the coarse-grained system approaches the homogeneous FLRW background. In this limit we take $F_L^{\neq j}\to\bar F$, since one bubble fills a negligible fraction of $\mathcal D_{L\to\infty}$.

\paragraph{Characteristic times.} The background evolution sets up a number of reference times that correspond to important milestones of the transition. First, with the nucleation rate expanded as in Eq.~\eqref{eq:Gamma}, at $t=0$ we expect one bubble to nucleate per Hubble volume and Hubble time. As the transition proceeds, the comoving Hubble rate $\mathcal H=aH$ initially increases during vacuum domination and later decreases as the nucleated bubbles convert the vacuum energy into radiation and the Universe enters radiation domination. Consequently, it reaches a maximum at $t_{\max},$
\be \label{eq:tmax_def}
    \mathcal H(t_{\max}) \equiv \mathcal H_{\max} \,,
\ee
defining the smallest comoving Hubble radius and the largest wavenumber that leaves and re-enters the Hubble horizon. For a strongly supercooled phase transition, $\alpha \gg 1$, the percolation time $t_p$, defined by $\bar F(t_p) = 1/e$, falls close to $t_{\max}$. A comoving radius with $L\mathcal H_{\max} > 1$ is outside the horizon at $t_{\max}$ and re-enters it at $t_L>t_{\max}$ when
\be \label{eq:tL_general}
    L \mathcal H(t_L) = 1 \,,
\ee
while a radius with $L\mathcal H_{\max} < 1$ never exits the horizon. The last pockets of false vacuum take a sizeable fraction of a Hubble time to disappear,
so the sources of perturbations described in Sec.~\ref{sec:perturbations} switch off well after $t_{\max}$.

\section{Linear perturbations}
\label{sec:perturbations}

The stochastic nature of true-vacuum bubble nucleation induces fluctuations in the energy-momentum distribution of the bubble system, which in turn source spacetime perturbations through the Einstein equations. In this Section, we derive the coarse-grained, linearized equations governing the evolution of the perturbations sourced by the bubble system for a fixed nucleation history. We discuss two scenarios that treat the fate of the bubble walls after collisions differently. Once the wall fronts collide, the pressure difference driving their expansion vanishes, and their energy is gradually transferred to the thermal bath in a model-dependent manner. We consider two limiting cases: instantaneous thermalization of the walls after collisions and the free streaming of wall fragments indefinitely.

\subsection{Perturbation equations in the Newtonian gauge}
\label{sec:pert_eqs}

Stochastic bubble nucleation generates statistically isotropic fluctuations in $T^\mu_{\,\nu}$ that vanish as $L \to \infty$. We denote the deviations of the spatially averaged vacuum and radiation densities from their mean values by $\langle \delta \rho_R \rangle_L = \langle \rho_R \rangle_L - \bar{\rho}_R$ and $\langle \delta \rho_V \rangle_L = \langle \rho_V \rangle_L - \bar{\rho}_V$. Since $\langle v\rangle_L \to 0$ and $\langle \Pi\rangle_L \to 0$ as $L \to \infty$, the momentum and anisotropic stress are purely perturbative quantities.

In the Newtonian (longitudinal) gauge, scalar perturbations of the metric are the Bardeen potentials $\Phi$ and $\Psi$:\footnote{Our convention for $\Phi$ and $\Psi$ is opposite to Ref.~\cite{Baumann:2022mni}.}
\be \label{eq:metric_Newtonian}
    \td s^2 = a^2 \left[-(1+2\Phi)\,\td\eta^2 + (1-2\Psi)\,\delta_{mm'}\,\td x^m \td x^{m'}\right].
\ee
Expanding the coarse-grained evolution equations~\eqref{eq:cgevol} to linear order gives (Appendix~\ref{app:Einstein_eqs})
\bea \label{eq:linpert}
    &\langle {\Psi'} \rangle_L + \mathcal{H} \langle \Psi \rangle_L = a^2 \frac{\bar\rho+\bar p}{2 M_{\rm P}^2\mathcal{H}} \big[ 2 \langle\Pi\rangle_L - \langle v\rangle_L \big] \,, \\
    &\langle\Phi\rangle_L = \langle\Psi\rangle_L - a^2 \frac{\bar\rho+\bar p}{M_{\rm P}^2\mathcal{H}^2} \langle\Pi\rangle_L \,, \\
    &\langle {\delta\rho_{\rm R}'} \rangle_L + 4 \mathcal{H} \langle\delta\rho_{\rm R}\rangle_L = -\langle {\delta\rho_{\rm V}'}\rangle_L + \frac{\bar\rho + \bar p}{\mathcal{H}} \big[ 3 \mathcal{H} \langle {\Psi'} \rangle_L - \langle \nabla^2 v\rangle_L \big] \,.
\eea
These equations form a closed system once $\langle {\delta\rho_{\rm V}'} \rangle_L$, $\langle v\rangle_L$, $\langle\nabla^2 v\rangle_L$, and $\langle\Pi\rangle_L$ are determined. The first, 
\be
    \langle {\delta\rho_{\rm V}'} \rangle_L = \Delta V (F_L' - \bar F') \,,
\ee
follows from Eq.~\eqref{eq:Fk}, and $\langle v\rangle_L$, $\langle\Pi\rangle_L$ from coarse-graining Eq.~\eqref{eq:potentials} directly. Because $v^m=\partial^m v/\mathcal{H}$ is a pure gradient (Eq.~\eqref{eq:vPi_decomp}), $\langle\nabla^2 v\rangle_L$ instead follows from the divergence theorem, the flux of $v$'s radial derivative through the boundary sphere of $\mathcal D_L$. Thus, only walls that actually cross that boundary contribute, which is why $\langle\nabla^2 v\rangle_L$ below is nonzero only for $|L-R_j|\le d_j\le L+R_j$:
\bea \label{eq:sources}
    &\langle v\rangle_L = - \frac{\mathcal{H}}{\bar\rho + \bar{p}} \sum_{j=1}^N \frac{\sigma \gamma_j {R'}_j}{a} \frac{V_j^{(L)}}{V_L} + C_v \,, \\
    &\langle\nabla^2 v\rangle_L = \frac{\mathcal{H}}{\bar\rho+\bar p} \sum_{j=1}^N \frac{3 \sigma \gamma_j {R'}_j}{4} \frac{L^2 + R_j^2 - d_j^2}{a L^3 d_j}
    \begin{dcases}
        1 \,, & |L-R_j| \leq d_j \leq L+R_j \\
        0 \,, & {\rm otherwise}
    \end{dcases} \,, \\
    &\langle\Pi\rangle_L = \frac{\mathcal{H}^2}{\bar\rho+\bar p} \sum_{j=1}^N \frac{\sigma\gamma_j R_j^4}{5 a L^3}\, \mathcal F_j^\Pi + C_\Pi \,,
\eea
where
\be \label{eq:uncollided_kernels}
\mathcal F_j^\Pi =
    \begin{cases}
        1\,, & d_j \le L-R_j \\
        \dfrac{L^3}{2R_j^5}\left(5R_j^2-3L^2-5d_j^2\right)\,, & d_j \le R_j-L \\
        \dfrac{(L+R_j-d_j)^3}{32 d_j R_j^5}\,\mathcal{I}_\Pi(L,R_j,d_j)\,, & |L-R_j| < d_j < L+R_j \\
        0\,, & d_j \ge L+R_j 
    \end{cases} 
\ee
with
\be
\label{eq:I_Pi_kernel_def}
    \mathcal{I}_\Pi(L,R,d) \equiv d^3 + 5(L-R)^3 + 3d^2(L+R) - d\bigl(9L^2 - 12L R - R^2\bigr) \,.
\ee

The system~\eqref{eq:linpert} lets us evolve the energy density perturbations in the Newtonian gauge given a bubble nucleation history. This result can be related to the gauge-invariant comoving energy density via $\delta\rho^{(C)} = \delta\rho^{(N)} -3(\bar\rho + \bar p)v$. A simple manipulation of Einstein and continuity equations shows that the growth of $\langle\delta\rho^{(C)}\rangle_L$ is controlled by the fluxes of momentum and anisotropic stress across the boundary of $\mathcal D_L$ (see Appendix~\ref{app:conservation}),
\be \label{eq:contCG}
    \langle\delta\rho^{(C)\prime}\rangle_L + 3\mathcal{H}\langle\delta\rho^{(C)}\rangle_L = \frac{(\bar\rho+\bar p)}{\mathcal H}\left( 2\langle\nabla^2 \Pi\rangle_L - \langle\nabla^2 v\rangle_L \right) \,.
\ee
Although this equation is redundant with the system~\eqref{eq:linpert}, we solve it separately because it directly determines the evolution of $\langle\delta\rho^{(C)}\rangle_L$ in terms of gauge-invariant variables. Moreover, it provides a consistency check of our numerical implementation, as the values of $\langle\delta\rho^{(C)}\rangle_L$ obtained using the two approaches should agree. This equation also requires the Laplacian of the anisotropic stress, 
\be
\label{eq:Pi_source}
    \langle \nabla^2\Pi \rangle_L = -\frac{\mathcal{H}^2}{\bar\rho+\bar p} \sum_{j=1}^N \frac{3\sigma\gamma_j}{a R_j}\, \mathcal F_j^{\nabla^2\Pi} 
\ee
with
\be
    \mathcal F_j^{\nabla^2\Pi} =
    \begin{cases}
        1 & d_j \leq R_j - L \\
        \dfrac{(d_j-L)^3(d_j + 3 L)+2(L^2-d_j^2) R_j^2+R_j^4}{16 L^3 d_j} & |L^2+d_j^2-R_j^2| < 2 d_j L \\
        0 & {\rm otherwise}
    \end{cases} \,.
\ee

We evolve $\langle\delta\rho_R\rangle_L$ using the third line of Eq.~\eqref{eq:linpert}, rather than evaluating it from Eq.~\eqref{eq:rhocomp}. This is necessary because the wall energy has a nonvanishing background, so the factor $1+\Psi$ that it acquires in the perturbed metric (see Appendix~\ref{app:Tbubble_pert}) contributes at the same order as its Poisson fluctuations. The other sources vanish on the background, making their metric corrections second order; hence, they are evaluated on unperturbed trajectories.

\subsection{Closing the momentum sector: scenarios A and B}
\label{sec:wall_closures}

\paragraph{Euler equation.} Section~\ref{sec:pert_eqs} closed Eqs.~\eqref{eq:linpert} by reading $\langle v\rangle_L$, $\langle\nabla^2v\rangle_L$ and $\langle\Pi\rangle_L$ off the bubble configuration, Eq.~\eqref{eq:sources}, with the wall energies $\overline{\sigma\gamma}_j$ averaged over collision times, Eq.~\eqref{eq:sigmgamma_avg}. The momentum density of the ball, $\langle q\rangle_L\equiv(\bar\rho+\bar p)\langle v\rangle_L/\mathcal H$, is then fixed by the bubble geometry rather than by an evolution equation. Stress-energy conservation, Eq.~\eqref{eq:cgevol}, constrains it through its $\nu=i$ component, the Euler equation (Appendix~\ref{app:Einstein_eqs}),
\be \label{eq:Euler}
    \langle q\rangle_L' + 4\mathcal{H}\, \langle q\rangle_L
    = -(\bar\rho+\bar p)\,\langle\Phi\rangle_L - \langle\delta p\rangle_L
    - \frac{2}{3}\, \frac{\bar\rho+\bar p}{\mathcal{H}^2}\, \langle\nabla^2\Pi\rangle_L \,.
\ee
Uncollided spherical shells satisfy this equation exactly. However, once collisions are included through the collision-history average in Eq.~\eqref{eq:sigmgamma_avg}, the resulting momentum density no longer satisfies the Euler equation.

We therefore evolve $\langle q\rangle_L$ using the Euler equation~\eqref{eq:Euler} rather than inferring it directly from the bubble configuration. The resulting momentum density sources the metric perturbations through the momentum constraint, given by the first two lines of Eq.~\eqref{eq:linpert},
\be \label{eq:mom_constraint}
    \langle\Psi'\rangle_L + \mathcal{H}\, \langle\Phi\rangle_L = -\frac{a^2}{2M_{\rm P}^2}\, \langle q\rangle_L \,.
\ee
It also enters the gauge transformation from the Newtonian-gauge density, $\langle\delta\rho^{(N)}\rangle_L\equiv\langle\delta\rho_R\rangle_L+\langle\delta\rho_V\rangle_L$, to the comoving gauge, in which the collapse criterion of Sec.~\ref{sec:compaction_threshold} is stated,
\be \label{eq:gauge_rel}
    \langle\delta\rho^{(C)}\rangle_L = \langle\delta\rho^{(N)}\rangle_L - 3\mathcal{H}\, \langle q\rangle_L \,.
\ee
Using the evolved momentum density in this relation ensures that $\langle\delta\rho^{(C)}\rangle_L$ agrees with the result obtained from the comoving-gauge continuity equation~\eqref{eq:contCG}.

The evolution equations also need the anisotropic stress, $\langle\Pi\rangle_L$ and $\langle\nabla^2\Pi\rangle_L$, for which energy-momentum conservation, $\nabla_\mu T^{\mu\nu}=0$, provides no evolution equation. Taking them from the bubble geometry, Eq.~\eqref{eq:sources}, is no longer consistent. The geometric stresses belong to the collision-averaged bubble configuration, whose momentum we have just replaced by the solution of the Euler equation~\eqref{eq:Euler}. Collided fragments keep moving radially away from the centre of their bubble at nearly the speed of light. As for decoupled neutrinos, the anisotropic stress of such free-streaming particles obeys no closed equation and requires following their full distribution function~\cite{Kodama:1984ziu,Ma:1995ey,Hu:1998kj}. We do not do this and take two limits instead.

\paragraph{Scenario A.} Collided fragments keep free-streaming radially outward at the speed of light, and we neglect the effect of the metric perturbations on their trajectories, so that $\langle\Pi\rangle_L$ and $\langle\nabla^2\Pi\rangle_L$ follow from the shell geometry, Eqs.~\eqref{eq:sources} and~\eqref{eq:Pi_source}. The system closes as
\bea \label{eq:sysA}
    &\langle\Psi'\rangle_L + \mathcal{H}\, \langle\Phi\rangle_L = -\dfrac{a^2}{2M_{\rm P}^2}\, \langle q\rangle_L \,, \\
    &\langle\Phi\rangle_L = \langle\Psi\rangle_L - a^2\, \dfrac{\bar\rho+\bar p}{M_{\rm P}^2\mathcal{H}^2}\, \langle\Pi\rangle_L \,, \\
    &\langle\delta\rho_R'\rangle_L + 4\mathcal{H}\, \langle\delta\rho_R\rangle_L
    = -\langle\delta\rho_V'\rangle_L + 3(\bar\rho+\bar p)\, \langle\Psi'\rangle_L
    - \dfrac{\bar\rho+\bar p}{\mathcal{H}}\, \langle\nabla^2 v\rangle_L \,, \\
    &\langle q\rangle_L' + 4\mathcal{H}\, \langle q\rangle_L
    = -(\bar\rho+\bar p)\, \langle\Phi\rangle_L - \langle\delta p\rangle_L
    - \dfrac{2}{3}\, \dfrac{\bar\rho+\bar p}{\mathcal{H}^2}\, \langle\nabla^2\Pi\rangle_L \,.
\eea

The stresses $\langle\Pi\rangle_L$ and $\langle\nabla^2\Pi\rangle_L$ come from the unperturbed shells and do not follow the momentum density $\langle q\rangle_L$, which is evolved with the Euler equation. In a gas of free-streaming particles the two are tied together, because momentum sources stress. To see this, we write the traceless stress of the gas as $\Pi^l{}_m=(\partial_m\partial^l-\frac13\delta^l_m\nabla^2)S$, with $S\equiv(\bar\rho+\bar p)\Pi/\mathcal H^2$ by Eq.~\eqref{eq:vPi_decomp}. The quadrupole moment of the collisionless Boltzmann equation~\cite{Kodama:1984ziu,Ma:1995ey,Hu:1998kj} then gives
\be \label{eq:quadrupole}
    \big(a^4 S\big)' = -\frac25\,a^4 q + \dots \,,
\ee
where the dots stand for the octupole moment of the distribution. Gravity changes the momentum of the collided fragments through the $\langle\Phi\rangle_L$ term of the Euler equation, and the first term of Eq.~\eqref{eq:quadrupole} would turn this change into stress, which scenario~A misses. This term carries no gradient, so the missing stress is not suppressed outside the horizon, and it would enter the potentials through the traceless Einstein equation. For fully free-streaming radiation it gives $\Psi=7\Phi/5$ on super-horizon scales~\cite{Kodama:1984ziu,Ma:1995ey,Hu:1998kj}.

\paragraph{Scenario B.} The collided walls turn into a perfect radiation fluid, the plasma, as soon as they collide. This is the limit $c_{\rm vis}^2=0$ of Ref.~\cite{Hu:1998kj}: the plasma carries no anisotropic stress, so the collided walls need no stress model, but their free streaming is ignored. The geometric sources of Eq.~\eqref{eq:sources} then come only from the walls that have not turned into plasma, marked $(w)$, which in scenario~B are the uncollided ones, through
\be
    \overline{\sigma\gamma}_j \;\to\; F_L^{\neq j}(\eta)\, \sigma\gamma(\eta,\eta_j,\eta_c>\eta) \,.
\ee
The plasma, marked $(f)$, carries the momentum $\langle q\rangle^{(f)}_L=\langle q\rangle_L-(\bar\rho+\bar p)\langle v\rangle^{(w)}_L/\mathcal H$ as a smooth fluid whose only length scale is $L$, so we take $\langle\nabla^2q\rangle^{(f)}_L=-L^{-2}\langle q\rangle^{(f)}_L$, which gives
\bea \label{eq:sysB}
    &\langle\Psi'\rangle_L + \mathcal{H}\, \langle\Phi\rangle_L = -\dfrac{a^2}{2M_{\rm P}^2}\, \langle q\rangle_L \,, \\
    &\langle\Phi\rangle_L = \langle\Psi\rangle_L - a^2\, \dfrac{\bar\rho+\bar p}{M_{\rm P}^2\mathcal{H}^2}\, \langle\Pi\rangle^{(w)}_L \,, \\
    &\langle\delta\rho_R'\rangle_L + 4\mathcal{H}\, \langle\delta\rho_R\rangle_L
    = -\langle\delta\rho_V'\rangle_L + 3(\bar\rho+\bar p)\, \langle\Psi'\rangle_L
    - \dfrac{\bar\rho+\bar p}{\mathcal{H}}\, \langle\nabla^2 v\rangle^{(w)}_L
    + L^{-2}\, \langle q\rangle^{(f)}_L \,, \\
    &\langle q\rangle_L' + 4\mathcal{H}\, \langle q\rangle_L
    = -(\bar\rho+\bar p)\, \langle\Phi\rangle_L - \langle\delta p\rangle_L
    - \dfrac{2}{3}\, \dfrac{\bar\rho+\bar p}{\mathcal{H}^2}\, \langle\nabla^2\Pi\rangle^{(w)}_L \,.
\eea
Dropping the wall terms altogether, $\langle v\rangle^{(w)}_L=\langle\nabla^2v\rangle^{(w)}_L=\langle\Pi\rangle^{(w)}_L=\langle\nabla^2\Pi\rangle^{(w)}_L=0$, gives the limit in which the vacuum energy is released directly into the plasma, with $\langle q\rangle^{(f)}_L=\langle q\rangle_L$ and $\langle\Phi\rangle_L=\langle\Psi\rangle_L$. We use this limit in Ref.~\cite{Gouttenoire:2026yyy} to isolate the effect of the walls.

\section{Nucleation statistics}
\label{sec:nucleation}

The sources of Sec.~\ref{sec:perturbations} are functionals of a single nucleation history, the set $\{\tilde\eta_j, d_j\}$ of times at which bubbles enter the domain $\mathcal{D}_L$ and distances at which they nucleate. This section gives the distributions of $\tilde\eta_j$ and $d_j$, and the split at which we stop tracking bubbles individually. For the first $j_c$ bubbles these values are drawn one by one, and the sources produced by the later ones are taken as their ensemble average.

\subsection{Arrival times and nucleation distances of bubbles}
\label{sec:Fk-stats}

\begin{figure}
\centering\includegraphics[width=\textwidth]{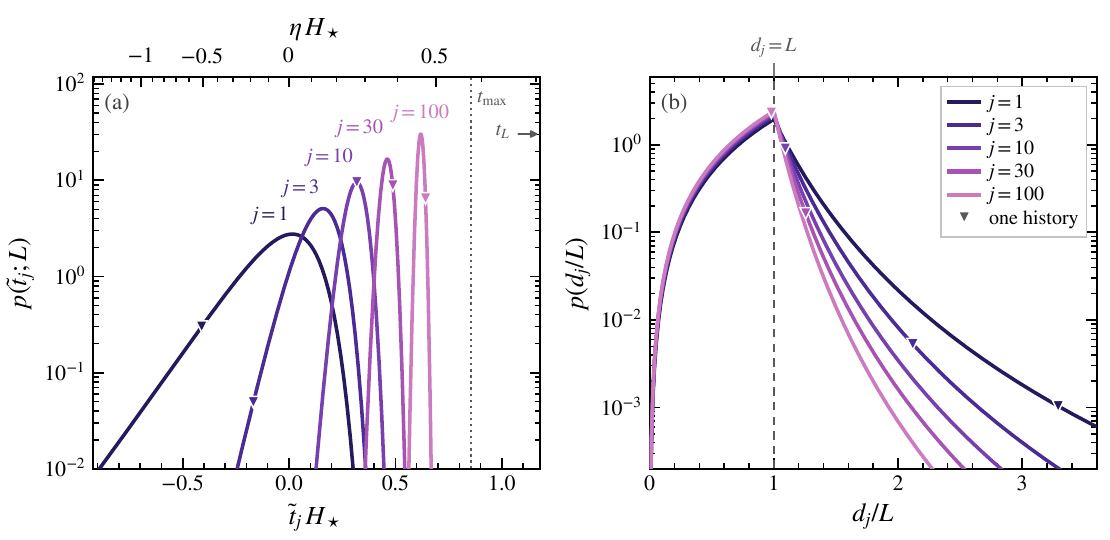}
\caption{Nucleation statistics on the ball of Fig.~\ref{fig:bkg_and_pert} ($\beta/H_\star=5$, $L\,\mathcal H_{\max}=1.90$). (a) Arrival time of the $j$th bubble, Eq.~\eqref{eq:p_etaj}, with $t_{\max}$ dotted and the conformal time on the top axis, normalised as in Fig.~\ref{fig:cg_window}. (b) The nucleation distance of the $j$th bubble, Eq.~\eqref{eq:p_dj}, averaged over $\tilde\eta_j$. Triangles mark the history of Fig.~\ref{fig:bkg_and_pert}.}
\label{fig:nuc_walls}
\end{figure}

The evolution of the coarse-grained perturbations accounts for bubbles nucleating inside the domain $\mathcal{D}_L$ and those nucleating outside it that later expand into it. We denote by $\eta_j$ the nucleation time of the $j$th bubble and by $\tilde\eta_j$ the time it first contributes to $\mathcal{D}_L$. Using~\eqref{eq:Rapprox}, we can write $\eta_j$ as
\be \label{eq:eta_entry}
    \eta_j = 
    \begin{cases}
        \tilde\eta_j \,, & d_j \leq L \\
        \tilde\eta_j - (d_j - L) \,, & d_j > L
    \end{cases} \,.
\ee 
The expected number of bubbles nucleated inside $\mathcal{D}_L$ or reaching its boundary by conformal time $\tilde\eta$ is
\be \label{eq:Nkbar}
    \bar N_L(\tilde\eta) = \frac{4\pi}{3}\!\int_{-\infty}^{\tilde\eta}\!\td\eta_n\, \Gamma(\eta_n)\, a(\eta_n)^4 \bigl[L+R(\tilde\eta;\eta_n)\bigr]^3 \,.
\ee
Differentiating with respect to $\tilde\eta$ gives the rate
\be \label{eq:dNLdeta}
    \frac{\td\bar N_L}{\td\tilde\eta} = \frac{4\pi}{3}\,\Gamma(\tilde\eta)\,a(\tilde\eta)^4 L^3 + 4\pi\!\int_{-\infty}^{\tilde\eta}\!\td\eta_n\, \Gamma(\eta_n)\, a(\eta_n)^4 \bigl[L+R(\tilde\eta;\eta_n)\bigr]^2 R'(\tilde\eta;\eta_n) \,,
\ee
that separates the two channels through which $\bar N_L$ grows. Since the bubbles contributing to $\mathcal{D}_L$ follow a Poisson process in $\tilde\eta_j$ with mean $\bar N_L(\tilde\eta_j)$, the probability distribution of $\tilde\eta_j$ is~\cite{Lewicki:2024ghw}
\be \label{eq:p_etaj}
    p_{\tilde\eta}(\tilde\eta_j;L) = \frac{\td \bar{N}_L(\tilde\eta_j)}{\td \tilde\eta_j}\, \frac{\bar{N}_L(\tilde\eta_j)^{j-1}}{(j-1)!}\, e^{-\bar{N}_L(\tilde\eta_j)} \,.
\ee
The left panel of Fig.~\ref{fig:nuc_walls} shows the distribution~\eqref{eq:p_etaj} for several $j$. Its relative width falls as $j^{-1/2}$, so late bubbles arrive almost deterministically, and the distribution approaches a Dirac delta in the limit $j\to\infty$.

Since we track bubbles by the times $\tilde \eta_j$ at which they start affecting $\mathcal D_L$, and not the times $\eta_j$ at which they nucleate, the probability distribution of their nucleation distance $d_j$ given $\tilde\eta_j$ is composed of two terms,
\bea \label{eq:pd}
    p_d(d_j \,|\, \tilde\eta_j, L) &= \left[\frac{\td \bar N_L(\tilde\eta_{j})}{\td\tilde\eta_{j}}\right]^{-1} 4\pi d_j^2 \Big[\Gamma(\tilde\eta_{j}) a(\tilde\eta_{j})^4\,\Theta(L-d_j) \\
    &\qquad + \int_{-\infty}^{\tilde\eta_{j}}\!\td\eta_j\,\Gamma(\eta_j)\, a(\eta_j)^4\, \delta_D\!\bigl(d_j - L - R(\tilde\eta_{j};\eta_j)\bigr)\,R'(\tilde\eta_{j};\eta_j) \Big] \,,
\eea
mirroring those in Eq.~\eqref{eq:dNLdeta}. The first counts bubbles nucleated inside the domain, at $d_j<L$ and the second counts bubbles nucleated outside it, at $d_j>L$, with the relation between the nucleation distance and the nucleation time given by~\eqref{eq:Rapprox}. The right panel of Fig.~\ref{fig:nuc_walls} shows the distribution of the nucleation distance averaged over the arrival time,
\be \label{eq:p_dj}
    p(d_j;L) = \int\!\td\tilde\eta_j\, p_{\tilde\eta}(\tilde\eta_j;L)\, p_d(d_j\,|\,\tilde\eta_j,L) \,.
\ee
It rises roughly as $d_j^2$ inside the ball and falls off beyond it, since a bubble from a distance $d_j>L$ must have nucleated earlier, when the nucleation rate $\Gamma(\eta)$ was lower. The tail shortens with $j$, because later bubbles arrive at a larger scale factor, where the same comoving distance corresponds to a longer cosmic time.

\subsection{Sampling nucleation histories}
\label{sec:Fk}

Following Ref.~\cite{Lewicki:2024ghw}, we split each source between the first $j_c$ bubbles that nucleate inside $\mathcal{D}_L$ or cross into it, and all later bubbles. The false-vacuum fraction splits as a product and the other sources as a sum,
\be \label{eq:F_L_split}
    F_L = F_L^{(\le j_c)}\, F_L^{(> j_c)} \,, \qquad
    \langle X \rangle_L = \langle X \rangle_L^{(\le j_c)} + \langle X \rangle_L^{(> j_c)} \,.
\ee
The first $j_c$ bubbles dominate the local dynamics and are tracked one by one, with times $\tilde\eta_j$ drawn from the rate~\eqref{eq:dNLdeta} and distances $d_j$ from the distribution~\eqref{eq:pd}. The many later bubbles arrive at nearly fixed times, so for $j_c$ large enough they are replaced by their ensemble average (Appendix~\ref{app:late_time}), which keeps the cost manageable. 

\begin{figure}
\centering\includegraphics[width=0.86\textwidth]{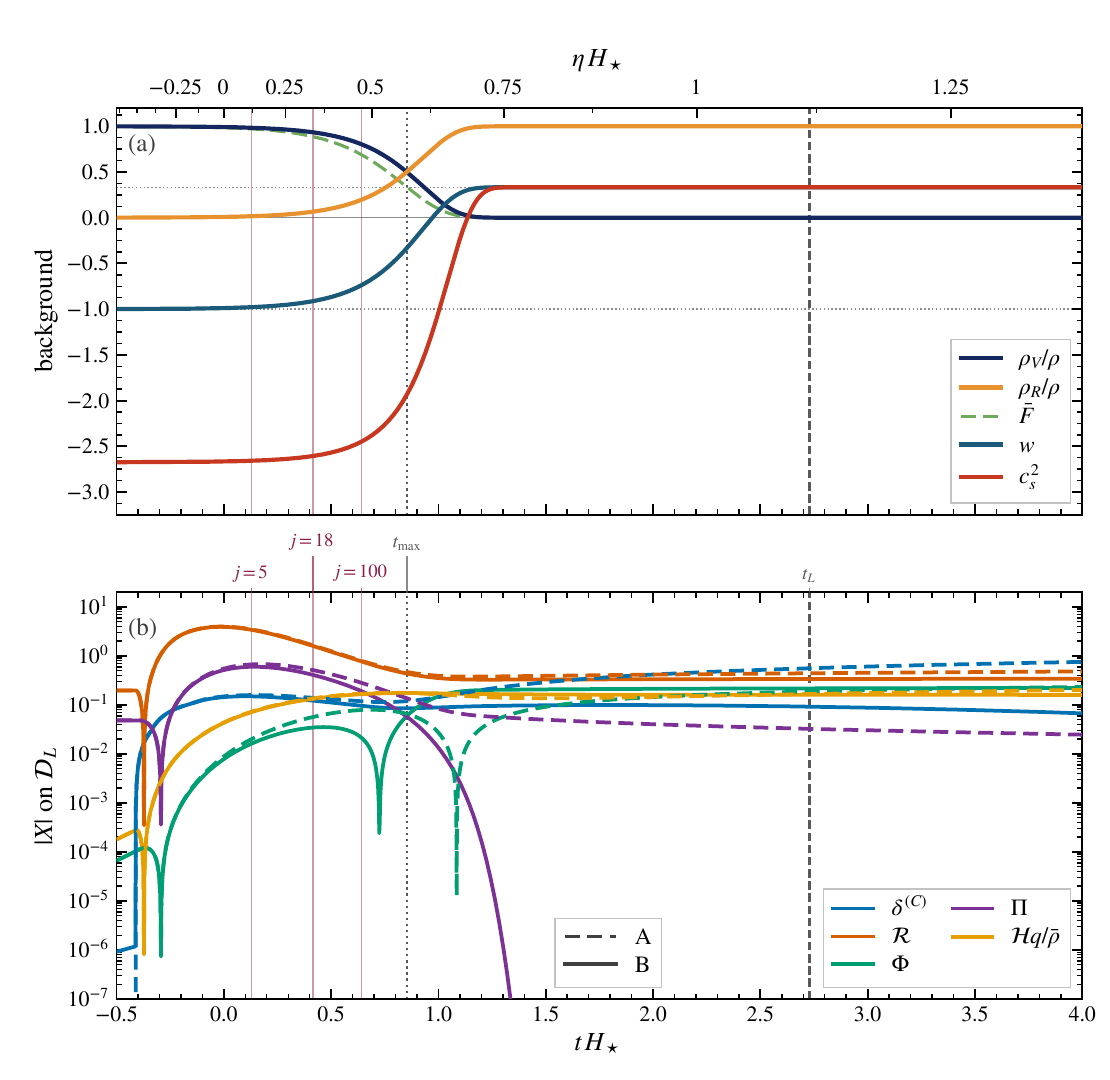}
\caption{Evolution of the background quantities (panel a)  and one realisation of the evolution of perturbations in a ball of comoving radius $L\,\mathcal H_{\max}=1.9$ for $\beta/H_\star=5$. The top axis of (a) gives the conformal time, normalised as in Fig.~\ref{fig:sigmagamma_avg}, and the labels above (b) name the vertical lines: $t_{\max}$ (dotted), the re-entry $t_L$ (dashed), and the nucleation of the walls $j=5$, $18$ and $100$ of Fig.~\ref{fig:sigmagamma_avg}, which nucleate inside $\mathcal D_L$. Panel (b) also shows the momentum $\langle q\rangle_L$ evolved with Eq.~\eqref{eq:Euler}, rescaled as $\mathcal H\langle q\rangle_L/\bar\rho=(\delta^{(N)}-\delta^{(C)})/3$, Eq.~\eqref{eq:gauge_rel}.}
\label{fig:bkg_and_pert}
\end{figure}

\begin{figure}
\centering\includegraphics[width=\textwidth]{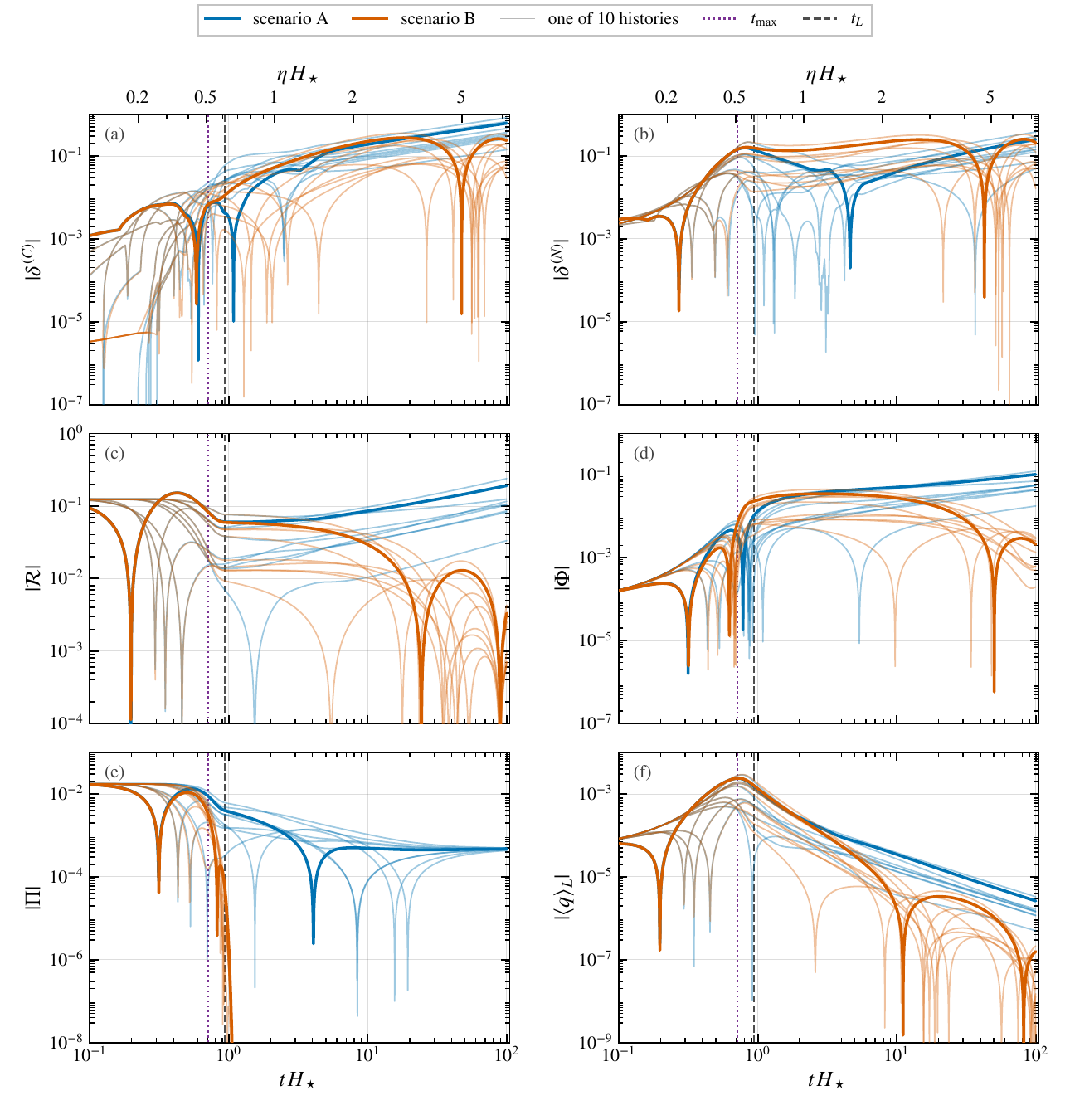} 
\caption{Panels (a)--(f): $\delta^{(C)}$, $\delta^{(N)}$, $\mathcal R$, $\Phi$, $\Pi$ and $\langle q\rangle_L$ against $t$ for scenarios A~\eqref{eq:sysA} and B~\eqref{eq:sysB}, at $\beta/H_\star=8$ and $L\,\mathcal H_{\max}=1.11$. The top axis of (a) and (b) gives the conformal time, normalised as in Fig.~\ref{fig:cg_window}. Ten nucleation histories are drawn faint and one opaque, and each history feeds the same bubble catalogue to both closures. Vertical lines mark $t_{\max}$ (purple dotted) and the re-entry $t_L$ (grey dashed), Eqs.~\eqref{eq:tmax_def} and~\eqref{eq:tL_general}. Downward spikes are sign changes on the logarithmic axis.}
\label{fig:scenarioAB_ensemble}
\end{figure}

We take $j_c=100$ for the histories of Figs.~\ref{fig:bkg_and_pert} and~\ref{fig:scenarioAB_ensemble}, and $j_c=1.5\times10^4$ for the power spectrum of Sec.~\ref{sec:PR_spectrum}. For the compaction profiles of Sec.~\ref{sec:pbh_abundance}, $j_c$ is set on the largest ball to $1.5\times10^4$ in scenario~B and between $3.1\times10^4$ and $1.4\times10^5$ in scenario~A. The histories evolved on a single scale in Sec.~\ref{sec:pbh_abundance} track every bubble that reaches the ball. The equations are integrated on a grid uniform in cosmic time, with step $\Delta t \sim 10^{-3} H_\star^{-1}$, and the distribution of the nucleation distance, Eq.~\eqref{eq:pd}, is tabulated in $2\times10^4$ bins out to the largest distance from which a wall can reach the ball by the end of the evolution. For the power spectrum of Sec.~\ref{sec:PR_spectrum}, the time step is $1.8\times10^{-3}H_\star^{-1}$.

For the late bubbles, $j>j_c$, we evaluate the wall energy of Eq.~\eqref{eq:sigmgamma_avg} with the background false-vacuum fraction $\bar F$ in place of $F_L^{\neq j}$ (Appendix~\ref{app:late_time}). Then $\langle X\rangle_L^{(>j_c)}$ is the same in every history, apart from the number of late bubbles drawn on the largest balls of Sec.~\ref{sec:PR_spectrum}, and shifts $\delta^{(C)}$ by a common amount, which matters for collapse but not for the power spectrum. This assumes that the late bubbles, which nucleate and collide mostly outside $\mathcal D_L$, see the background false-vacuum fraction. Using $F_L$ instead would treat them like the first $j_c$ bubbles, whose wall energy depends on $F_L$ wherever they nucleate, and would raise the tail of $\delta^{(C)}$ in scenario~A.\footnote{We have checked on 256 histories at $\beta/H_\star=5$, evolved with the settings of the precise sample of Sec.~\ref{sec:pbh_abundance}, that with $F_L$ in place of $\bar F$ for the late bubbles the largest collapse ratios rise by ten to fifteen percent in scenario~A and by about one percent in scenario~B.}

Figure~\ref{fig:bkg_and_pert} shows one realisation. The background goes from vacuum domination, $w=-1$, to radiation, $w=1/3$ and $c_s^2=1/3$, while the bubbles source the perturbations. The two closures agree until collisions matter and then differ in the anisotropic stress of the collided fragments, which scenario~A keeps through free streaming and scenario~B removes. The difference reaches the density contrast and the metric, while $\mathcal R$ is comparatively insensitive to the closure.

To visualize how the choice of momentum closure impacts the evolution of perturbations, we need to distinguish it from Poisson fluctuations in bubble nucleation. Figure~\ref{fig:scenarioAB_ensemble} presents the results of applying both closures to ten random nucleation histories at $\beta/H_\star=8$. The statistics of the perturbations agree until the ball re-enters the horizon at $t_L$, Eq.~\eqref{eq:tL_general}. After $t_L$, scenario~A grows monotonically while scenario~B oscillates at a roughly constant amplitude, so the separation comes from the closure, not from the randomness in the bubble nucleation.

\section{Curvature power spectrum}
\label{sec:PR_spectrum}

\subsection[Variance of the curvature perturbation]{Variance of the curvature perturbation}
\label{sec:PR_variance}

The comoving curvature perturbation averaged over the ball is
\be \label{eq:R_def}
    \langle\mathcal{R}\rangle_L = \langle\Psi\rangle_L - \frac{\mathcal H}{\bar\rho+\bar p}\,\langle q\rangle_L \,,
\ee
with $\langle q\rangle_L$ the momentum density, evolved with Eq.~\eqref{eq:Euler}. We compute the spectrum in both scenarios, which share the nucleation histories. We evolve $N_{\rm ens}\simeq10^4$ histories for each of 13 radii spaced logarithmically over $1.6\times10^{-2}\leq L\mathcal H_{\max}\leq10^{3}$, at $\beta/H_\star=4$ to $8$, $13$ and $20$. Smaller balls are crossed by a wall within a few time steps and are not resolved. We read $\langle\mathcal R\rangle_L$ at the horizon crossing $t_L$ of each ball, Eq.~\eqref{eq:tL_general}, and at $2t_{\max}$ for the balls with $L\mathcal H_{\max}<1$, which never leave the horizon.

The balls with $L\mathcal H_{\max}\geq10$ hold up to $10^9$ bubbles, nearly all beyond the first $j_c$. If these late bubbles entered only through their mean, Sec.~\ref{sec:Fk}, their number in the ball would be the same in every history, and $\sigma_\mathcal R$ would be too small. We therefore compute the impact of the late bubbles on the false vacuum fraction by drawing the number of these nucleating inside the ball at each time step from a Poisson distribution, with the mean set by Eq.~\eqref{eq:dNLdeta}. This makes $\sigma_\mathcal R$ independent of $j_c$.

Over $N_{\rm ens}$ histories the mean of $\langle\mathcal R\rangle_L$ vanishes up to sampling noise, $\mathcal{O}(\sigma_\mathcal R/\sqrt N_{\rm ens})$, and its variance is
\be \label{eq:sigmaR_def}
    \sigma_\mathcal{R}^2(L) = \big\langle \langle \mathcal{R}\rangle_L^2 \big\rangle_{\rm ens} \,,
\ee
We define the dimensionless power spectrum $\mathcal{P}_\mathcal{R}(k)$ through the two-point function, $\big\langle \mathcal{R}_{\vec k} \mathcal{R}_{\vec k'}^{*} \big\rangle \equiv (2\pi)^3\,\delta^{(3)}(\vec k - \vec k')\, 2\pi^2\,\mathcal{P}_\mathcal{R}(k)/k^3$. The variance of the curvature perturbation smoothed over a spherical domain of radius $L$ is then
\be \label{eq:sigmafromP}
    \sigma_\mathcal{R}^2(L) = \int\!\td\ln k\,\mathcal{P}_\mathcal{R}(k)\,W^2(kL) \,,
    \qquad 
    W(x) = \frac{3\left(\sin x - x\cos x\right)}{x^3} \,,
\ee
where $W$ is the Fourier transform of the top-hat window defining the ball average. This relation holds for any statistically homogeneous and isotropic field, Gaussian or not.

\subsection[Fit of the spectrum]{Fit of the spectrum}
\label{sec:PR_fit}

Recovering $\mathcal P_\mathcal R$ from Eq.~\eqref{eq:sigmafromP} is ill-conditioned. The window passes every mode with $kL\lesssim1$ and suppresses shorter ones only as a power,
\be \label{eq:W_limits}
    W^2(kL) \simeq 
    \begin{cases}
        1-(kL)^2/5\,, & kL \ll 1 \,,\\
        9\cos^2(kL)/(kL)^4\,, & kL \gg 1 \,,
    \end{cases}
\ee
so $\sigma^2_\mathcal R(L)$ is close to the power integrated up to $k\sim1/L$, and a direct inversion amounts to differentiating noisy data. We therefore parametrise the spectrum and fit the variances it implies to the measured ones.

\begin{figure}
\centering
\includegraphics[width=\textwidth]{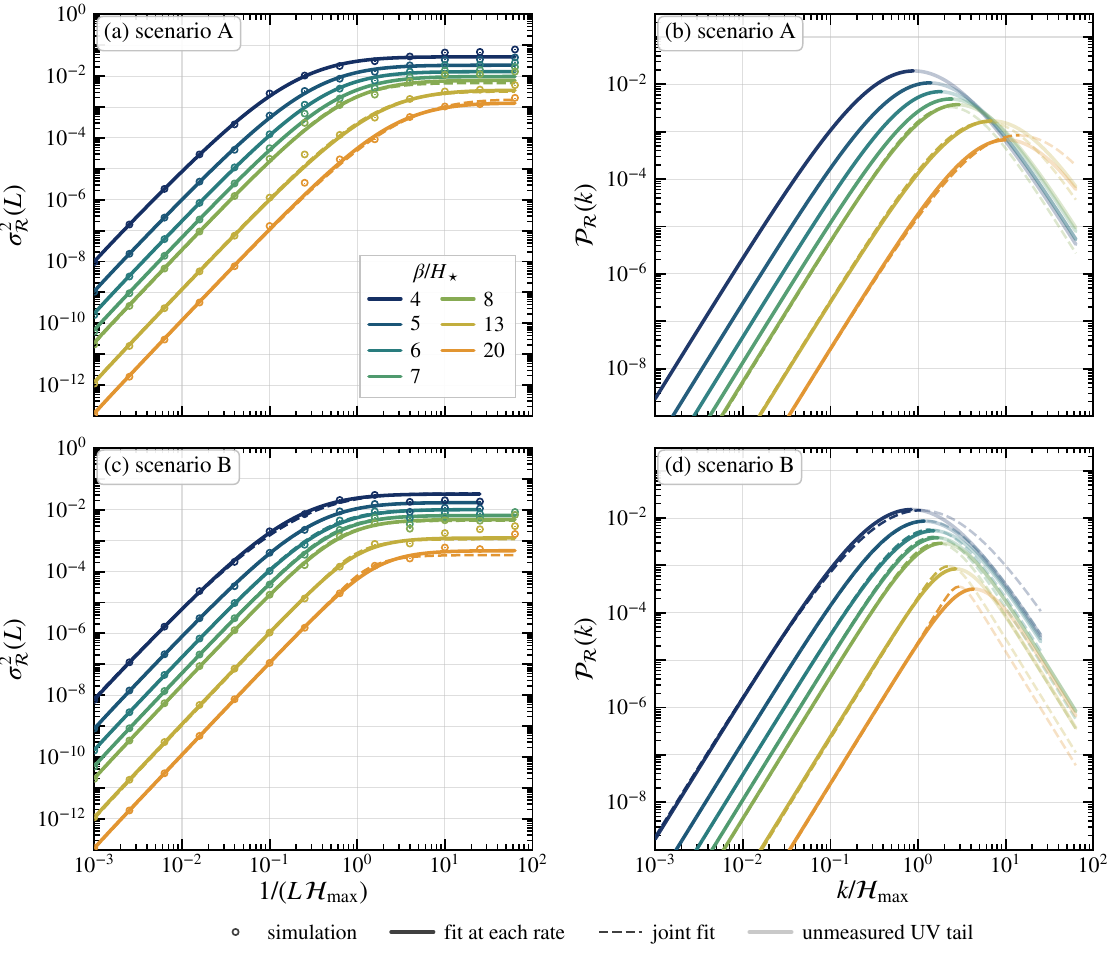}
\caption{Fit of the curvature power spectrum in scenarios~A (a, b) and~B (c, d). (a, c) Variance $\sigma_\mathcal R^2(L)$ measured in the simulations (circles), and the variance implied by the power spectrum fitted at each rate (solid lines) and by the joint fit of Eq.~\eqref{eq:PR_coeffs} (dashed lines, joint fit over rates  $\beta/H_\star\geq8$ in scenario~A). (b, d) The corresponding spectra, Eq.~\eqref{eq:PR_fit} with $n_{\rm UV}=3$. Above each peak the lines are faded, because the variance itself does not fix $n_{\rm UV}$.}
\label{fig:PR_fitfunc}
\end{figure}

We take a broken power law with the causal tail $\mathcal P_\mathcal R\propto k^3$ in the infrared, a peak near the mean bubble separation, and a decay $k^{-n_{\rm UV}}$ above it,
\be \label{eq:PR_fit}
    \mathcal P_\mathcal{R}(k) = \mathcal P_{\rm peak}\,
    \frac{(3+n_{\rm UV})^{\omega}}{\bigl[n_{\rm UV}\,(k/k_p)^{-3/\omega}+3\,(k/k_p)^{n_{\rm UV}/\omega}\bigr]^{\omega}}\,.
\ee
with peak height $\mathcal P_{\rm peak}$, position $k_p = \kappa_{\rm p} \mathcal H_{\max}$ and width $\omega$, each a power law in $\beta/H_\star$. We fix $n_{\rm UV}=3$~\cite{Elor:2023xbz}, which the variance does not constrain in scenario~B. The amplitudes and exponents $\boldsymbol\theta$ of the three power laws are fitted to the measured variances through Eq.~\eqref{eq:sigmafromP}, by minimising the fractional deviation
\be \label{eq:PR_weights}
    \chi^2(\boldsymbol\theta) = \sum_{i,j} w_{ij}^2 \left[ \frac{\sigma^2_{\mathcal R,\mathrm{fit}}(L_i;\beta_j/H_\star,\boldsymbol\theta)}{\sigma^2_{\mathcal R,\mathrm{sim}}(L_i;\beta_j/H_\star)} - 1 \right]^2 ,
\ee
so that every bin counts alike although the variance spans many decades. The weight $w_{ij}$ falls smoothly from $1$ to $0$ above $k=15\,\mathcal H_{\max}$, where the variance has saturated in scenario~B. Bins where the measured variance decreases with $k$, which a cumulative variance cannot do, get $w_{ij}=0.05$. 
% The best fits,
% \bea \label{eq:PR_coeffs}
%     \text{A:}\quad &\mathcal P_{\rm peak} = 0.39\,(\beta/H_\star)^{-2.14} \,, &&
%     \kappa_{\rm p} = 1.2\,(\beta/H_\star)^{0.62} \,, &&
%     \omega = 21\,(\beta/H_\star)^{-0.54} \,, \\
%     \text{B:}\quad &\mathcal P_{\rm peak} = 0.37\,(\beta/H_\star)^{-2.23} \,, &&
%     \kappa_{\rm p} = 0.27\,(\beta/H_\star)^{0.80} \,, &&
%     \omega = 67\,(\beta/H_\star)^{-1.75} \,,
% \eea
% valid for $\beta/H_\star\in[4,20]$ in scenario~B and $[8,20]$ in scenario~A, \R{are} shown in Fig.~\ref{fig:PR_fitfunc}. As the rate grows the peak moves to shorter scales and narrows. In scenario~A the variance still grows on the smallest balls we resolve, so above $k\sim\mathcal H_{\max}$ the spectrum stays nearly flat. Left free, $n_{\rm UV}$ goes to zero and the position of the maximum is not determined. The peak position and width of scenario~A in Eq.~\eqref{eq:PR_coeffs} therefore follow from the choice $n_{\rm UV}=3$ rather than from the data. The slowest rate does not follow the power laws of the faster ones, and its own fit gives $\mathcal P_{\rm peak}=0.025$, $\kappa_{\rm p}=0.93$ and $\omega=6.2$ at $\beta/H_\star=4$. On the largest balls the two scenarios agree, since they share the histories and differ only after the walls collide.

The best fits,
\bea \label{eq:PR_coeffs}
    \text{A:}\quad &\mathcal P_{\rm peak} = 0.076\,(\beta/H_\star)^{-1.51} \,, &&
    \kappa_{\rm p} = 0.038\,(\beta/H_\star)^{1.98} \,, &&
    \omega = 1.5\,(\beta/H_\star)^{0.49} \,, \\
    \text{B:}\quad &\mathcal P_{\rm peak} = 0.35\,(\beta/H_\star)^{-2.30} \,, &&
    \kappa_{\rm p} = 0.45\,(\beta/H_\star)^{0.62} \,, &&
    \omega = 53\,(\beta/H_\star)^{-1.42} \,,
\eea
valid for $\beta/H_\star\in[4,20]$ in scenario~B and $[8,20]$ in scenario~A, are shown in Fig.~\ref{fig:PR_fitfunc}. As the rate grows, the peak moves to shorter scales, and in scenario~B it narrows. In scenario~A, the variance still grows on the smallest balls we resolve, so above $k\sim\mathcal H_{\max}$ the spectrum stays nearly flat. Left free, $n_{\rm UV}$ goes to zero, and the position of the maximum is not determined. The peak position and width of scenario~A in Eq.~\eqref{eq:PR_coeffs} therefore follow from the choice $n_{\rm UV}=3$ rather than from the data. The rates $\beta/H_\star\leq6$ do not follow the power laws of the faster ones, and the own fit at $\beta/H_\star=4$ gives $\mathcal P_{\rm peak}=0.019$, $\kappa_{\rm p}=0.89$ and $\omega=6.4$.

\begin{figure}
\centering\includegraphics[width=\textwidth]{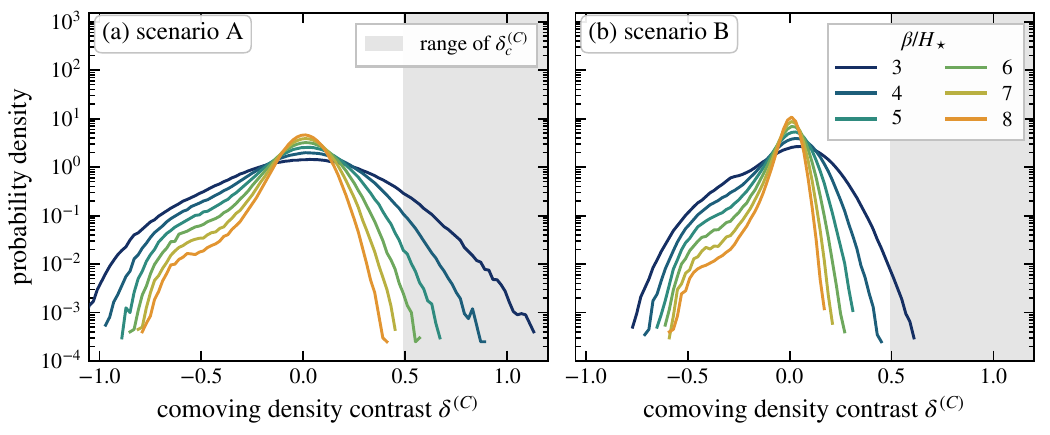}
\caption{Probability density of the linear comoving density contrast $\delta^{(C)}$ on the ball $L\mathcal H_{\max}=1/0.8$, read at its horizon crossing, in scenarios~A (a) and~B (b), one curve per rate from $\beta/H_\star=3$ (dark) to $8$ (light). This ball is the scale $L_\star$ of the fast estimate. Each curve uses $10^6$ histories, and bins holding fewer than five histories are not shown. The grey band is the range $[0.490,\,4/3]$ of the linear collapse threshold $\delta^{(C)}_c$ of Eq.~\eqref{eq:dc_linear}, set by the shape of the profile.}
\label{fig:pdf_deltaC}
\end{figure}

The spectrum fixes only the variance, and the perturbations are far from Gaussian. $\mathcal R$ carries a heavy positive tail and $\delta^{(C)}$ a negative one, both growing with $\beta/H_\star$. Figure~\ref{fig:pdf_deltaC} shows the distribution of $\delta^{(C)}$ on one ball at its horizon crossing. Slower transitions give broader distributions, and scenario~A is broader than scenario~B at every rate. The upper tail, which decides collapse, falls below a Gaussian of the same width, most strongly in scenario~B. Section~\ref{sec:pbh_abundance} therefore computes the PBH abundance from the measured distribution of $\delta^{(C)}$ and the corresponding profile-dependent collapse thresholds, rather than inferring it from $\mathcal P_\mathcal R$.

\subsection[Comparison with earlier works]{Comparison with earlier works}
\label{sec:PR_comparison}

Two earlier works compute $\mathcal P_\mathcal{R}$ for a first-order transition, and ours departs from each at a different step. Reference~\cite{Lewicki:2024ghw} does not solve for the metric perturbations. It builds the density contrast from the false-vacuum fraction and the radiation at horizon re-entry, and converts it with the relation valid in the radiation era~\cite{Harada:2015yda,Young:2019yug},
\be \label{eq:R_delta_sh}
    \delta^{(C)}_k=\frac49\left(\frac{k}{\mathcal H}\right)^{2}\mathcal R_k 
    \quad 
    \xrightarrow{\;k=\mathcal H\;}
    \quad 
    \mathcal R=\frac94\,\delta^{(C)}\,.
\ee
This relation holds for modes well outside the horizon, whereas the modes that carry the abundance here re-enter within a fraction of an $e$-fold of percolation. We instead obtain $\mathcal R=\Psi-v$ directly from the linearised Einstein equations~\eqref{eq:linpert}, so no gauge conversion is required.

Reference~\cite{Franciolini:2025ztf} treats the perturbations covariantly and measures the same $\sigma_\mathcal{R}^2(L)$, but assumes $\mathcal P_\mathcal{R}\propto k^3$ across the whole window, which reduces the inversion to one number per scale,
\be \label{eq:FGJ_inversion}
    \mathcal P_\mathcal{R}(k=1/L)\;\simeq\;\frac{2\,\sigma_\mathcal{R}^2(L)}{3\pi}\,,
    \qquad
    \frac{3\pi}{2}=\int\!\td\ln k\,(kL)^3\,W^2(kL)\,.
\ee
At slow rates the broad peak already lies inside the window, where the fitted shape~\eqref{eq:PR_fit} makes the integral smaller than $3\pi/2$. Equation~\eqref{eq:FGJ_inversion} then understates $\mathcal P_\mathcal{R}$ at the smoothing scale, with the largest discrepancy at the slowest rates. Our calculation resolves this peak using Eqs.~\eqref{eq:PR_fit}--\eqref{eq:PR_coeffs}, while retaining the gauge treatment of Ref.~\cite{Franciolini:2025ztf}.

\section{Primordial black hole abundance}
\label{sec:pbh_abundance}

We use the comoving density contrast derived in Sec.~\ref{sec:wall_closures} to determine the PBH abundance produced by the phase transition. The calculation requires identifying the scales that collapse and determining the corresponding thresholds, which depend on the density profiles generated by individual nucleation histories. We first introduce the compaction function and the collapse criterion, and then use them to calculate the PBH mass function and abundance. We also examine how the history dependence affects the resulting bound on the reheating temperature and compare with previous results.

\subsection{Compaction and the collapse threshold}
\label{sec:compaction_threshold}

Whether an overdensity collapses into a black hole is determined by the compaction function $C$, twice the mass excess inside a sphere divided by its areal radius~\cite{Shibata:1999zs}, and collapse criteria are stated in terms of it~\cite{Musco:2018rwt,Escriva:2019phb,Musco:2020jjb,Escriva:2021aeh}. For a spherically symmetric perturbation on super-horizon scales, in a background of constant equation of state $w$, the gradient expansion~\cite{Harada:2015yda,Young:2019yug,Musco:2020jjb} gives~\cite{Kawasaki:2019mbl,Young:2019yug,DeLuca:2019qsy}
\be \label{eq:compaction_nl}
    C(L) = C_{\rm lin}(L) - \frac{C_{\rm lin}(L)^2}{4f}\,, \qquad
    C_{\rm lin}(L) = \bigl[\mathcal H(t)\,L\bigr]^2\,\delta_L^{(C)}(t)\,, \qquad
    f=\frac{3(1+w)}{5+3w}\,,
\ee
with $\delta^{(C)}_L$ the comoving density contrast averaged over the sphere of comoving radius $L$, i.e.\ $\delta^{(C)}_L = \langle\delta^{(C)}\rangle_L$. The factor $f$ is also the largest attainable compaction and enters the analytic threshold of Refs.~\cite{Harada:2013epa,Escriva:2020tak}. We take the radiation value $f=2/3$, as for the thresholds below.

Following the standard prescription, we evaluate the collapse criterion on the compaction at its maximum rather than at a fixed smoothing radius~\cite{Musco:2018rwt,Escriva:2019phb,Musco:2020jjb,Escriva:2020tak}, at horizon re-entry. For each history, we evaluate the compaction of every ball that re-enters, $L\mathcal H_{\max}>1$, at its own re-entry time $t_L$, Eq.~\eqref{eq:tL_general}, and take the collapse scale to be the one where it peaks,
\be \label{eq:Lmax_def}
    L_{\max} = \operatorname*{arg\,max}_{L\,\geq\,\mathcal{H}_{\max}^{-1}}\, C(L,t_L)\,.
\ee
The density contrast on the collapse scale at its re-entry is $\delta^{(C)}\equiv\langle\delta^{(C)}\rangle_{L_{\max}}(t_{L_{\max}})$, and we write $t_L$ for $t_{L_{\max}}$ hereafter. We evaluate the profile on 26 radii spaced logarithmically over $0.92\leq L\mathcal H_{\max}\leq2.95$. The profile at scale $0.92\, L \mathcal H_{\max}$, which never crosses the horizon, is included since we require also the $L$-dependence of the compaction at $t_L$.

Collapse requires $C\ge C_c$, with a threshold $C_c$ that is not universal. In a radiation background, the collapse threshold is determined by the shape of the compaction profile near its maximum~\cite{Escriva:2019phb}. This dependence is parametrised by
\be
    \mathcal Q \equiv -\,\frac{C''(L_{\max})\,L_{\max}^2}{4\,C(L_{\max})}\,,
    \label{eq:q_shape}
\ee
called $q$ in Ref.~\cite{Escriva:2019phb}, where $C''$ is obtained from a quadratic fit to the profile $C(L,t_{L_{\max}})$ around its maximum, using the fitting interval $|\ln(L/L_{\max})|<0.35$. The corresponding collapse threshold is~\cite{Escriva:2019phb}
\be \label{eq:egs_threshold}
    C_c = \frac{4}{15}\,\frac{e^{-1/\mathcal Q}\,\mathcal Q^{\,1-5/(2\mathcal Q)}}{\Gamma\!\left(\tfrac{5}{2\mathcal Q}\right)-\Gamma\!\left(\tfrac{5}{2\mathcal Q},\tfrac{1}{\mathcal Q}\right)}\,,
\ee
with $\Gamma(a,x)$ the upper incomplete gamma function. The threshold ranges from $2/5$ at $\mathcal Q\to0$ to $2/3$ at $\mathcal Q\to\infty$. At the collapse scale $\mathcal H(t_L)L_{\max}=1$, so the linear compaction is the density contrast itself. Writing $\delta\equiv\delta^{(C)}$ for it, and $\delta_c$ for its threshold, Eq.~\eqref{eq:compaction_nl} relates the linear and non-linear quantities as
\be \label{eq:C_delta_map}
    C_{\rm lin}=\delta\,,\qquad C=\delta-\frac{\delta^{2}}{4f}\,,\qquad C_c=\delta_c-\frac{\delta_c^{2}}{4f}\,.
\ee
The map grows monotonically up to $\delta=2f$, where $C$ reaches its maximum $f$, so the collapse criterion $C\ge C_c$ is equivalent to
\be \label{eq:dc_linear}
    \delta \ge \delta_c \equiv 2f\left[1-\sqrt{1-C_c/f}\,\right] \,.
\ee
Each history is thus compared with its own threshold rather than with a fixed value.

\begin{figure}
\centering
\includegraphics[width=\textwidth]{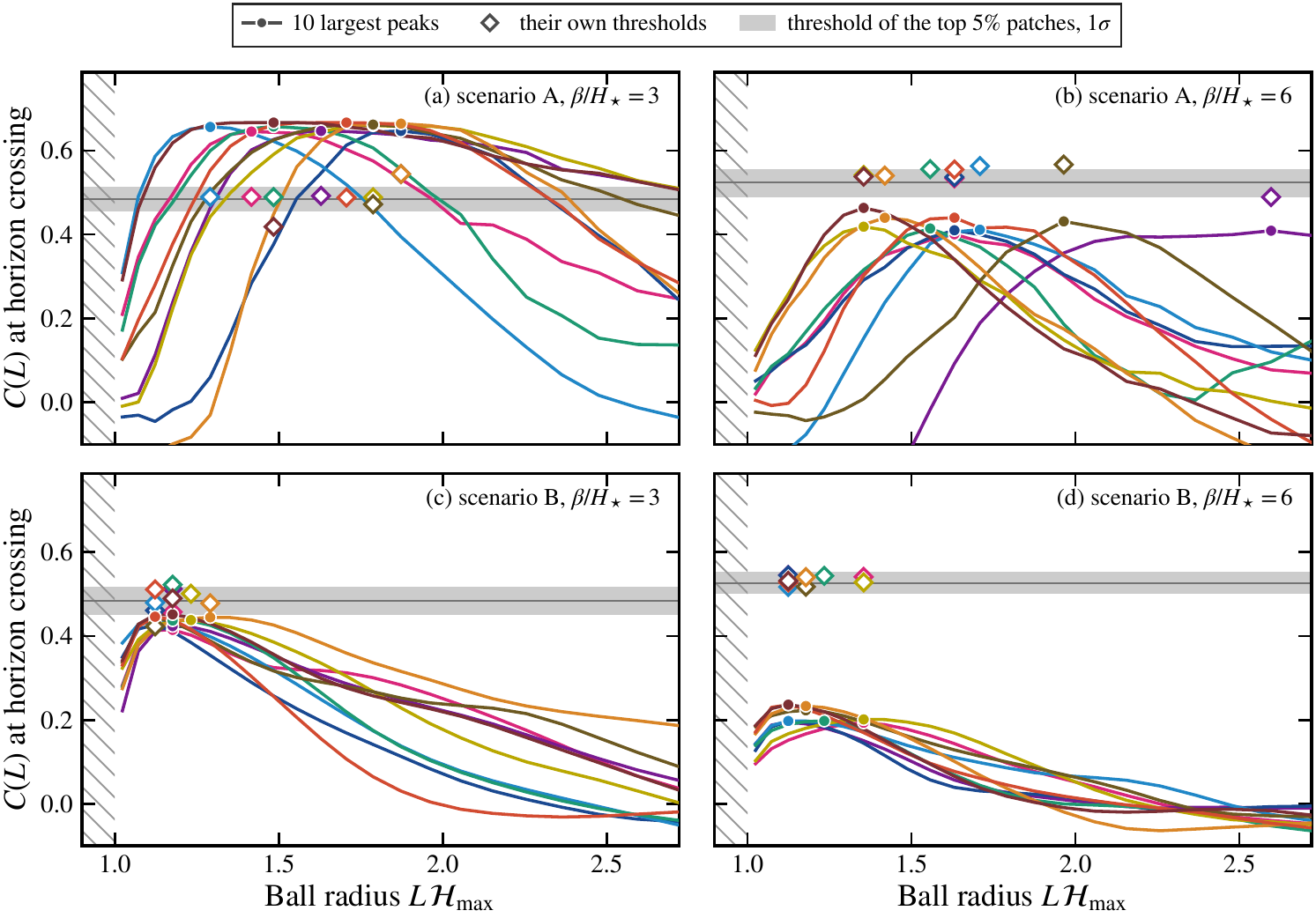}
\caption{Non-linear compaction $C(L)$ of each ball at its own horizon crossing, Eq.~\eqref{eq:compaction_nl}, against its radius in units of the smallest comoving Hubble radius, for the ten largest peaks of scenarios~A (a, b) and~B (c, d) at $\beta/H_\star=3$ and $6$. Dots mark $L_{\max}$ and diamonds the threshold $C_c$ of each history, Eq.~\eqref{eq:egs_threshold}. The band is the $1\sigma$ range of the threshold over the $5\%$ of histories with the largest $x$. Radii with $L\mathcal H_{\max}<1$ (hatched) never exit the horizon.}
\label{fig:compaction_betascan}
\end{figure}

\begin{figure}
\centering\includegraphics[width=\textwidth]{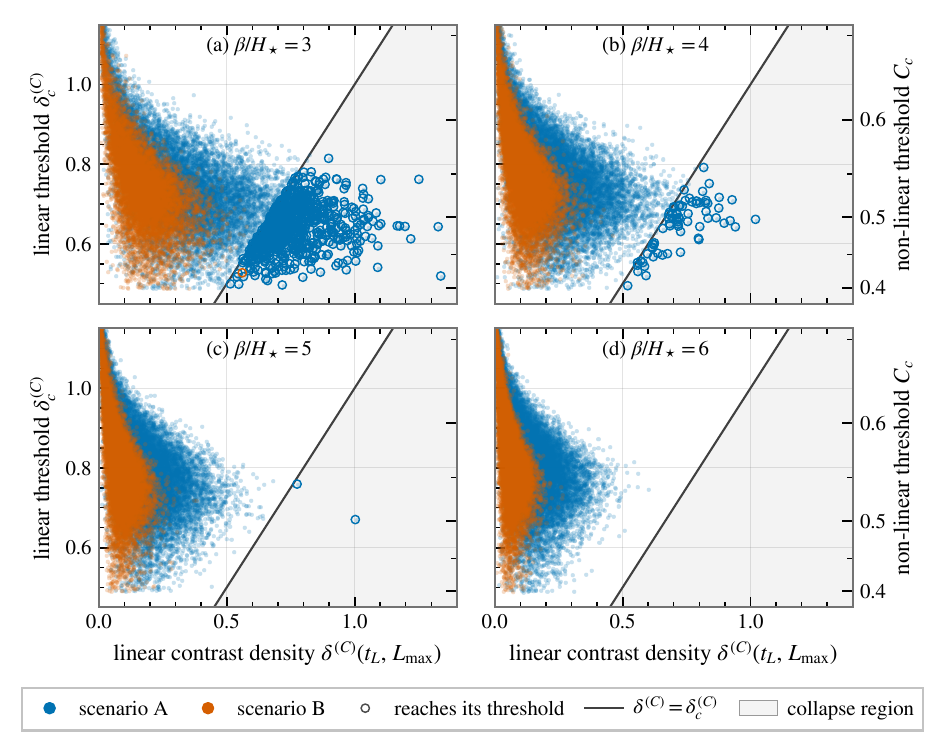}
\caption{Each history's own threshold $\delta^{(C)}_c$ against its own compaction
$\delta^{(C)}$, one panel per rate, $\beta/H_\star=3$ to $6$, for scenario~A (blue) and~B (orange), both with
the fluid threshold of Eq.~\eqref{eq:egs_threshold}, integrated on the same nucleation histories. Collapse is $\delta^{(C)}\geq\delta^{(C)}_c$,
the shaded half, and circled points reach it. The right axis reads the same threshold as the non-linear compaction $C_c$ of Eq.~\eqref{eq:C_delta_map}. Each panel shows the histories for which the threshold can be computed, obtained from $2.5\times10^4$ histories per rate in each scenario.}
\label{fig:dcc_vs_dc}
\end{figure}

Figure~\ref{fig:compaction_betascan} shows the profiles $C(L,t_L)$ of the ten histories with the largest peaks, at two rates in both scenarios, each with its collapse scale and threshold. In scenario~B the compaction peaks on the smallest scales that re-enter, $L_{\rm max}\mathcal H_{\max}\simeq1.1$--$1.3$, while in scenario~A the profiles are broader and peak on larger scales. At $\beta/H_\star=3$ the ten peaks of scenario~A all exceed their thresholds and approach the maximal compaction $f=2/3$, whereas those of scenario~B stay at or just below theirs, and at $\beta/H_\star=6$ none collapses. Figure~\ref{fig:dcc_vs_dc} shows the threshold of every history against its contrast on the collapse scale. The thresholds span most of the range $0.490\leq\delta_c\leq4/3$ allowed by Eqs.~\eqref{eq:egs_threshold} and~\eqref{eq:dc_linear}, and vary far more between histories than between rates or closures. They are anticorrelated with $\delta$, so the histories in the upper tail of $\delta$, which decide collapse, also have the lowest thresholds. Histories reach their own threshold only in scenario~A at $\beta/H_\star\leq5$, mostly at $3$, and once in scenario~B at $\beta/H_\star=3$. Everywhere else the abundance is extrapolated from the tail, as described below.

\paragraph{Validity in scenarios A and B.} The threshold of Eqs.~\eqref{eq:compaction_nl}--\eqref{eq:dc_linear} and the mass law of Sec.~\ref{sec:abundance_formula} are calibrated on a perfect fluid with $c_s^2=w$, in which pressure resists collapse through sound waves~\cite{Musco:2018rwt,Escriva:2019phb,Escriva:2020tak}. Scenario~B is such a fluid once its collided walls have turned into radiation. The vacuum still present at re-entry softens it and lowers the threshold~\cite{Harada:2013epa,Escriva:2020tak}, so the abundances of scenario~B are conservative.

In scenario~A the collided walls free-stream, and the medium carries anisotropic stress instead of sound waves. In the adiabatic mode of fully free-streaming radiation, this stress gives $\Psi=7\Phi/5$ on super-horizon scales~\cite{Kodama:1984ziu,Ma:1995ey,Hu:1998kj} and stiffens the medium, which should raise the threshold~\cite{Harada:2013epa}. Our histories do not carry this stress at re-entry, and the threshold for the stress they do carry needs a dedicated non-linear study~\cite{Rein:1998uf,Olabarrieta:2001wy,Akbarian:2014gna}. We therefore apply the fluid threshold and mass law to both scenarios, so that scenario~A gives an upper estimate of the abundance and scenario~B a lower one.

\subsection{Mass function and abundance}
\label{sec:abundance_formula}

A patch above threshold forms a PBH whose mass follows the critical scaling law~\cite{Choptuik:1992jv,Evans:1994pj,Koike:1995jm,Niemeyer:1997mt,Niemeyer:1999ak}
\be \label{eq:Mcrit}
    M(C) = \mathcal K\,M_{L_{\rm max}}\,(C-C_c)^{\gamma_{\rm c}}\,,
\ee
written in the compaction, the variable on which $\mathcal K$ and $\gamma_{\rm c}$ are calibrated~\cite{Musco:2018rwt,Escriva:2019phb}. The exponent $\gamma_{\rm c}\simeq0.36$ is set by the equation of state alone~\cite{Maison:1995cc,Evans:1994pj,Koike:1995jm,Musco:2008hv} and is unrelated to the wall Lorentz factor of Sec.~\ref{sec:wall_dyn}. The prefactor depends on the profile, with fits from $2.4$ to $12$~\cite{Niemeyer:1997mt,Niemeyer:1999ak,Franciolini:2022tfm}, and we take $\mathcal K\simeq3$. The mass scale is the horizon mass at re-entry,
\be
    M_{L_{\rm max}} = \frac{H_\star}{H(t_{L_{\max}})} M_\star\,, \qquad\qquad M_\star \simeq 0.05\,M_\odot\left[\frac{100}{g_\star}\right]^{1/2}\left[\frac{T_{\rm reh}}{\rm GeV}\right]^{-2}\,,
    \label{eq:MH_of_L}
\ee
with $M_\star$ the horizon mass at $H=H_\star$ and $T_{\rm reh}$ the reheating temperature after the transition. Using Eq.~\eqref{eq:C_delta_map}, the distance to the threshold is
\be \label{eq:Mcrit_linear}
    C-C_c = (\delta-\delta_c)\Bigl[1-\frac{\delta+\delta_c}{4f}\Bigr]
\ee
in terms of the linear density contrast.

A history with $\Delta\equiv C-C_c>0$ collapses to a PBH of mass $M=\mathcal K M_{L_{\rm max}}\Delta^{\gamma_{\rm c}}$, Eq.~\eqref{eq:Mcrit}. With $P(\Delta;L_{\rm max})$ the joint probability density of $\Delta$ and $\ln L_{\rm max}$ across histories, and $P(>\Delta;L_{\rm max})$ the corresponding survival function, the mass fraction in PBHs of mass $M$ per unit $\ln L_{\rm max}$ is~\cite{Carr:1975qj,Gow:2020bzo}
\bea \label{eq:beta_pbh}
    \beta(M;L_{\rm max}) &= \int_0^\infty\!{\rm d}\Delta\, \frac{M}{M_{L_{\rm max}}} P(\Delta;L_{\rm max}) \delta_D\!\left(\ln\frac{M}{M(\Delta)}\right)\\
    &= \frac{\mathcal K}{\gamma_{\rm c}} \Bigl[\frac{M}{\mathcal K M_{L_{\rm max}}}\Bigr]^{1+1/\gamma_{\rm c}} P\bigl(\Delta(M);L_{\rm max}\bigr)\,, \qquad\qquad 
    \Delta(M) = \Bigl[\frac{M}{\mathcal K M_{L_{\rm max}}}\Bigr]^{1/\gamma_{\rm c}}\,.
\eea
For $\delta>2f$ the compaction decreases with $\delta$ (type~II perturbations) and Eq.~\eqref{eq:Mcrit} does not apply. Such histories are too rare to affect the abundance, and we assign them the maximal mass by holding $C=f$.

After formation the PBHs redshift as matter and the background as radiation, so their share of the energy density grows as $a$ until matter-radiation equality. With constant $g_\star$ and $g_{\star s}$ between reheating and formation, the present mass function, the abundance per logarithmic mass interval, is~\cite{Lewicki:2024ghw}
\bea \label{eq:psi_M}
    \psi(M) &= \int\!{\rm d}\ln L_{\rm max}\, \beta(M;L_{\rm max}) \frac{\rho_R(T_{L_{\rm max}})}{\rho_c} \frac{s(T_0)}{s(T_{L_{\rm max}})} \\
    &\simeq \frac{2.0\times10^{8}}{h^{2}} \frac{g_\star}{g_{\star s}} \frac{T_{\rm reh}}{\rm GeV}\int\!{\rm d}\ln L_{\rm max} \beta(M;L_{\rm max}) \left[\frac{H(t_{L_{\rm max}})}{H_\star}\right]^{1/2},
\eea
where $\rho_c$ is the critical density, $s$ the entropy density, $T_{L_{\rm max}}$ the temperature at re-entry and $h$ the reduced Hubble constant. Integrating over mass gives the present abundance, $f_{\rm PBH}\equiv\Omega_{\rm PBH}/\Omega_{\rm DM}$ with
\bea \label{eq:Omega_PBH}
    \Omega_{\rm PBH} &= \int\!{\rm d}\ln M\;\psi(M) \\
    &\simeq \frac{2.0\times10^{8}}{h^{2}} \frac{g_\star}{g_{\star s}} \frac{T_{\rm reh}}{\rm GeV} \int\!{\rm d}\ln L_{\rm max} \left[\frac{H(t_{L_{\rm max}})}{H_\star}\right]^{1/2} \beta(L_{\rm max}) \,,
\eea
where the mass fraction formed per unit $\ln L_{\rm max}$ is
\bea \label{eq:beta_by_parts}
    \beta(L_{\rm max}) &\equiv \int\!{\rm d}\ln M\,\beta(M;L_{\rm max}) = \mathcal{K} \int_0^\infty\!{\rm d}\Delta\,\Delta^{\gamma_{\rm c}}\,P(\Delta;L_{\rm max}) \\
    &= \mathcal K\,\gamma_{\rm c}\!\int_0^\infty\!{\rm d}\Delta\, \Delta^{\gamma_{\rm c}-1} P(>\Delta;L_{\rm max})\,.
\eea
The last form, obtained by parts, involves only the survival function.

\paragraph{Precise abundance estimate.} For most values of $\beta/H_\star$, none of the nucleation histories generated reaches $\Delta=0$, so the survival function must be continued beyond the simulated range. We do this in the ratio
\be \label{eq:ratio_def}
    x\equiv\delta/\delta_c\,,
\ee
which compares each history with its own threshold, so that $\Delta>0$ is $x>1$. The abundance depends on the collapse scale only weakly, so for it we continue the survival integrated over the collapse scale, $P(>x)\equiv\int{\rm d}\ln L_{\rm max}\,P(>x;L_{\rm max})$, the fraction of all histories reaching the ratio above $x$ at the maximum of their compaction function, and fit it with a compressed exponential,
\be \label{eq:S_comp}
    P(>x) = P(>0)\,e^{-(x/x_0)^{c}}\,,
\ee
whose prefactor is the measured fraction $P(>0)$ and whose shape is fitted to the $1\%$ of histories with the largest $x$.

\begin{figure}
\centering\includegraphics[width=\textwidth]{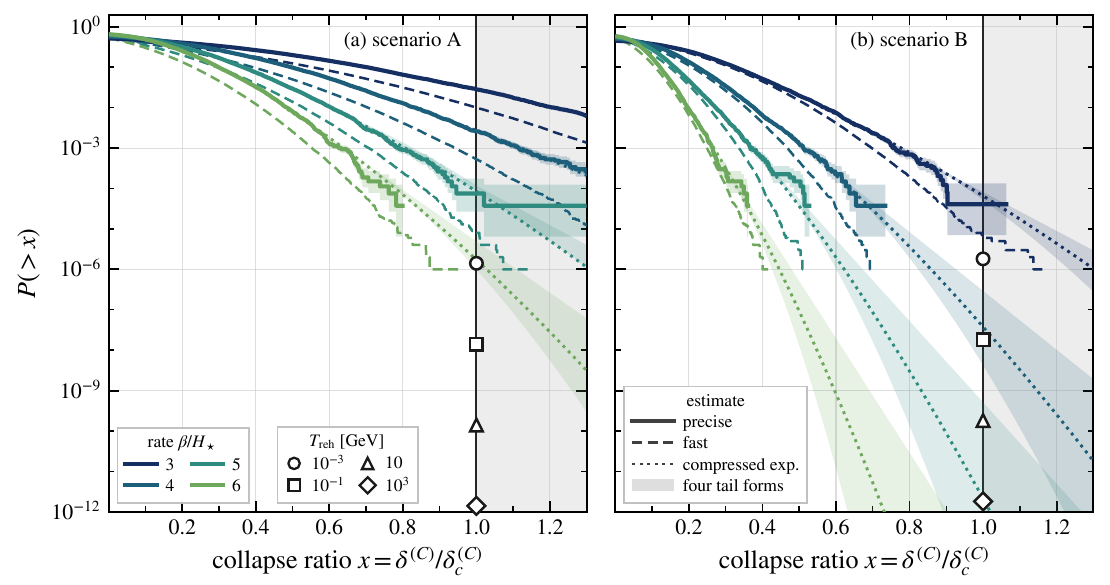}
\caption{Fraction $P(>x)$ of the histories attempted whose collapse ratio exceeds $x$, in scenario~A (a) and~B (b), on the same histories at $\beta/H_\star=3$ to $6$. PBHs form in the shaded region $x\geq1$. Solid lines are the precise estimate, each history on its own collapse scale and threshold, with its $1\sigma$ binomial uncertainty band, and dashed lines are the fast one. Dotted lines continue the precise survival to $x=1$ with the compressed exponential of Eq.~\eqref{eq:S_comp} fitted jointly over the rates, Eq.~\eqref{eq:joint_fit}, on the $1\%$ of histories with the largest $x$ and drawn from there, and the wider bands span the four forms of Eq.~\eqref{eq:tail_forms}. A curve passing above a marker on $x=1$ gives $f_{\rm PBH}>1$ at the reheating temperature of that marker.}
\label{fig:survival}
\end{figure}

Figure~\ref{fig:survival} shows the measured survival (solid) and its continuation (dotted). We run about $2.5\times10^4$ histories per rate. In about half of them the compaction has its maximum at an end of the range of scales we follow, where $\mathcal Q$ cannot be measured. These histories are assigned no value of $x$, but they are kept in the normalisation of $P(>x)$, so they count as non-collapsing. The measurement reaches the threshold $x=1$ in scenario~A up to $\beta/H_\star=5$ and in scenario~B only at $\beta/H_\star=3$, and ends well below it at the faster rates. We fit all rates at once, with an exponent $c$ linear in the transition rate and a scale $x_0$ fitted at each rate, Eq.~\eqref{eq:joint_comp}, and bracket the continuation with three other forms, from a pure exponential to a Gaussian (Appendix~\ref{app:tail}). Their spread (bands) grows with the rate and, at the faster rates, exceeds the statistical uncertainty by far.

For a single history, Eq.~\eqref{eq:Mcrit_linear} gives $\Delta=\delta_c\,(x-1)\bigl[1-\delta_c\,(x+1)/4f\bigr]$. To infer the value of $\Delta$ from the continued tail, which no longer distinguishes the histories, we neglect the spread of $\delta_c$ among those closest to collapse and replace it by its mean $\bar\delta_c$ over the $5\%$ of histories with the largest $x$,
\be \label{eq:Delta_of_x}
    \Delta(x)\simeq\bar\delta_c\,(x-1)\Bigl[1-\frac{\bar\delta_c\,(x+1)}{4f}\Bigr]\,.
\ee
Since $\Delta$ reaches its maximum at $x_f\equiv2f/\bar\delta_c$ and is held there, the total mass fraction, Eq.~\eqref{eq:beta_by_parts} integrated over the collapse scale, is
\bea \label{eq:beta_tot}
    \beta_{\rm PBH} &\equiv \int\!{\rm d}\ln L_{\rm max}\,\beta(L_{\rm max}) \\
    &\simeq \mathcal K\,\gamma_{\rm c}\,\bar\delta_c\!\int_1^{x_f}\!{\rm d}x\, \Bigl(1-\frac{\bar\delta_c\,x}{2f}\Bigr)\,\Delta(x)^{\gamma_{\rm c}-1}\,P(>x)\,.
\eea
The remaining dependence of Eq.~\eqref{eq:Omega_PBH} on $L_{\rm max}$ is the factor $[H(t_{L_{\rm max}})/H_\star]^{1/2}$, which we replace by its mean over the $1\%$ of histories with the largest $x$, $\xi\equiv\langle[H(t_{L_{\rm max}})/H_\star]^{1/2}\rangle\simeq0.6$ in scenario~A and $0.7$ in scenario~B. The abundance becomes
\be \label{eq:PBH_final}
    \Omega_{\rm PBH} \simeq \frac{2.0\times10^{8}\,\xi}{h^{2}}\, \frac{g_\star}{g_{\star s}}\,\frac{T_{\rm reh}}{\rm GeV}\;\beta_{\rm PBH}\,,
\ee
or $f_{\rm PBH}\simeq1.7\times10^{9}\,\xi\,(g_\star/g_{\star s})\,(T_{\rm reh}/{\rm GeV})\,\beta_{\rm PBH}$ for $\Omega_{\rm DM}h^2=0.12$. Equations~\eqref{eq:S_comp}, \eqref{eq:beta_tot} and~\eqref{eq:PBH_final}, with $P(>x)$ measured on the full compaction profiles of $2.5\times10^4$ histories per rate, constitute our precise estimate of the PBH abundance.

The mass function, in contrast, depends on the collapse scale directly, since larger scales re-enter later and make heavier PBHs. For it we keep this dependence: we fit $P(>x;L_{\rm max})$ with the compressed exponential~\eqref{eq:S_comp} separately in bins of $L_{\rm max}$, convert each fit with Eq.~\eqref{eq:Delta_of_x}, and evaluate Eqs.~\eqref{eq:beta_pbh} and~\eqref{eq:psi_M} as they stand. A bin holds too few histories for the fit window used above, so each is fitted on its $10\%$ with the largest $x$, with one exponent shared by the bins of a rate (Appendix~\ref{app:tail}). For comparison we also show the mass function that follows from the pooled tail of Eq.~\eqref{eq:S_comp} when all PBHs are given the single horizon mass $\bar M\equiv\langle M_{L_{\rm max}}^{-1/2}\rangle^{-2}=M_\star/\xi^2$,
\be \label{eq:psi_single}
    \psi(M) \simeq \frac{2.0\times10^{8}\,\xi}{h^{2}}\, \frac{g_\star}{g_{\star s}}\,\frac{T_{\rm reh}}{\rm GeV}\; \frac{\mathcal K}{\gamma_{\rm c}\,\bar\delta_c} \Bigl[\frac{M}{\mathcal K\bar M}\Bigr]^{1+1/\gamma_{\rm c}} \frac{P\bigl(x(M)\bigr)}{1-\bar\delta_c\,x(M)/2f}\,,
\ee
with $P(x)=-{\rm d}P(>x)/{\rm d}x$ and $x(M)$ the solution of $\Delta(x)=[M/(\mathcal K\bar M)]^{1/\gamma_{\rm c}}$,
\be \label{eq:xofM}
    x(M)=\frac{2f}{\bar\delta_c}\biggl[1-\sqrt{\Bigl(1-\frac{\bar\delta_c}{2f}\Bigr)^{2}-\frac{1}{f}\Bigl[\frac{M}{\mathcal K\bar M}\Bigr]^{1/\gamma_{\rm c}}}\;\biggr]\,.
\ee

\paragraph{Fast abundance estimate.} The precise estimate needs the ratio $x=\delta/\delta_c$ of each history, with $\delta$ read on its collapse scale $L_{\rm max}$ and $\delta_c$ set by the shape of its profile. Both require the compaction profile on a grid of scales, which makes a history about a hundred times more expensive than one evolved on a single scale. This is why the precise estimate is limited to $2.5\times10^4$ histories per rate.

In addition, we evolve $10^6$ histories per rate on a single comoving scale $L_\star$, with $L_\star\mathcal H_{\max}=1/0.8$, and compare them with the common threshold $\bar\delta_c$ of Eq.~\eqref{eq:Delta_of_x}, measured on the precise sample. This fast estimate replaces
\be \label{eq:fast_subs}
    L_{\rm max}\;\longrightarrow\;L_\star\,,\qquad \delta_c(\mathcal Q)\;\longrightarrow\;\bar\delta_c\,,\qquad x\;\longrightarrow\;x_\star\equiv\frac{\langle\delta^{(C)}\rangle_{L_\star}(t_{L_\star})}{\bar\delta_c}\,.
\ee
With $P_\star(>x)$ the fraction of the fast sample with $x_\star>x$, continued as in Eq.~\eqref{eq:S_comp}, the mass fraction follows from Eq.~\eqref{eq:beta_tot},
\be \label{eq:beta_fast}
    \beta^{\rm fast}_{\rm PBH} = \mathcal K\,\gamma_{\rm c}\,\bar\delta_c\!\int_1^{x_f}\!{\rm d}x\,\Bigl(1-\frac{\bar\delta_c\,x}{2f}\Bigr)\,\Delta(x)^{\gamma_{\rm c}-1}\,P_\star(>x)\,,
\ee
where $\Delta(x)$ of Eq.~\eqref{eq:Delta_of_x} is now exact, since all histories share the same threshold. The distribution of $\langle\delta^{(C)}\rangle_{L_\star}$ is shown in Fig.~\ref{fig:pdf_deltaC}. The common scale of Eq.~\eqref{eq:fast_subs} biases the fast estimate low. At re-entry the linear compaction equals $\delta$, so the collapse scale is the one on which $\delta$ is largest, and the contrast on $L_\star$ never exceeds that on $L_{\rm max}$ for any history. The common threshold $\bar\delta_c$ lies below the population median at every rate in both scenarios, since the histories closest to collapse have the lowest thresholds (Fig.~\ref{fig:dcc_vs_dc}), and so keeps the mean effect of this anticorrelation.

The dashed lines of Fig.~\ref{fig:survival} show the survival of the fast estimate. With $10^6$ histories it reaches much smaller probabilities, but it lies below the precise one throughout the tail, by more than a decade at $x=1$. The markers on $x=1$ translate $P(>1)$ into the reheating temperature at which $f_{\rm PBH}=1$, Eq.~\eqref{eq:PBH_final}. In scenario~A all rates up to $\beta/H_\star=6$ pass above the marker for $T_{\rm reh}=1\,$MeV, so these transitions overproduce PBHs at any reheating temperature compatible with Big Bang nucleosynthesis. In scenario~B this holds for $\beta/H_\star=3$ only, while $\beta/H_\star=4$ and $5$ reach $f_{\rm PBH}=1$ near $T_{\rm reh}\sim 0.04$ and $10^{3}\,$GeV.

\subsection{Results} 
\label{sec:abundance_results}

\begin{figure}
\centering\includegraphics[width=\textwidth]{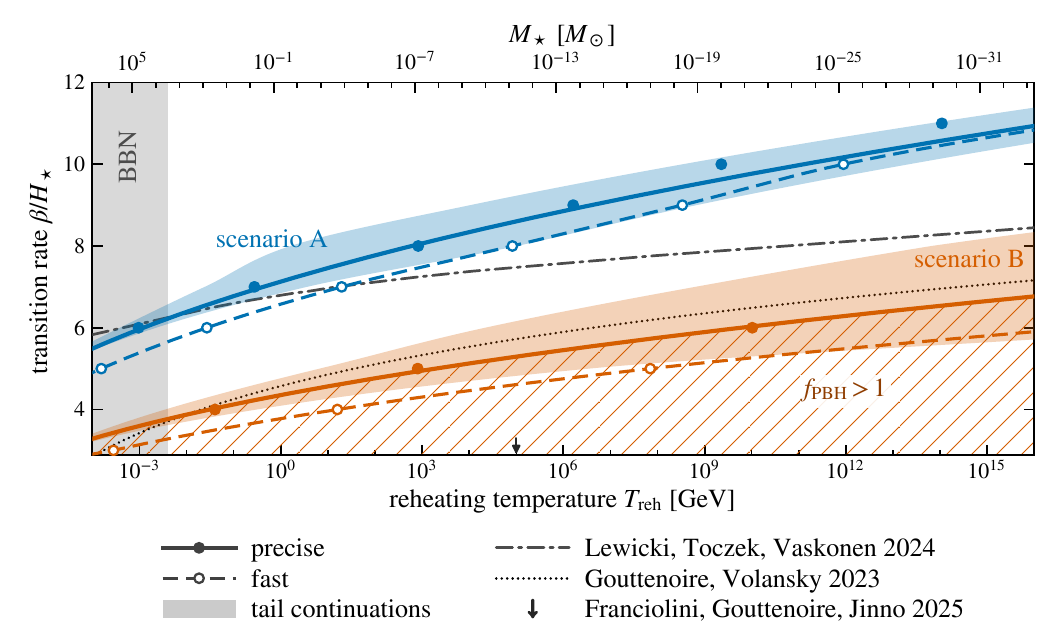}
\caption{Reheating temperature above which PBHs exceed the dark matter, Eq.~\eqref{eq:PBH_final}, in scenarios~A (blue) and~B (orange, hatched $f_{\rm PBH}>1$). Filled points use the precise estimate, Eq.~\eqref{eq:beta_tot}, and solid lines its fit, Eq.~\eqref{eq:beta_pbh_fit}. Dashed lines and open points use the fast estimate, Eq.~\eqref{eq:beta_fast}, with the tail fitted jointly over the rates, Eq.~\eqref{eq:joint_fit}. Bands span the tail continuations of Eq.~\eqref{eq:tail_forms} around the solid lines, with the width at $\beta/H_\star=8$ kept above that rate in scenario~A. Above the last computed rate, $8$ in scenario~B and $11$ in scenario~A, dashed lines and band widths are continued straight. Thin lines show Refs.~\cite{Gouttenoire:2023naa} (dotted) and~\cite{Lewicki:2024ghw} (dash-dotted, extrapolated), and the arrow marks that Ref.~\cite{Franciolini:2025ztf} finds $f_{\rm PBH}<1$ at all rates shown. The grey strip is excluded by Big Bang nucleosynthesis, and the top axis gives the horizon mass $M_\star$, Eq.~\eqref{eq:MH_of_L}, for $g_\star=100$.}
\label{fig:bound_treh}
\end{figure}

At fixed rate, $f_{\rm PBH}$ grows linearly with $T_{\rm reh}$, Eq.~\eqref{eq:PBH_final}, so each rate has a reheating temperature above which PBHs exceed the dark matter. The rate dependence enters through the mass fraction $\beta_{\rm PBH}$ of Eq.~\eqref{eq:beta_tot}, which at the computed rates, $3\le\beta/H_\star\le8$, is reproduced within a factor of $2.5$ by
\be \label{eq:beta_pbh_fit}
    \log_{10}\beta_{\rm PBH} \simeq -b-a\,(\beta/H_\star)^{5/2} \,, \qquad
    (a,\,b)=\begin{cases} (0.0616,\,0.66)\,, & \text{scenario A}\,,\\ (0.201,\,1.13)\,, & \text{scenario B}\,.\end{cases}
\ee
So the rate that gives $f_{\rm PBH}=1$ rises only as $(\log T_{\rm reh})^{2/5}$, and lowering the allowed abundance by three orders of magnitude raises it by about one unit of $\beta/H_\star$ or less. 

Figure~\ref{fig:bound_treh} shows the line $f_{\rm PBH}=1$ in both scenarios. In scenario~B, PBHs exceed the dark matter for $\beta/H_\star\lesssim4$ at the lowest reheating temperatures allowed by Big Bang nucleosynthesis and for $\beta/H_\star\lesssim6$ at $T_{\rm reh}\sim10^{9}\,$GeV. In scenario~A they do so for $\beta/H_\star\lesssim6$ at the lowest temperatures and for $\beta/H_\star\lesssim8$, the fastest computed rate, at $T_{\rm reh}\sim10^{3}\,$GeV. The two closures bracket the abundance, Sec.~\ref{sec:compaction_threshold}, and their difference, about three units of $\beta/H_\star$, is the largest uncertainty. The precise estimate gives a larger abundance than the fast one, increasingly so at fast rates, but moves the line by at most one unit. The spread of the tail continuations (bands) grows with the rate and becomes comparable to the difference between the closures at fast rates.

\begin{figure}
\centering\includegraphics[width=\textwidth]{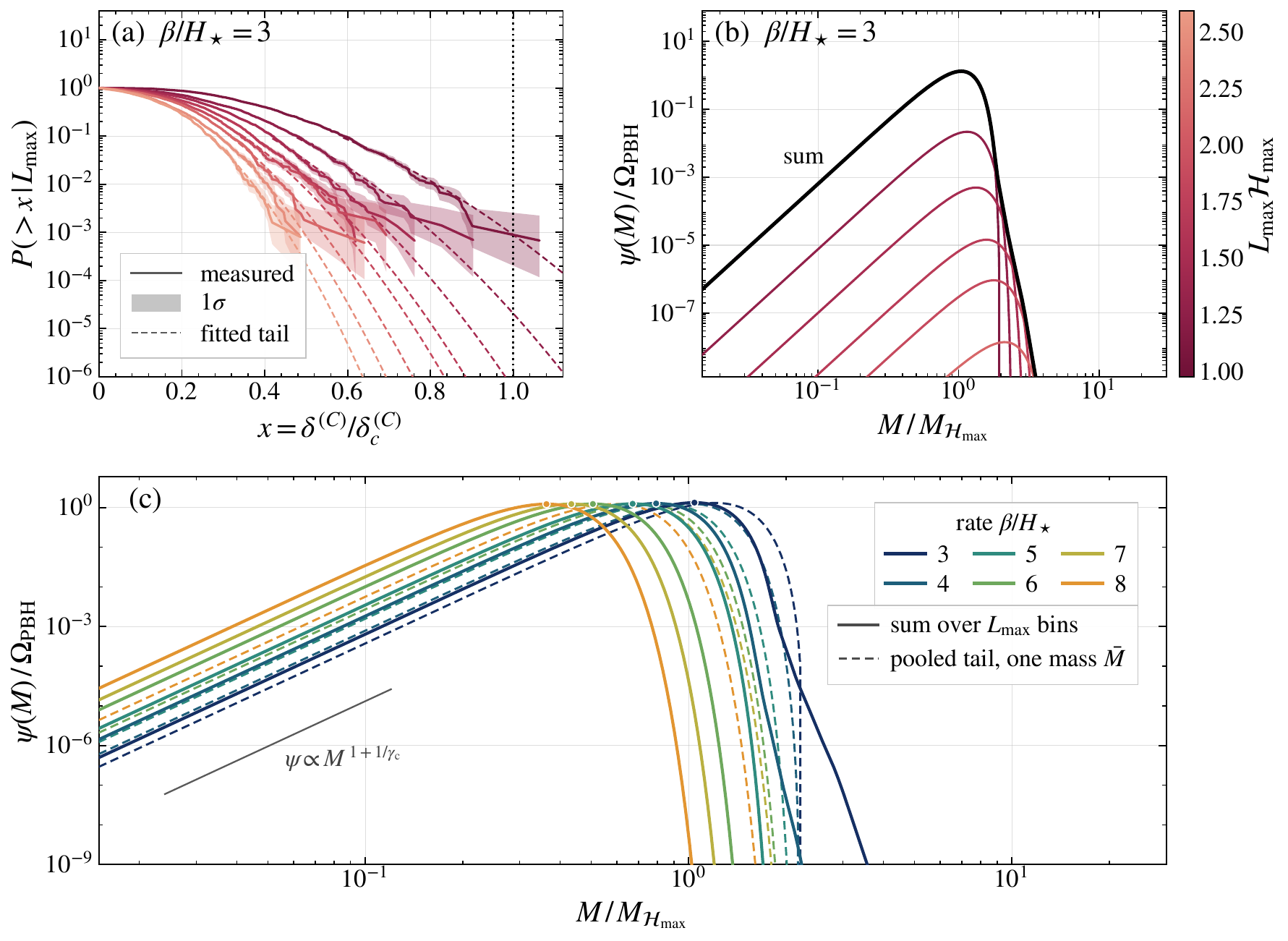}
\caption{Mass function of the scenario~B population. (a) Survival $P(>x\,|\,L_{\rm max})$ within each bin of $L_{\rm max}$ at $\beta/H_\star=3$, with $x=\delta^{(C)}/\delta^{(C)}_c$, measured (solid, $1\sigma$ band), fitted with the compressed exponential of Eq.~\eqref{eq:S_comp} on the $10\%$ of each bin with the largest $x$ (dashed) and continued through $x=1$ (dotted). (b) Mass function at $\beta/H_\star=3$, Eqs.~\eqref{eq:beta_pbh} and~\eqref{eq:psi_M}, split into the same bins, with their sum in black. (c) $\psi(M)/\Omega_{\rm PBH}$ for $\beta/H_\star=3$--$8$, summed over the bins (solid, peaks marked) and in the single-mass approximation of Eq.~\eqref{eq:psi_single} (dashed). Masses are in units of the horizon mass at $L_{\rm max}\mathcal{H}_{\max}=1$, Eq.~\eqref{eq:MH_of_L}.}
\label{fig:psi_mass_function}
\end{figure}

Figure~\ref{fig:psi_mass_function} shows the mass function. Below its peak it rises as $\psi\propto M^{1+1/\gamma_{\rm c}}$, set by the critical scaling of Eq.~\eqref{eq:Mcrit} at every rate. Above the peak it is cut off, because heavier PBHs need histories further above threshold, which are exponentially rarer. It is therefore narrow and peaks near the horizon mass at the re-entry of the collapse scale, so $M_\star$ on the top axis of Fig.~\ref{fig:bound_treh} gives the PBH mass up to a factor of order one. Faster transitions, whose tail in $x$ is steeper, make lighter PBHs. The most compact scales carry almost all of the abundance (panel b), so the single-mass approximation of Eq.~\eqref{eq:psi_single} reproduces the rise and the peak, and misses only the heavier PBHs of the larger scales (panel c).

\subsection{Comparison with earlier works} 

Earlier works disagree with one another. Following each late patch as a homogeneous universe, which on super-Hubble scales corresponds to the spatially flat gauge~\cite{Franciolini:2025ztf}, Refs.~\cite{Liu:2021svg,Kawana:2022olo,Gouttenoire:2023naa,Baldes:2023rqv,Lewicki:2024ghw} find abundant PBHs. Working in the comoving gauge, where the thresholds are calibrated, Ref.~\cite{Franciolini:2025ztf} finds no PBHs, and the gauge-invariant calculation of Ref.~\cite{Wang:2026zvz} finds comoving density contrasts far below threshold. All of these calculations treat the vacuum energy as released in place: where the wall energy is included, it stays in the patch as radiation. References~\cite{Lewicki:2023ioy,Flores:2024lng,Ning:2026nfs} include the walls in the collapse of a single false-vacuum domain, as a shell around it. Applying the hoop conjecture, Ref.~\cite{Lewicki:2023ioy} finds that the PBH abundance requires $\beta/H\gtrsim3.8$, but without metric perturbations or a collapse threshold calibrated on the density profile. 

As Fig.~\ref{fig:bound_treh} shows, our bounds for scenarios~B and~A are close to those of Refs.~\cite{Gouttenoire:2023naa} and~\cite{Lewicki:2024ghw}, respectively. This agreement is a coincidence. Relative to our calculation, these two works overestimate the density contrast at horizon crossing by working in the spatially flat gauge and underestimate it by keeping the released energy in place, whereas the walls carry it into the late patches and raise the tail of the comoving density contrast.

Our sampling of the nucleation histories follows Ref.~\cite{Lewicki:2024ghw}, which counts the wall energy of a patch as radiation released in place and compares the density contrast at horizon re-entry with a single threshold. Reference~\cite{Franciolini:2025ztf} moves this calculation to the comoving gauge but identifies the ball average with one Fourier mode, $k=L^{-1}$, so that the divergence of the velocity becomes $-\langle v\rangle_L/L^2$ instead of the flux of the walls through $\partial\mathcal D_L$, Eq.~\eqref{eq:sources}. This flux, which carries into a late patch the energy released around it, is what changes the result. The other differences, namely the anisotropic stress, the choice between scenarios~A and~B, and the collapse scale and threshold of each history, move the line $f_{\rm PBH}=1$ by orders of magnitude in $T_{\rm reh}$ but do not change this conclusion.

Lattice simulations of the scalar field include the walls automatically. Reference~\cite{Zou:2025sow} finds PBHs at $\beta/H_\star=6$ in a box of 64 Hubble volumes, but without metric perturbations it compares its density contrast with the comoving threshold, and it takes the abundance from an analytic survival probability rather than from the simulation. Reference~\cite{Li:2026hef} adds linear metric perturbations and finds horizon-scale perturbations well below threshold, but notes that the rare late patches are out of reach of current simulations.

PBHs can also form in an early matter era, which follows the transition if reheating is slow and in which overdensities collapse more easily~\cite{Ai:2026zrs,Banerjee:2026tgr}. However, the scalar field left by the bubble collisions keeps relativistic gradients, which delay the onset of matter domination~\cite{Mansour:2026sdx}. Here PBHs form during radiation domination.

A late patch can also have a different fate: a false-vacuum domain whose interior becomes vacuum dominated before it crosses the horizon does not collapse but inflates, and forms a baby universe~\cite{Sato:1981bf,Sato:1981gv,Hashino:2025fse,Ning:2026nfs}. This requires a larger and longer-lived domain than the collapse considered here~\cite{Ning:2026nfs}, and is therefore exponentially rarer. Baby universes become common only where PBHs are already overproduced, both in FOPTs~\cite{Cao:2025jwb} and in domain wall networks~\cite{Ferrer:2018uiu,Gouttenoire:2023gbn,Ferreira:2024eru}.

\section{Conclusions}
\label{sec:conclusion}

We have computed the cosmological perturbations generated by a slow first-order phase transition, with the bubbles sourcing the Einstein equations directly, and derived from them the PBH abundance. Earlier estimates evolved each late patch as an independent FLRW universe and found abundant PBHs~\cite{Liu:2021svg,Kawana:2022olo,Gouttenoire:2023naa,Baldes:2023rqv}, whereas covariant treatments and a recent lattice study found perturbations too small to collapse~\cite{Franciolini:2025ztf,Wang:2026zvz,Li:2026hef}.

We averaged the stress-energy of thin-wall bubbles over comoving balls. For each nucleation history, this gives the density, momentum and anisotropic stress of an imperfect fluid in closed form, Eq.~\eqref{eq:sources}. The walls contribute through the energy and momentum they carry across the boundary of each ball, a contribution that is absent when the vacuum energy is released in place. We evolved these sources with the linearised Einstein equations in Newtonian gauge, for $10^4$ to $10^6$ nucleation histories per rate, with the public code {\tt deltaPT\,3.0}~\cite{deltaPT3}.

After collisions we do not follow each wall fragment but average the wall energy over collision times, Sec.~\ref{sec:coarsegraining}. With this approximation the momentum read off the bubble geometry no longer satisfies the Euler equation, so we evolve it with that equation instead. This requires the anisotropic stress of the collided fragments, which has no evolution equation of its own, and we bracket it between two limits, free streaming in scenario~A and instant thermalisation in scenario~B, Eqs.~\eqref{eq:sysA} and~\eqref{eq:sysB}.

We reconstructed the curvature power spectrum from the variance of the curvature perturbation on balls of different radii, by fitting a broken power law with a causal $k^3$ tail in the infrared and a peak at one to a few times $\mathcal H_{\max}$ in scenario~B, Eqs.~\eqref{eq:PR_fit}--\eqref{eq:PR_coeffs}. The slope above the peak is not constrained by the variance, and we fix it to $k^{-3}$. In scenario~A, the spectrum reconstructed likewise would stay nearly flat above $\mathcal H_{\max}$ on the scales we resolve, so it is instead fitted with its UV tail fixed arbitrarily. The density contrast is not Gaussian: its distribution is skewed towards underdense patches, and its upper tail falls below a Gaussian of the same width, Fig.~\ref{fig:pdf_deltaC}. The PBH abundance must therefore be computed from the measured distribution rather than from the spectrum.

For each nucleation history, we test collapse on the scale where the compaction of the patch peaks, against a threshold set by the shape of its profile. The threshold is anticorrelated with the density contrast, Fig.~\ref{fig:dcc_vs_dc}, so the patches with the largest density contrast also have the lowest thresholds. Using one scale and one threshold for all histories underestimates the abundance.

With these ingredients, we find that transitions slower than a critical rate produce more PBHs than there is dark matter, Fig.~\ref{fig:bound_treh}. This rate depends only logarithmically on the reheating temperature. In scenario~B, which gives the lower abundance, it rises from $\beta/H_\star\simeq4$ at the lowest reheating temperatures allowed by Big Bang nucleosynthesis to $\beta/H_\star\simeq6$ at $T_{\rm reh}\sim10^{9}\,$GeV. Scenario~A reaches rates higher by about three units, and this difference between the two closures is the largest uncertainty of the result. 

Our critical rates are close to those of Refs.~\cite{Gouttenoire:2023naa,Lewicki:2024ghw}. This agreement is a coincidence. Those estimates work in a gauge that overstates the density contrast, and they keep the released energy in the patch where it is released, which understates it. Reference~\cite{Franciolini:2025ztf} corrected the gauge but did not include the energy that the walls carry from one patch to the next, and found no PBHs. Including it is what brings them back.

Our results bear directly on the phase-transition interpretation of the PTA signal. Such a transition reheats near the GeV scale, where the PBHs have sub-solar masses, Eq.~\eqref{eq:MH_of_L}, and they exceed the dark matter if $\beta/H_\star\lesssim4.5$ in scenario~B, or $7$ in scenario~A. The same perturbations also induce GWs at second order. The simplest estimate of this signal uses the power spectrum of Eqs.~\eqref{eq:PR_fit}--\eqref{eq:PR_coeffs}, but it assumes perturbations that are already in place well outside the horizon, whereas here they are sourced on scales close to it. A reliable prediction needs their full time evolution, which we leave to future work.

Four parts of the calculation remain to be improved. The first is the fate of the collided fragments, which never thermalise in scenario~A and do so instantaneously in scenario~B, while in reality they thermalise at a finite rate. A kinetic treatment of the fragments, as for massless neutrinos, would replace the two limits by a single calculation. The second is the average over collision times. A simulation that resolves when each wall segment collides would give the density contrast directly from the bubble configuration, with no need for a closure, but it is far more expensive per history. The third is the collapse. Our thresholds assume a radiation fluid, whereas the most compact scales re-enter while $c_s^2<1/3$, the free-streaming gas of scenario~A requires a threshold of its own, and at the slowest rates its density contrast reaches order one, beyond a linear calculation. The compaction profiles of Fig.~\ref{fig:compaction_betascan} provide the initial conditions for simulating this collapse in general relativity. The fourth is the tail of the distribution, whose extrapolation to the threshold dominates the uncertainty at the faster rates and would be reduced by larger samples.

\section*{Acknowledgements}
We thank Guillem Dom\`enech, Gabriele Franciolini, Azadeh Maleknejad, Philipp Schicho, Hardi Veerm\"ae and Mateusz Zych for useful discussions. The work of M.L. and P.T. was supported by the Polish National Science Center grant 2023/50/E/ST2/00177. The work of M.L. was supported by the FNP IRA programmes: AstroCeNT (MAB/2018/7), funded from the ERDF, and Astrocent (FENG.02.01-IP.05-A015/25) co-financed by the European Union under FENG 2021–2027; and Teaming for Excellence grant Astrocent Plus (101137080) funded by the European Union with complementary national funding from the MNiSW (MNiSW/2025/DIR/811).  The work of P.T. was supported by the Polish National Science Center grant 2024/53/N/ST2/04009 and by the Foundation for Polish Science START Award. The work of V.V. was supported by the Estonian Research Council grants TARISTU24-TK3 and TARISTU24-TK10, and the Center of Excellence program TK202 of the Estonian Ministry of Education and Research. We acknowledge the use of Claude (Anthropic) and ChatGPT (OpenAI) for assistance with code development and discussions of the physics presented in this work. We take full responsibility for the content of the paper. We also thank Anthropic for providing a discount on the Claude Team plan for scientists.

%% ---------------------------------------------------------------------
\appendix
\addtocontents{toc}{\protect\setcounter{tocdepth}{1}}

\section{Derivation of the stress-energy tensor}
\label{app:Tbubble}

\subsection{Single bubble}
\label{app:Tbubble_single}

We derive the stress-energy tensor of a true-vacuum bubble expanding in a spatially flat FLRW background, modelled in the thin-wall approximation as a spherical shell of surface tension $\sigma$ separating false and true vacuum. In conformal time $\eta$ and comoving spherical coordinates $(r,\theta,\phi)$ the background metric reads
\be \label{eq:metric_spherical_app}
    g_{\mu\nu} = a^2 {\rm diag}\!\left(-1,\,1,\,r^2,\,r^2\sin^2\theta\right) \,.
\ee
The wall worldvolume $\Sigma$ is governed by the Nambu–Goto action~\cite{Goto:1971ce},
\be \label{eq:Nambu_Goto_app}
    S_{\rm wall} = -\sigma \int_\Sigma \td^3\xi\,\sqrt{-\det\gamma_{ab}} \,,
\ee
with $\xi^a$ intrinsic coordinates and $\gamma_{ab}$ the induced metric. The bulk is driven by the vacuum energy gap $\Delta V \equiv V_{\rm false} - V_{\rm true} > 0$, and fixing $V_{\rm true} = 0$ the bulk action reads
\be \label{eq:S_bulk_app}
    S_{\rm vol} = -\Delta V \int \td^4 x\,\sqrt{-g}\,\Theta_{\rm outside} \,,
\ee
where $\Theta_{\rm outside}$ is the indicator function of the bubble exterior. For a single bubble at the origin with wall at $r - R(\eta) = 0$, we parametrise $\Sigma$ by $\xi^a = (\eta,\theta,\phi)$ and the embedding $X^\mu(\xi) = (\eta,\,R(\eta),\,\theta,\,\phi)$. The pull-back of $g_{\mu\nu}$ gives $\gamma_{ab} = a^2\,{\rm diag}(-1 + {R'}^{\,2},\,R^2,\,R^2\sin^2\theta)$, so $\sqrt{-\det\gamma_{ab}} = a^3 R^2 \sin\theta/\gamma$, with wall Lorentz factor $\gamma \equiv 1/\sqrt{1 - {R'}^{2}}$.

Varying the action with respect to $g^{\mu\nu}$ using $T_{\mu\nu} = -(2/\sqrt{-g})\,\delta S/\delta g^{\mu\nu}$ and the standard variation identity $\delta\sqrt{-g} = -\tfrac12\sqrt{-g}\,g_{\mu\nu}\,\delta g^{\mu\nu}$, the bulk term gives
\be \label{eq:T_single_vol_app}
    T^{\mu\nu}_{\rm vol} = -\Delta V g^{\mu\nu}\,\Theta\bigl(r - R(\eta) \bigr) \,.
\ee
For the wall term, combining
\be
\delta\sqrt{-\det\gamma_{ab}} =
\tfrac{1}{2}\sqrt{-\det\gamma_{ab}}\,\gamma^{ab}\,\delta\gamma_{ab}\,,
\qquad
\delta\gamma_{ab} = \delta g_{\mu\nu}(X)\,\partial_a X^\mu\,\partial_b X^\nu\,,
\ee
writing the variation on the wall as a bulk integral,
\be
\delta g_{\mu\nu}(X(\xi)) = \int \td^4 x\,\delta g_{\mu\nu}(x)\,
\delta^{(4)}(x - X(\xi))\,,
\ee
and using $\delta g_{\mu\nu} = -g_{\mu\alpha}g_{\nu\beta}\,\delta g^{\alpha\beta}$, gives
\bea \label{eq:T_single_wall_app}
    T^{\mu\nu}_{\rm wall}
    &= -\frac{\sigma}{\sqrt{-g}} \int_\Sigma \td^3\xi\,\sqrt{-\det\gamma_{ab}}\,\gamma^{ab}\,\partial_a X^\mu\,\partial_b X^\nu\,\delta^{(4)}\!\bigl(x - X(\xi)\bigr)  \\
    &= -\frac{\sigma}{a\gamma}\,\left( g^{\mu\nu} - n^\mu n^\nu \right) \,\delta\!\bigl(r - R(\eta)\bigr) \,,
\eea
using $\gamma^{ab}\,\partial_a X^\mu\,\partial_b X^\nu = g^{\mu\nu} - n^\mu n^\nu$ and
\begin{equation}
    \left.\frac{\sqrt{-\det\gamma_{ab}}}{\sqrt{-g}}\right|_{r=r_w}
=\frac{1}{a\,\gamma}\,.
\end{equation}
The outward-pointing unit normal $n^\mu$, fixed by $n_\mu\,\partial_a X^\mu = 0$ and $g_{\mu\nu}n^\mu n^\nu = 1$, reads $n^\mu = a^{-1}\gamma(\hat r^\mu - \partial^\mu R)$, with $\hat r_\mu = (0,1,0,0)$ and $\partial_\mu R = ({R'},0,0,0)$.

\subsection{Many bubbles}
\label{app:Tbubble_many}

For $N$ bubbles nucleated at $\vec x_j$ at conformal times $\eta_{j}$, the FLRW background is spatially homogeneous, so the derivation above applies unchanged about any nucleation centre: translating it amounts to $r \to |\vec x - \vec x_j|$, $R(\eta) \to R_j(\eta) = R(\eta;\eta_j)$, and $\hat r \to \hat n_j \equiv (\vec x - \vec x_j)/|\vec x - \vec x_j|$, so the wall unit normal becomes
\be \label{eq:normal_j_app}
    n_{(j)}^\mu = \frac{\gamma_j}{a}(R'_j,\,\hat n_j) \,,
    \qquad
    n^{(j)}_\mu = a\gamma_j(-R'_j,\,\hat n_j) \,.
\ee
Before any collision the walls are disjoint, and Eq.~\eqref{eq:sigmgamma_avg} accounts for collided walls. The wall action then sums independent Nambu–Goto terms and Eq.~\eqref{eq:T_single_wall_app} applies to each bubble, giving
\be \label{eq:Twall_N_app}
    T^{\mu\nu}_{\rm wall} = -\sum_{j=1}^N \frac{\sigma}{a\gamma_j}\bigl(g^{\mu\nu} - n_{(j)}^\mu n_{(j)}^\nu\bigr)\delta\!\bigl(R_j - |\vec x - \vec x_j|\bigr) \,.
\ee
Naively summing the volume term \eqref{eq:T_single_vol_app} gives $T^{\mu\nu}_{\rm vol} = -\Delta V\,g^{\mu\nu}\sum_j\Theta(|\vec x - \vec x_j| - R_j)$, which counts the false vacuum once per bubble. A point is in the false vacuum only if it lies outside every bubble, so the volume contribution is instead the product
\be
    T^{\mu\nu}_{\rm vol} = -\Delta V\, g^{\mu\nu} \prod_j \Theta\bigl(|\vec x - \vec x_j| - R_j\bigr) \,.
\ee
Combining with Eq.~\eqref{eq:Twall_N_app} and lowering one index gives the final expression
\be \label{eq:Tbubbles_app}
    T_\mu{}^\nu = -\Delta V\,\delta_\mu{}^\nu \prod_{j=1}^N \Theta\bigl(|\vec x - \vec x_j| - R_j\bigr) - \sum_{j=1}^N \frac{\sigma}{a\gamma_j}\bigl(\delta_\mu{}^\nu - n^{(j)}_\mu n_{(j)}^\nu\bigr)\delta\!\bigl(R_j - |\vec x - \vec x_j|\bigr) \,.
\ee

%% ---------------------------------------------------------------------
\section{Linearised Einstein equations in Newtonian gauge}
\label{app:Einstein_eqs}

\subsection{Einstein equations and gauge relations}
\label{app:Einstein_constraints}
In the metric~\eqref{eq:metric_Newtonian} of Newtonian gauge, the
perturbed stress-energy tensor reads
\begin{equation}
\label{eq:Tmunu_app}
T^\mu{}_\nu =
\begin{pmatrix}
-\bar\rho-\delta\rho
& (\bar\rho+\bar p)\,v_j \\[4pt]
-(\bar\rho+\bar p)\,v^i
& (\bar p+\delta p)\,\delta^i_{\ j}+\Pi^i_{\ j}
\end{pmatrix},
\end{equation}
with $v_i=\delta_{ij}v^j$ and $\Pi$ parametrised as in
Eq.~\eqref{eq:vPi_decomp}. $\Pi$ is gauge invariant (no background anisotropic stress). Furthermore, since $E=0$ in the Newtonian gauge, the velocity potential $v$ coincides with the gauge-invariant combination $v+E'$. With the adopted normalization of the scalar potentials $v$ and $\Pi$~\eqref{eq:potentials}, the linearised Einstein equations in real space are~\cite{Baumann:2022mni}:
\begin{align}
\nabla^2 \Psi -3\mathcal H (\Psi' + \mathcal H \Phi)  &= \frac{1}{2M_{\rm P}^{2}} a^2\delta\rho^{(N)}\,,
\label{eq:E00_app}\\
\partial_i (\Psi'+\mathcal H\Phi) &= -\frac{1}{2M_{\rm P}^{2}} a^2\frac{(\bar\rho + \bar p)}{\mathcal H}\,\partial_i v\,,
\label{eq:E0i_app}\\
\Psi''+2\mathcal H \Psi'+\mathcal H \Phi' + (2\mathcal H'+\mathcal H^2)\Phi
+\frac{1}{3}\nabla^2(\Phi-\Psi)&= \frac{1}{2M_{\rm P}^{2}} a^2 \delta p^{(N)}\,,
\label{eq:Eii_app}\\
\Psi-\Phi &=M_{\rm P}^{-2} a^2\frac{(\bar\rho + \bar p)}{\mathcal H^2}\Pi\,,
\label{eq:Eij_app}
\end{align}
The (gauge-invariant) energy density perturbation in the comoving gauge is obtained as a combination of the Newtonian gauge variables, $\delta\rho^{(C)} = \delta\rho^{(N)} - 3(\bar\rho + \bar p)v$. With it, Eq.~\eqref{eq:E00_app} and Eq.~\eqref{eq:E0i_app} together reduce to the Poisson equation
\begin{equation}
    \label{eq:Poisson_app}
    \nabla^2\Psi = \frac{1}{2M_{\rm P}^{2}} a^2\,\delta\rho^{(C)}\,.
\end{equation}
With Eq.~\eqref{eq:E0i_app} and the Friedmann equation~\eqref{eq:Friedmann}, we also rewrite the gauge relation at the level of density contrast $\delta = \delta\rho/\bar \rho$:
\begin{equation}
\label{eq:deltaC_def_app}
\delta^{(C)}=\delta^{(N)}+\frac{2}{\mathcal H}\Psi'+2\Phi\,.
\end{equation}
With the difference between gravitational potentials controlled by the anisotropic stress~\eqref{eq:Eii_app}, we can further reformulate it as
\begin{equation}
\label{eq:gauge-rel_app}
\delta^{(C)}-\delta^{(N)}
=\frac{2}{\mathcal H}\Psi'+2\Psi-6(1+w)\Pi.
\end{equation}
Finally, the Poisson equation in terms of the density contrast reads $\nabla^2\Psi = \tfrac{3}{2}\mathcal H^2\,\delta^{(C)}$.

\subsection{Conservation equations}
\label{app:conservation}

Energy conservation, $\nabla_\mu T^{\mu}{}_0=0$, gives in the
metric~\eqref{eq:metric_Newtonian} the continuity equation in Newtonian gauge
\begin{equation}
\delta\rho^{(N)\prime}
+3\mathcal{H}\bigl(\delta\rho^{(N)}+\delta p^{(N)}\bigr)
= \frac{(\bar\rho+\bar p)}{\mathcal H}\left( 3\mathcal H \Psi'
-\nabla^2 v\right).
\label{eq:contNG_app}
\end{equation}
Spatially differentiating the momentum constraint Eq.~\eqref{eq:E0i_app} leads to the evolution equation for the Laplacian of the gravitational potential $\Psi$:
\begin{equation}
    \label{eq:LaplE0i_app}
    \nabla^2\Psi' +\mathcal H\nabla^2\Psi = 4\pi G a^2\frac{(\bar\rho + \bar p)}{\mathcal H}\left(2\nabla^2 \Pi - \nabla^2 v\right)\,,
\end{equation}
where we also used Eq.~\eqref{eq:Eij_app}. Combining it with the Poisson equation~\eqref{eq:Poisson_app} differentiated over time, we obtain the continuity equation for the comoving energy density perturbation, which involves only gauge-invariant quantities,
\begin{equation}
\label{eq:contCG_app}
\delta\rho^{(C)\prime}
+3\mathcal{H}\delta\rho^{(C)}
= \frac{(\bar\rho+\bar p)}{\mathcal H}\left( 2\nabla^2 \Pi
-\nabla^2 v\right)
\end{equation}
The remaining conservation equations,  $\nabla_\mu T^{\mu}{}_i=0$, give the Euler equation
\begin{equation}
\label{eq:EulerNG_app}
\left[
(\bar\rho+\bar p)\frac{v}{\mathcal H}
\right]'
+
4\mathcal H
\left[
(\bar\rho+\bar p)\frac{v}{\mathcal H}
\right]
=
-(\bar\rho+\bar p)\Phi
-\delta p
-\frac{2}{3}\frac{\bar \rho + \bar p}{\mathcal H^2}\nabla^2\Pi .
\end{equation}
This equation is also a consequence of the Bianchi identity applied to Eqs.~\eqref{eq:E0i_app} and \eqref{eq:Eij_app}.

%% ---------------------------------------------------------------------
\section{Bubble propagation in a perturbed FLRW metric}
\label{app:wall_EOM}
In this Appendix, we derive the thin-wall bubble action, its equation of motion, and stress-energy tensor in the perturbed Friedmann universe. We consider linear spacetime perturbations expressed in the Newtonian gauge \eqref{eq:metric_Newtonian} with Bardeen potentials $\Phi$ and $\Psi$. We generalize our results to the system of $N$ bubbles and also compute the false-vacuum fraction in the presence of bubbles in the perturbed spacetime.

\subsection{Lorentz factor of the bubble wall}
\label{app:gamma_wall}

The Lorentz factor of an object relative to the comoving
observer is~\cite[Eq.~2.52]{Carroll:2004st}
\begin{equation}
\label{eq:gamma_def_cov_app}
    \gamma \equiv -u^\mu \xi_\mu\,,
\end{equation}
with $u^\mu$ the wall 4-velocity ($g_{\mu\nu}u^\mu u^\nu = -1$) and
$\xi^\mu$ the comoving observer's 4-velocity: in
the perturbed metric~\eqref{eq:metric_Newtonian},
$\xi^\mu = [a(1+\Phi)]^{-1}(1,0,0,0)$,
$\xi_\mu = -a(1+\Phi)(1,0,0,0)$. For a spherical wall at the comoving radial coordinate $r = R(\eta)$ of Eq.~\eqref{eq:metric_spherical_app}, the wall's tangent is proportional to $(1,R^\prime,0,0)$, so $u^\mu = (\td\eta/\td\tau)(1,R^\prime,0,0)$. Imposing the normalization $g_{\mu\nu}u^\mu u^\nu = -1$ with the metric~\eqref{eq:metric_Newtonian} fixes $\td\eta/\td\tau = \bigl[a\sqrt{1+2\Phi-(1-2\Psi)R^{\prime\,2}}\bigr]^{-1}$, and contracting $u^\mu$ with $\xi_\mu$ in
Eq.~\eqref{eq:gamma_def_cov_app} gives
\begin{equation}
\label{eq:gammaNG_app}
    \gamma = \frac{\td\tau_c}{\td\tau} = \frac{1+\Phi}{\sqrt{1+2\Phi - (1-2\Psi) R^{\prime\,2}}} = \frac{1}{\sqrt{1-v^2}} + \mathcal{O}\!\bigl(\Phi^2,\Psi^2\bigr)\,,
\end{equation}
with $\tau_c$ and $\tau$ the proper times of the comoving
observer and the wall, and
\begin{equation}
\label{eq:physical_velocity_app}
    v \equiv \frac{\td\ell}{\td\tau_c} = \frac{1-\Psi}{1+\Phi}\, R^\prime = (1-\Phi-\Psi)R^\prime
\end{equation}
is the ratio of the proper length $\td\ell = a(1-\Psi)\,\td R$
to the proper time $\td\tau_c = a(1+\Phi)\,\td\eta$. A null
radial trajectory ($\td s^2 = 0$) gives $v = 1$ exactly, and
Eq.~\eqref{eq:gammaNG_app} has no first-order metric correction.

\subsection{Wall action and stress-energy tensor}
\label{app:Tbubble_pert}

As in App.~\ref{app:Tbubble}, the thin-wall action of a bubble sums a Nambu–Goto surface term~\cite[Sec.~13.2]{Vilenkin:2000jqa} and a volume term from the vacuum energy gap $\Delta V$,
\begin{equation}
\label{eq:S_bubble_pert_app}
    S = -\sigma \int \td^3\xi\,\sqrt{-\det\gamma_{ab}} - \Delta V \int \td^4 x\,\sqrt{-g}\,\Theta\!\bigl(r - R(\eta)\bigr)\,,
\end{equation}
with $\gamma_{ab} = g_{\mu\nu}\,\partial_a X^\mu\,\partial_b X^\nu$ the
induced worldvolume metric, $\td^3\xi = \td\eta\,\td\theta\,\td\phi$,
and $X^\mu(\xi^a) = (\eta, R(\eta), \theta, \phi)$ the embedding. In
the perturbed metric \eqref{eq:metric_Newtonian},
\begin{equation}
\begin{split}\label{eq:det_ratio_pert_app}
    \gamma_{ab} & = a^2 {\rm{diag}}\!\left[(-1-2\Phi)\gamma^{-2},\,(1-2\Psi)R^2,\,(1-2\Psi)R^2\sin^2\theta\right]\,, \\
    \sqrt{-\det\gamma_{ab}} & = a^3 R^2\sin\theta\,(1-2\Psi)\,\frac{1+\Phi}{\gamma}, \qquad \sqrt{-g} = a^4r^2\sin\theta(1+\Phi - 3\Psi)\,.
    \end{split}
\end{equation}
The outward unit normal, fixed by $n_\mu\partial_aX^\mu = 0$ and $n_\mu n^\mu = 1$, is $n^\mu = a^{-1}\gamma\bigl((1-2\Phi-\Psi)R^\prime, \,1+\Psi,\,0,\,0 \bigr)$.

Varying the action~\eqref{eq:S_bubble_pert_app} with respect to $g^{\mu\nu}$ yields (see App.~\ref{app:Tbubble})
\begin{equation}
    T^{\mu\nu} = -\Delta V g^{\mu\nu}\,\Theta\bigl(r - R(\eta) \bigr) - \frac{\sigma}{\sqrt{-g}} \int_\Sigma \td^3\xi\,\sqrt{-\det\gamma_{ab}}\,\gamma^{ab}\,\partial_a X^\mu\,\partial_b X^\nu\,\delta^{(4)}\!\bigl(x - X(\xi)\bigr)\,,
\end{equation}
which, using Eq.~\eqref{eq:det_ratio_pert_app} (whose ratio $\sqrt{-\det\gamma_{ab}}/\sqrt{-g}$ evaluates on the wall to $(1+\Psi)/(a\gamma) + \mathcal O(\Phi^2,\Psi^2)$, with $\Phi$ cancelling explicitly and re-entering only through $\gamma$ and $v$) and the projection identity $\gamma^{ab}\,\partial_a X^\mu\,\partial_b X^\nu = g^{\mu\nu} - n^\mu n^\nu$, simplifies to
\begin{equation}
\label{eq:T_singlebub_pert_app}
    T^{\mu\nu} = -\Delta V g^{\mu\nu}\,\Theta\bigl(r - R(\eta) \bigr) -\frac{\sigma}{a\gamma}\,(1+\Psi)\left( g^{\mu\nu} - n^\mu n^\nu \right) \,\delta\!\bigl(r - R(\eta)\bigr)\,.
\end{equation}
For $N$ bubbles nucleated at comoving positions $\vec x_j$ with radii $R_j(\eta)$, replacing
$r\to |\vec x-\vec x_j|$, $R(\eta)\to R_j(\eta)$ and $\gamma\to\gamma_j$ gives the unit normal of the $j$th wall,
\begin{equation}
\begin{split}
n_{(j)}^\mu=\frac{\gamma_j}{a}\left((1-2\Phi-\Psi)\, R_j^\prime,(1+\Psi)\,\hat n_j\right),
& \qquad
n^{(j)}_\mu=a\gamma_j(1-\Psi)\left(-R_j^\prime,\hat n_j\right),
\\
\hat n_j\equiv\frac{\vec x-\vec x_j}{|\vec x-\vec x_j|},
& \qquad
n_{(j)}^\mu n^{(j)}_\mu=1\,,
\end{split}
\end{equation}
and summing over $j$ gives the mixed stress-energy tensor
\be \label{eq:Tbubbles_pert_app}
    T_\mu{}^\nu = -\Delta V\,\delta_\mu{}^\nu \prod_{j=1}^N \Theta\bigl(|\vec x - \vec x_j| - R_j\bigr) - \sum_{j=1}^N \frac{\sigma}{a\gamma_j}(1+\Psi)\bigl(\delta_\mu{}^\nu - n^{(j)}_\mu n_{(j)}^\nu\bigr)\delta\!\bigl(R_j - |\vec x - \vec x_j|\bigr) \,.
\ee
$\Psi$ modifies the wall term of the energy density directly and $R_j$ indirectly, through Eq.~\eqref{eq:physical_velocity_app}. The imperfect fluid decomposition~\eqref{eq:T_decomp} gives the energy density, pressure, peculiar velocity, and anisotropic stress, obtained by reading off $T_0^0$, $T_m^m$, $T_0^{\,m}$, and the traceless part of $T_m^{\,m'}$ from Eq.~\eqref{eq:Tbubbles_pert_app}, using the contractions of the normal vectors $\hat n_j\cdot\hat n_j=1$, $n^{(j)}_0n_{(j)}^0=1-\gamma_j^2$ (equivalent to $\gamma_j^2(1-v_j^2)=1$), and $n^{(j)}_0n_{(j)}^m=-\gamma_j^2R_j^\prime\hat n_j^m$:
\bea \label{eq:rho_pert_app}
    &\rho = -T_0^0 = \Delta V \prod_{j=1}^N \Theta\!\left(|\vec x-\vec x_j|-R_j\right)  + \frac{1+\Psi}{a}\sum_{j=1}^N \sigma \gamma_j\, \delta\!\left(R_j-|\vec x-\vec x_j|\right) \,, \\
    &p = \frac13 T_m^m = -\Delta V \prod_{j=1}^N \Theta\!\left(|\vec x-\vec x_j|-R_j\right) + \frac{1+\Psi}{a}\sum_{j=1}^N \sigma \gamma_j \left( \frac13 - \frac{1}{\gamma_j^2} \right) \delta\!\left(R_j-|\vec x-\vec x_j|\right) \,, \\
    &v^m = -\frac{T_0^{\,m}}{ \rho +  p} = \frac{1}{ \rho +  p}\frac{1+\Psi}{a}\sum_{j=1}^N \sigma \gamma_j R'_j\,\hat n_j^m\,\delta\!\bigl(R_j - |\vec x - \vec x_j|\bigr) \,, \\
    &\Pi_m^{\,m'} = T_m^{\,m'} - \tfrac{1}{3}\delta_m^{\,m'}\, T_l{}^l = \frac{1+\Psi}{a}\sum_{j=1}^N \sigma \gamma_j\!\left(\hat n_m^{(j)}\hat n_{(j)}^{\,m'} - \tfrac{1}{3}\delta_m^{\,m'}\right)\delta\!\bigl(R_j - |\vec x - \vec x_j|\bigr) \,.
\eea
\subsection{Equation of motion}
\label{app:bubble_EOM}
Applying $T^{\mu\nu}_{\,\,;\nu} = 0$ to the tensor of one bubble, Eq.~\eqref{eq:T_singlebub_pert_app}, via the same thin-shell matching (junction conditions) used for domain walls~\cite{Vilenkin:2000jqa}, integrating radially across the wall to turn its $\delta'(r-R)$ piece into a boundary term relating $\gamma$, $\gamma'$, $R$, and $R'$, together with the relations~\eqref{eq:gammaNG_app} and~\eqref{eq:physical_velocity_app} between $\gamma$, $R'$, and $v$, gives
\begin{equation}
\label{eq:gamma_EOM_app}
    \gamma' + (3\mathcal{H} - 3\Psi')\,v^2\,\gamma + 2(1+\Phi+\Psi)\,\frac{v}{R}\,\gamma = \frac{a\,\Delta V}{\sigma}\,(1+\Phi)\,v\,,
\end{equation}
or, in terms of the coordinate velocity,
\begin{equation}
\label{eq:gamma_EOM_coord}
    \gamma' + \bigl[3\mathcal{H}(1 - 2\Phi - 2\Psi) - 3\Psi'\bigr]\,R^{\prime\,2}\,\gamma + \frac{2\, R'}{R}\,\gamma = \frac{a\,\Delta V}{\sigma}\,(1-\Psi)\, R'\,.
\end{equation}
For $\Phi = \Psi = 0$ this reduces to the unperturbed wall equation~\eqref{eq:EOM_wall}.

Conservation of the $N$-bubble stress-energy tensor in $\mathcal D_L$ recovers the continuity equation~\eqref{eq:contNG_app}. Computing $T^{0\nu}_{\,\,;\nu}$ gives
\begin{equation}
    \begin{split}
        0 = T^{0\nu}_{\,\,;\nu} = &-a\,\Delta V(1-\Psi)\sum_{j=1}^N R_j'\,\delta\bigl(|\vec x - \vec x_j| - R_j\bigr)\prod_{k\neq j}^N\Theta\bigl(|\vec x - \vec x_k| - R_k\bigr) \\ 
        & +2\sum_{j=1}^N \sigma\gamma_j\frac{R_j'}{R_j}\,\delta\bigl(|\vec x - \vec x_j| - R_j\bigr) + 3(\mathcal H - \Psi')\sum_{j=1}^N \sigma\gamma_j\,v_j^2\,\delta\bigl(|\vec x - \vec x_j| - R_j\bigr) \\ 
        & + \sum_{j=1}^N \sigma\gamma_j'\,\delta\bigl(|\vec x - \vec x_j| - R_j\bigr)\,.
    \end{split}
\end{equation}
By the decomposition~\eqref{eq:rho_pert_app}, these terms match the continuity equation~\eqref{eq:contNG_app}. First,
\bea
\rho' + \frac{\rho+p}{\mathcal H}\nabla^2 v = & -\Delta V \sum_{j=1}^N R'_j\,\delta\bigl(|\vec x - \vec x_j| - R_j\bigr)\prod_{k\neq j}^N\Theta\bigl(|\vec x - \vec x_k| - R_k\bigr) \\ & - \frac{1+\Psi}{a}\mathcal H \sum_{j=1}^N\sigma\gamma_j\,\delta\bigl(|\vec x - \vec x_j| - R_j\bigr) + \frac{\Psi'}{a}\sum_{j=1}^N\sigma\gamma_j\,\delta\bigl(|\vec x - \vec x_j| - R_j\bigr) \\ & + \frac{1+\Psi}{a}\sum_{j=1}^N\sigma\gamma_j'\,\delta\bigl(|\vec x - \vec x_j| - R_j\bigr) + \frac{1+\Psi}{a} 2 \sum_{j=1}^N\sigma\gamma_j\frac{R_j'}{R_j}\,\delta\bigl(|\vec x - \vec x_j| - R_j\bigr)\,.
\eea
We also have
\begin{equation}
    3\mathcal H(\rho+p) = \frac{1+\Psi}{a}\mathcal H \sum_{j=1}^N\sigma\gamma_j(1+3v_j^2)\,\delta\bigl(|\vec x - \vec x_j| - R_j\bigr)\,,
\end{equation}
and
\begin{equation}
    -3\Psi'(\rho+p) = -\frac{\Psi'}{a} \sum_{j=1}^N\sigma\gamma_j(1+3v_j^2)\,\delta\bigl(|\vec x - \vec x_j| - R_j\bigr)\,.
\end{equation}
Combining these terms recovers $T^{0\nu}_{\,\,;\nu} = 0$ multiplied by $(1+\Psi)/a$, confirming consistency with linearised gravity in the Newtonian gauge.

\subsection{False-vacuum fraction in the perturbed metric}
\label{app:F_Newton}

The expected number of bubbles nucleated in the physical four-volume element $\sqrt{-g}\,\td^4 x = a^4(1+\Phi-3\Psi)\,\td\eta\,\td^3 x$ of remaining false vacuum is
\begin{equation}
    \td N_b(\eta') = \Gamma(\eta')\,a^4(\eta')\,\bigl[1+\Phi(\eta') - 3\Psi(\eta')\bigr]\,V_{\rm false}(\eta')\,\td\eta',
\end{equation}
with $\Gamma$ the nucleation rate. Inverting Eq.~\eqref{eq:physical_velocity_app}, a bubble nucleated at $\eta'$ has comoving radius
\begin{equation}
\label{eq:bubble_radius_Newton}
    R(\eta;\eta') = \int_{\eta'}^{\eta}\td\tilde\eta\,\frac{1+\Phi(\tilde\eta)}{1-\Psi(\tilde\eta)}\,v(\tilde\eta),
\end{equation}
and areal radius $r(\eta;\eta') = a(\eta)[1-\Psi(\eta)]\,R(\eta;\eta')$. The following probability that a point lies inside false vacuum~\cite{Guth:1981uk,Turner:1992tz,Hindmarsh:2019phv,Gouttenoire:2023naa} reads, to first order in $(\Phi,\Psi)$,
\bea \label{eq:F_Newtonian_gauge}
    \bar F(\eta) &= \exp\!\left[-\frac{4\pi}{3}\!\int^\eta \td\eta'\,\Gamma(\eta')\,a^4(\eta')\,\bigl[1+\Phi(\eta') - 3\Psi(\eta')\bigr]\,R^3(\eta;\eta')\right] \\
    &= \exp\!\left[-\frac{4\pi}{3}\!\int^\eta \td\tau_c'\,\Gamma(\eta')\,\tilde r^{\,3}(\eta;\eta')\right],
\eea
with $\td\tau_c' = a(1+\Phi)\,\td\eta'$ the proper time of comoving observers and
\be
    \tilde r(\eta;\eta')\;\equiv\;a(\eta')[1-\Psi(\eta')]\,R(\eta;\eta')
\ee
the comoving radius converted to physical units at the nucleation time $\eta'$. So $\bar F$ is set by the physical bubble volume seen by comoving observers, generalising the flat-space result~\eqref{eq:F_bkg}. For $\Phi = \Psi = 0$, Eq.~\eqref{eq:F_Newtonian_gauge} reduces to the result in flat FLRW used in the main text. Similarly, the probability distributions of $(\tilde\eta_j,d_j)$ in Eqs.~\eqref{eq:p_etaj}--\eqref{eq:pd} acquire $(1+\Phi-3\Psi)$-corrections to the nucleation rate, with $R'(\eta;\eta_n) = (1+\Phi(\eta)+\Psi(\eta))\,v$. Evaluated on the history of Fig.~\ref{fig:bkg_and_pert}, these corrections stay near the ten-percent level up to $t_{\max}$, below the fluctuation $F_L/\bar F-1$ that the main text keeps, and the wall energy keeps a correction of this size after percolation. As such, these effects can be treated as the next-to-leading order compared to the perturbations sourced directly by the bubble nucleation history, so we neglect them in the main text of this work.

%% ---------------------------------------------------------------------

\section{Statistical averages of the sources from late bubbles}
\label{app:late_time}

This appendix computes the late part $\langle X\rangle_L^{(>j_c)}$ of Eq.~\eqref{eq:F_L_split}, the average over the untracked bubbles $j>j_c$, for the wall sources of the systems~\eqref{eq:sysA} and~\eqref{eq:sysB}. They are the scalar potentials $v$ and $\Pi$ of the wall momentum and stress, Eq.~\eqref{eq:vPi_decomp}, and their Laplacians, written $\nabla^2 q\equiv(\bar\rho+\bar p)\,\nabla^2 v/\mathcal H$ and $\nabla^2\Pi$. Scenario~A uses $\nabla^2 q$, $\nabla^2\Pi$ and $\Pi$ from all walls. In scenario~B a wall turns into plasma when it collides, so the same three sources, marked $(w)$, come only from the walls that have not yet collided. Scenario~B also needs $v^{(w)}$ itself, because the plasma momentum in Eq.~\eqref{eq:sysB} is the total momentum minus the wall part $(\bar\rho+\bar p)\,\langle v\rangle_L^{(w)}/\mathcal H$. The split is at the time $\eta_*$ at which, on average, $j_c$ bubbles have reached $\mathcal D_L$,
\be \label{eq:eta_star_def}
    \bar N_L(\eta_*)=j_c\,,
\ee
with $\bar N_L$ the expected number of bubbles of Eq.~\eqref{eq:Nkbar}.

Each source averages to zero over histories, since the fluxes are Laplacians of a mean that is uniform in space, and the constants $C_v$ and $C_\Pi$, Eq.~\eqref{eq:CvCPi}, remove the mean of the potentials. The late part is therefore minus the mean of the first $j_c$ bubbles over histories,
\be \label{eq:late_minus_mean}
    \langle X\rangle_L^{(>j_c)}=-\overline{\langle X\rangle_L^{(\le j_c)}}\,.
\ee

We split the late bubbles by nucleation time into recent ones, $\eta_n>\eta_*$, and remnants, $\eta_n<\eta_*$,
\be \label{eq:rec_rem_intro}
    \langle X\rangle_L^{(>j_c)}=\langle X\rangle_{\rm rec}+\langle X\rangle_{\rm rem}\,.
\ee
A recent bubble reaches $\mathcal D_L$ after $\eta_*$ from any distance, so it enters with its full average over positions. This gives $\langle X\rangle_{\rm rec}=0$ for the fluxes, Sec.~\ref{app:late_rec_prev}, while for the potentials $\langle X\rangle_{\rm rec}$ cancels the part of $C_v$ and $C_\Pi$ from $\eta_n>\eta_*$, Eq.~\eqref{eq:potentials_late_split}. A bubble nucleated at $\eta_n<\eta_*$ is among the first $j_c$ if it nucleates within $\tilde d_\star=L+\eta_*-\eta_n$ of the centre of $\mathcal D_L$, since its wall then reaches $\mathcal D_L$ before $\eta_*$, Fig.~\ref{fig:appD_late}. The remnants are therefore the bubbles nucleated before $\eta_*$ beyond $\tilde d_\star$. Their momentum flux stops at $\eta=\eta_*+2L$, when the first $j_c$ bubbles all enclose $\mathcal D_L$.

The systems~\eqref{eq:sysA} and~\eqref{eq:sysB} take $\nabla^2 q$ from Eq.~\eqref{eq:B_rem_explicit_prev}, $\nabla^2\Pi$ from Eqs.~\eqref{eq:Pi_rem_regime1_prev} and~\eqref{eq:Pi_rem_regime2_prev}, and $\Pi$ and $v^{(w)}$ from Eq.~\eqref{eq:potentials_late_split}, with Eqs.~\eqref{eq:Pi_potential_rem_po} and~\eqref{eq:Pi_potential_rem_fo} for $\Pi$ and Eqs.~\eqref{eq:v_potential_rem_po} and~\eqref{eq:v_potential_rem_fo} for $v^{(w)}$.

\subsection{Ensemble average in crossing variables}
\label{app:late_avg_prev}
For a bubble nucleated at $\eta_n$ we write
\be \label{eq:mu_def_prev}
    \Delta\eta \equiv \eta-\eta_*\,,
    \qquad
    R_n\equiv R(\eta;\eta_n)\,,
    \qquad
    \mu_n\equiv\Gamma(\eta_n)\,a(\eta_n)^4\,\overline{\sigma\gamma}(\eta;\eta_n)\,.
\ee
The contribution to the coarse-grained $\langle\nabla^2q\rangle_L$ and $\langle\nabla^2\Pi\rangle_L$ from an individual bubble is given by the equations~\eqref{eq:sources} and~\eqref{eq:Pi_source}. We sum contributions from $j>j_c$ bubbles, averaging over their appearance time and nucleation distance following distributions~\eqref{eq:p_etaj}--\eqref{eq:pd}. For bubbles arriving or nucleating late in the patch, the Poisson distribution can be approximated by the delta function,
\begin{equation}
\label{eq:poisson_delta_prev}
p_{\tilde\eta}(\tilde\eta_j;L)\simeq
\frac{\td\bar N_L(\tilde\eta_j)}{\td\tilde\eta_j}\,\delta_D\!\bigl(\bar N_L(\tilde\eta_j)-j\bigr),
\end{equation}
so the discrete sum over $j>j_c$ bubbles can be approximated by an integral over the crossing time
$\tilde\eta\in(\eta_*,\eta]$. Indeed, for a Poisson process of intensity
$\mathcal N(\tilde\eta,\tilde d)$, the ensemble average of
$\sum_j g(\tilde\eta_j,\tilde d_j)$ equals
$\int\!\td\tilde\eta\,\td\tilde d\,\mathcal N(\tilde\eta,\tilde d)\,g(\tilde\eta,\tilde d)$. In our case, $\mathcal N(\tilde\eta,\tilde d)$ is the nucleation density that enters~\eqref{eq:pd}, 
\begin{equation}
\label{eq:N_def_prev}
\mathcal{N}(\tilde\eta,\tilde d)
=
\Gamma(\tilde\eta)\,a(\tilde\eta)^4\,\Theta(L-\tilde d)
+
\int_{-\infty}^{\tilde\eta}\!\td\eta_n\,
\Gamma(\eta_n)\,a(\eta_n)^4\,
\delta_D\!\bigl(L+R(\tilde\eta;\eta_n)-\tilde d\bigr)
R'(\tilde\eta;\eta_n),
\end{equation}
which splits into a bulk term (bubbles born
inside $\mathcal{D}_L$) and a flux term (walls crossing
$\partial\mathcal{D}_L$).
The ensemble average for late bubbles gives then
\begin{align}
\label{eq:B_avg_prev}
\langle\nabla^2 q\rangle_L^{(>j_c)}
&=
-\frac{3\pi}{a(\eta)L^3}
\int_{\eta_*}^{\eta}\!\td\tilde\eta
\int_0^\infty\!\td\tilde d\;
\tilde d\,\bigl[\tilde d^2- R_n^2-L^2\bigr]\,
\mathcal{N}(\tilde\eta,\tilde d)\,\overline{\sigma\gamma}(\eta;\eta_n)\,
\Theta^{\rm bdy}\,,\\[2mm]
\label{eq:Pi_avg_expr_prev}
\langle\nabla^2 \Pi\rangle_L^{(>j_c)}
&=
\frac{\mathcal H^2}{\bar\rho+\bar p}\,
\frac{12\pi}{a(\eta)}
\int_{\eta_*}^{\eta}\!\td\tilde\eta
\int_0^\infty\!\td\tilde d\;
\tilde d^2\,\mathcal{N}(\tilde\eta,\tilde d)\,
\overline{\sigma\gamma}(\eta;\eta_n)\,
\mathcal{K}_\Pi(\tilde d, R_n),.
\end{align} 
Using the ultra-relativistic wall trajectory $R(\eta;\eta_n)\simeq\eta-\eta_n$,
the nucleation time is fixed by
\begin{equation}
\label{eq:eta_n_fix_prev}
\eta_n=\tilde\eta-\max[0,\tilde d-L].
\end{equation}

Following Eq.~\eqref{eq:sources}, the momentum flux is active only for bubbles that intersect the domain boundary $\partial\mathcal D_L$. This is indicated by the product of Theta functions,
\begin{equation}
\label{eq:Theta_bdy_def_prev}
\Theta^{\rm bdy}
\equiv
\Theta(R_n+L-\tilde d)\,
\Theta(\tilde d-|L-R_n|)\,.
\end{equation}
For the late bubbles we also approximate $F_L^{\neq j}$ by $\bar F$, the same for every history, so that the collision-averaged wall energy density~\eqref{eq:sigmgamma_avg} takes the form
\begin{equation}
    \label{eq:siggam_av_late_app_prev}
\overline{\sigma\gamma}(\eta;\eta_n)
=
\bar F(\eta)\,\sigma\gamma(\eta,\eta_n)
-\!\int_{\eta_n}^{\eta}\!\td\eta_c\,
\bar F'(\eta_c)\,
\sigma\gamma(\eta,\eta_n,\eta_c).
\end{equation}

In scenario~B only the first, uncollided term is kept, as collided wall fragments thermalize instantly and do not contribute to the sources.

The geometric kernel of the source of the anisotropic stress has a
partial overlap (po) and full overlap (fo) branch,
\begin{equation}
\label{eq:KPi_def_prev}
\mathcal{K}_\Pi(\tilde d,R_n)
=
\frac{\mathcal{P}_L(\tilde d,R_n)}{16\,\tilde d\,R_n\,L^3}\,
\Theta^{\rm po}
-\frac{1}{R_n}\,\Theta^{\rm fo},
\qquad
\mathcal{P}_L(\tilde d,R_n)
\equiv
4L^2(L-\tilde d)^2
-\bigl(L^2+R_n^2-\tilde d^2\bigr)^2,
\end{equation}
with supports
\begin{equation}
\label{eq:Pi_supports_prev}
\Theta^{\rm po}
=\Theta(\tilde d-|L-R_n|)\,
\Theta(L+R_n-\tilde d),
\qquad
\Theta^{\rm fo}
=\Theta(R_n-L-\tilde d).
\end{equation}
The partial overlap branch describes bubbles whose walls cross
$\partial\mathcal{D}_L$, and the full overlap branch, those fully
covering $\mathcal{D}_L$ and contributing only to
$\left<\nabla^2\Pi\right>_L^{(>j_c)}$. Keeping $L\mathcal H_{\max}\geq 1$, bubbles need to substantially outgrow the Hubble horizon to fall in the full overlap branch, so we expect this part of the source to activate only at very late times, $\eta \geq \eta_* + 2L$.

\subsection{Reparametrisation by nucleation time}
\label{app:late_eta_n_prev}

In both Eqs.~\eqref{eq:B_avg_prev} and~\eqref{eq:Pi_avg_expr_prev}, switching
the time variable from $\tilde\eta$ to $\eta_n$ unifies the two
branches of $\mathcal{N}$. In the bulk branch ($\tilde d\le L$) the appearance of the bubble is equivalent to its nucleation, so $\tilde\eta=\eta_n$. In the flux branch ($\tilde d\ge L$), the nucleation time of the bubble is fixed by its nucleation distance via $\tilde\eta=\eta_n+\tilde d-L$, which follows from the integration of the Dirac delta for walls travelling on the null trajectory~\eqref{eq:Rapprox}. As such, both branches can be rewritten with the nucleation time as the outer integration variable and unified to sweep over the full range of $\tilde d$ at fixed $\eta_n$. The resulting sources after the time reparametrisation read
\bea
\label{eq:q_eta_n_prev}
\langle\nabla^2 q\rangle_L^{(>j_c)}
&=
-\frac{3\pi}{a(\eta)L^3}
\int_{-\infty}^{\eta}\!\td\eta_n\,
\mu_n
\,
\mathcal{I}(R_n;L),
\\
\langle\nabla^2 \Pi\rangle_L^{(>j_c)}
&=
\frac{\mathcal H^2}{\bar\rho+\bar p}\,
\frac{12\pi}{a(\eta)}
\int_{-\infty}^{\eta}\!\td\eta_n\,
\mu_n\,K_\Pi(R_n;L),
\eea
with $\mu_n\equiv\Gamma(\eta_n)\,a(\eta_n)^4\,\overline{\sigma\gamma}(\eta;\eta_n)$
recalling the wall energy of Eq.~\eqref{eq:mu_def_prev}. With this change of integration variable, the integration over the nucleation distance reduces to one-dimensional kernels
\begin{equation}
    \begin{aligned}
\label{eq:kernels_reduced_prev}
\mathcal{I}(R_n;L)
&\equiv
\begin{cases}
    \int_{|L-R_n|}^{L+R_n}\!\td\tilde d\;
\tilde d\,\bigl[\tilde d^2-R_n^2-L^2\bigr], \quad &\eta_n \ge \eta_* \\
\int_{d_0}^{L+R_n}\!\td\tilde d\;
\tilde d\,\bigl[\tilde d^2-R_n^2-L^2\bigr], \quad &\eta_n < \eta_*
\end{cases}\,,
\\
K_\Pi(R_n;L)
&\equiv
\begin{cases}
\int_0^{L+R_n}\!\td\tilde d\;
\tilde d^2\,\mathcal{K}_\Pi(\tilde d,R_n), \quad& \eta_n \ge \eta_* \\
\int_{L+\eta_*-\eta_n}^{L+R_n}\!\td\tilde d\;
\tilde d^2\,\mathcal{K}_\Pi(\tilde d,R_n), \quad& \eta_n < \eta_*
\end{cases}\,,
\end{aligned}
\end{equation}
where $d_0 = \max[L + \eta_* - \eta_n, R_n - L]$. Since $R_n = \eta - \eta_n = (\eta - \eta_*) + (\eta_* - \eta_n)$, the $\max$ function selects the first term if $\eta - \eta_* \le 2L$ and the second one otherwise. We define
\begin{equation}
\label{eq:d_star_def_prev}
\tilde d_\star(\eta_n)\equiv L+\eta_*-\eta_n,
\end{equation}
which separates the (nucleation time $\eta_n$ - nucleation distance $\tilde d$) plane into regions with bubbles arriving into $\mathcal D_L$ before ($j\le j_c$) or after ($j>j_c$) $\eta_*$.

\subsection{Split at \texorpdfstring{$\eta_*$}{eta*}}
\label{app:late_split_prev}

\begin{figure}
\centering\includegraphics[width=\textwidth]{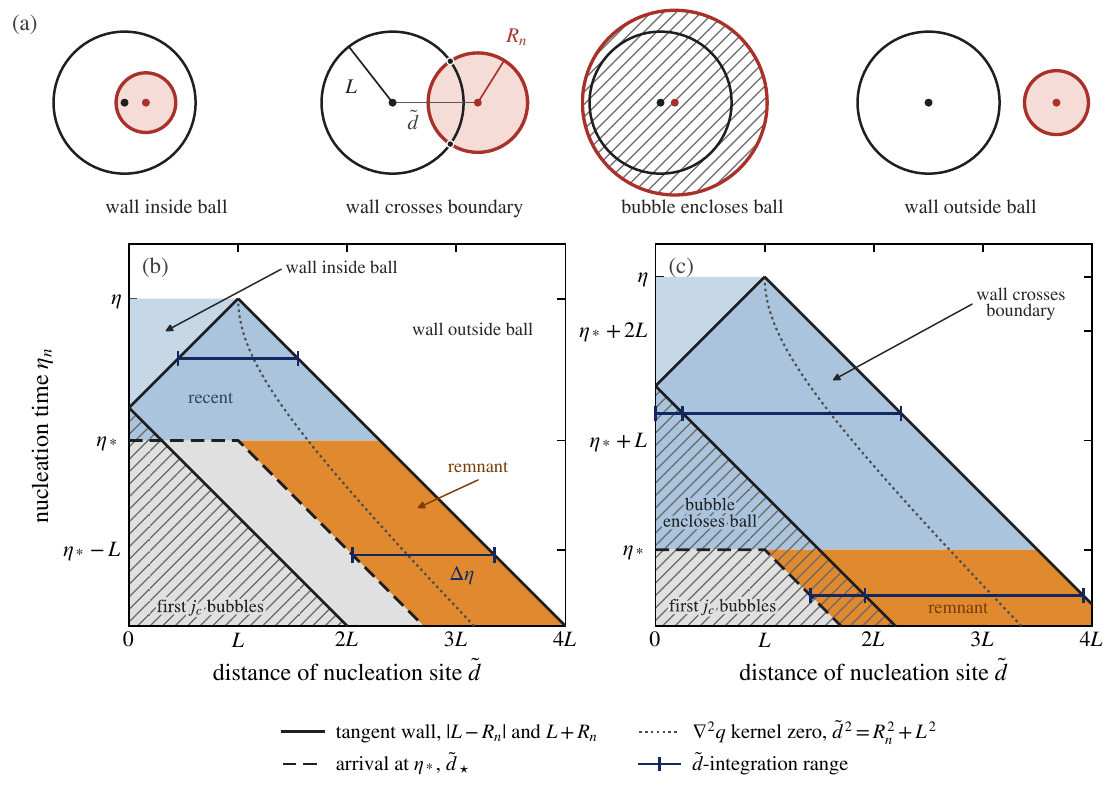}
\caption{Integration domain of the late bubbles' contribution. (a) A wall of radius $R_n$ nucleated at distance $\tilde d$ from the centre of $\mathcal D_L$ can sit inside the ball, cross its boundary, enclose the ball or stay outside it. (b), (c) The same cases in the plane $(\tilde d,\eta_n)$ at fixed $\eta$, for $\Delta\eta<2L$ and $\Delta\eta>2L$. The dashed line $\tilde d_\star$ separates the first $j_c$ bubbles (grey) from the recent (blue) and remnant (orange) ones. The fluxes come from the walls crossing the boundary and, for $\nabla^2\Pi$, from the enclosing bubbles (hatched). The walls inside the ball (pale blue) feed only the potentials $v$ and $\Pi$, whose recent part cancels a share of $C_v$ and $C_\Pi$. Integration is performed first along the $\tilde d$ axis, which evaluates to zero for recent bubbles. The width of the $\tilde d$ range for remnant bubbles depends on $\Delta\eta$, including walls crossing the boundary of $\mathcal D_L$, and also bubbles fully overlapping the ball once $\Delta\eta>2L$. The dotted curve marks where the $\nabla^2 q$ kernel changes sign. }
\label{fig:appD_late}
\end{figure}

A wall crossing $\partial\mathcal{D}_L$ during $(\eta_*,\eta]$ belongs either to a \emph{recent} bubble nucleated inside this window (nucleating inside or outside the patch $\mathcal D_L$), or a
\emph{remnant} nucleated before $\eta_*$, nucleating outside $\mathcal D_L$. Figure~\ref{fig:appD_late} draws both populations in the plane of distance and nucleation time, where every limit of the $\tilde d$-integrals is a straight line because the walls move on the null trajectory~\eqref{eq:Rapprox}. A formal distinction between these two populations is manifested in the kernels~\eqref{eq:kernels_reduced_prev} entering the late bubble sources, which are constructed to exclude bubbles entering $\mathcal D_L$ before $\eta_*$. Splitting
Eq.~\eqref{eq:q_eta_n_prev}'s $\eta_n$-integral at $\eta_*$ gives, for each
source,
\begin{equation}
\label{eq:late_split_rec_rem_prev}
\langle\nabla^2 q\rangle_L^{(>j_c)}
=\langle\nabla^2 q\rangle_{\rm rec}+\langle\nabla^2 q\rangle_{\rm rem},
\qquad
\langle\nabla^2 \Pi\rangle_L^{(>j_c)}
=\left<\nabla^2\Pi\right>_{\rm rec}+\left<\nabla^2\Pi\right>_{\rm rem},
\end{equation}
with
\begin{align}
\label{eq:B_rec_rem_def_prev}
\langle\nabla^2 q\rangle_{\rm rec/rem}
&=
-\frac{3\pi}{a(\eta)L^3}
\int_{\rm rec/rem}\!\td\eta_n\;
\mu_n\,
\mathcal{I}(R_n;L),\\[2mm]
\label{eq:Pi_rec_rem_def_prev}
\left<\nabla^2\Pi\right>_{\rm rec/rem}
&=
\frac{\mathcal H^2}{\bar\rho+\bar p}\,
\frac{12\pi}{a(\eta)}
\int_{\rm rec/rem}\!\td\eta_n\;
\mu_n\,K_\Pi(R_n;L),
\end{align}
where the labels rec and rem denote $\eta_n\in(\eta_*,\eta]$ and
$\eta_n\in(-\infty,\eta_*]$. We drop the superscript $(>j_c)$ for brevity. 

\subsection{Vanishing of the recent contribution}
\label{app:late_rec_prev}
Having split late bubble contributions by their nucleation time relative to $\eta_*$, we can treat each case individually. For the recent contributions, we have 
\begin{align}
\label{eq:q_rec_prev}
\langle\nabla^2 q\rangle_{\rm rec}
&=
-\frac{3\pi}{a(\eta)L^3}
\int_{\eta_*}^\eta\!\td\eta_n\;
\mu_n\,
\int_{|L-R_n|}^{L+R_n}\!\td\tilde d\;
\tilde d\,\bigl[\tilde d^2-R_n^2-L^2\bigr],\\[2mm]
\label{eq:Pi_rec_prev}
\left<\nabla^2\Pi\right>_{\rm rec}
&=
\frac{\mathcal H^2}{\bar\rho+\bar p}\,
\frac{12\pi}{a(\eta)}
\int_{\eta_*}^\eta\!\td\eta_n\;
\mu_n\,
\int_0^{L+R_n}\!\td\tilde d\;
\tilde d^2\,\mathcal{K}_\Pi(\tilde d,R_n),
\end{align}

For each source, the recent contribution vanishes, as the integral over the nucleation distance $\tilde d$ reduces to $0$. For $\langle\nabla^2 q\rangle_{\rm rec}$, the computation is straightforward, and it exploits the fact that the integrand is an exact derivative,
\begin{equation}
\label{eq:antideriv_1_prev}
\tilde d\,\bigl[\tilde d^2-R_n^2-L^2\bigr]
=\frac{1}{4}\frac{\td}{\td\tilde d}
 \bigl(\tilde d^2-R_n^2-L^2\bigr)^2.
\end{equation}
The antiderivative $(\tilde d^2-R_n^2-L^2\bigr)^2$ takes the same value $4R_n^2L^2$ at both endpoints of the integration domain, so the integral vanishes identically.

A similar argument applies to the integral entering $\left<\nabla^2\Pi\right>_{\rm rec}$. The integrand in the partial overlap (po) branch is 
\begin{equation}
\label{eq:antideriv_2_prev}
\tilde d\left(4L^2(L-\tilde d)^2
-\bigl(L^2+R_n^2-\tilde d^2\bigr)^2\right)
=-\frac{1}{6}\frac{\td}{\td\tilde d}
 \Bigl\{\bigl[(\tilde d-L)^2-R_n^2\bigr]^2\bigl(\tilde d^2+4L\tilde d+L^2-R_n^2\bigr)\Bigr\}.   
\end{equation}
The antiderivative vanishes at $\tilde d = L\pm R_n$, so $\left<\nabla^2\Pi\right>_{\rm rec}$ receives no contribution from bubbles with $R_n \le L$. If $R_n>L$, the partial overlap branch of the $K_\Pi(R_n;L)$ integral, whose lower limit is then $\tilde d = R-L$, evaluates to $+(R_n-L)^3/(3R_n)$. However, in this case the anisotropic stress is also generated by bubbles that outgrow and cover $\mathcal D_L$, represented by the full overlap (fo) branch. Their impact,
\be
-\int_0^{R_n-L}\!\td\tilde d\;
\frac{\tilde d^2}{R_n}\,,
\ee
cancels exactly the remaining contribution from the partially overlapping bubbles.
Therefore, for both sources we recover
\begin{equation}
\label{eq:late_rec_zero_prev}
\left<\nabla^2 q\right>_{\rm rec}=0,
\qquad
\left<\nabla^2\Pi\right>_{\rm rec}=0.
\end{equation}
Physically, an unconstrained recent bubble's inward and outward wall
contributions cancel exactly: momentum flux sums to zero, and the anisotropic stress integrates to zero by spherical
symmetry. For the remnant ($\eta_n < \eta_*$) population, this symmetry is broken, as this population consists of bubbles nucleating in a specific distance range outside $\mathcal D_L$, with bubbles nucleating inside, or reaching $\mathcal D_L$ by $\eta_*$ being treated individually and not included in the late bubbles sum. 

\subsection{Remnant contribution}
\label{app:late_rem_prev}
Bubbles that nucleated before $\eta_*$, but do not reach $\mathcal D_L$ before that time are also treated as a late contribution, and are included in the remnant parts $\left<\nabla^2 q\right>_{\rm rem}$ and $\left<\nabla^2\Pi\right>_{\rm rem}$. These bubbles contribute to the momentum density flux only if they are crossing $\mathcal D_L$, so the lower limit of the $\tilde d$ integral is $\tilde d_\star(\eta_n)$ if $\Delta\eta \le 2L$ or $R_n-L$ otherwise. In the latter case, the integration kernel $\mathcal{I}(R;L)$ again vanishes, as the amount of time passing between $\eta_*$ and $\eta$ makes the remnant sector equally sensitive to bubbles generating inward and outward momentum flux. As such, $\left<\nabla^2 q\right>_{\rm rem}$ is active only at $\eta < \eta_* +2L$. Evaluating the $\tilde d$ integral with $R_n = \eta - \eta_n$ gives 
\begin{equation}
\label{eq:I_trunc_identity_prev}
\int_{\tilde d_\star(\eta_n)}^{L+R_n}\!\td\tilde d\;\tilde d\,\bigl[\tilde d^2-R_n^2-L^2\bigr]
=
\frac14
\Delta\eta\,(2L-\Delta\eta)\,
(\eta+\eta_*-2\eta_n)\bigl[\eta+\eta_*-2\eta_n+2L\bigr].
\end{equation}
Inserting this into Eq.~\eqref{eq:B_rec_rem_def_prev}, and substituting back
$\mu_n=\Gamma(\eta_n)\,a(\eta_n)^4\overline{\sigma\gamma}(\eta;\eta_n)$ from the
definition~\eqref{eq:mu_def_prev}, gives
\begin{equation}
\label{eq:B_rem_explicit_prev}
\begin{aligned}
\left<\nabla^2 q\right>_{\rm rem}
={} & -\frac{3\pi}{4\,a(\eta)L^3}\,
     \Theta(2L-\Delta\eta)\,\Delta\eta\,(2L-\Delta\eta)\\
&\times\!\int_{-\infty}^{\eta_*}\!\td\eta_n\,
     \Gamma(\eta_n)\,a(\eta_n)^4\,
     (\eta+\eta_*-2\eta_n)(\eta+\eta_*-2\eta_n+2L)\,
     \overline{\sigma\gamma}(\eta;\eta_n).
\end{aligned}
\end{equation}

The Laplacian of the anisotropic stress is influenced both by the bubbles crossing the boundary of $\mathcal D_L$ and those fully enclosing the ball $\mathcal D_L$. For $\Delta\eta < 2L$, the remnant part includes only the bubbles that intersect the boundary of the patch, while for $\Delta\eta>2L$ there are additionally bubbles that sweep through $\mathcal D_L$. We split 
\begin{equation}
\label{eq:Pi_rem_piecewise_prev}
\left<\nabla^2\Pi\right>_{\rm rem}
=
\Theta(2L-\Delta\eta)\,
\left<\nabla^2\Pi\right>_{\rm rem}^{(<)}
+
\Theta(\Delta\eta-2L)\,
\left<\nabla^2\Pi\right>_{\rm rem}^{(>)},
\end{equation}
so that in the first term the $\tilde d$ integration range stays in the partial overlap branch,
\be
\label{eq:K_PI_po}
K_\Pi(R_n;L) = \frac{1}{16R_nL^3}\int_{\tilde d_\star}^{L+R_n}\!\td\tilde d\;
\tilde d\,\mathcal P_L(\tilde d, R_n)\,,
\ee
and
\begin{equation}
\label{eq:Pi_rem_regime1_prev}
\left<\nabla^2\Pi\right>_{\rm rem}^{(<)}
=
\frac{\mathcal H^2}{\bar\rho+\bar p}\,
\frac{3\pi}{4\,a(\eta)\,L^3}
\int_{-\infty}^{\eta_*}\!\td\eta_n\,
\frac{\mu_n}{R_n}
\int_{\tilde d_\star(\eta_n)}^{L+R_n}\!\td\tilde d\;
\tilde d\,\mathcal{P}_L(\tilde d,R_n).
\end{equation}
$\left<\nabla^2\Pi\right>_{\rm rem}^{(>)}$ includes both the partial and full overlap branches, split at $\tilde d=R_n-L$:
\begin{equation}
\begin{aligned}
\label{eq:Pi_rem_regime2_prev}
\left<\nabla^2\Pi\right>_{\rm rem}^{(>)}
&=
\frac{\mathcal H^2}{\bar\rho+\bar p}\,
\frac{3\pi}{a(\eta)}
\int_{-\infty}^{\eta_*}\!\td\eta_n\,
\frac{\mu_n}{R_n}\!
\left\{
-4\!\int_{\tilde d_\star(\eta_n)}^{R_n-L}\!\td\tilde d\;
\tilde d^2
+\frac{1}{4L^3}\!
\int_{R_n-L}^{L+R_n}\!\td\tilde d\;
\tilde d\,\mathcal{P}_L(\tilde d,R_n)
\right\} \\
&=\frac{\mathcal H^2}{\bar\rho+\bar p}\,
\frac{4\pi}{a(\eta)}
\int_{-\infty}^{\eta_*}\!\td\eta_n\,
\frac{\mu_n}{R_n}\,\tilde d_\star(\eta_n)^3
\,.
\end{aligned}
\end{equation}
The lower limit $\tilde d_\star$ keeps only bubbles that reach $\mathcal D_L$ after $\eta_*$, the upper limit $L+R_n$ is the largest distance from which a wall still reaches $\mathcal D_L$, and $R_n-L$ separates the partial and full overlap branches. The cutoff $\Delta\eta=2L$ is the time light takes to cross $\mathcal D_L$. For $\Delta \eta > 2L$ all $j \le j_c$ bubbles that reached $\mathcal D_L$ below $\eta_*$ now fully overlap it, so $\left<\nabla^2\Pi\right>_{\rm rem}^{(>)}$ exactly balances the contribution they leave in the homogeneous limit.

% \R{Introducing the midpoint radius $\bar R\equiv\eta_m-\eta_n$, so that $\eta+\eta_*-2\eta_n=2\bar R$ and the two linear factors multiply to $4\bar R(\bar R+L)$, and trading $\eta_n$ for $\bar R$, gives for $\Delta\eta<2L$
% \be \label{eq:B_rem_Rbar_prev}
%     \langle\nabla^2 q\rangle_{\rm rem}=-\frac{3\pi}{a(\eta)L^3}\,\Delta\eta\,(2L-\Delta\eta)\int_{\Delta\eta/2}^{\infty}\!\td\bar R\;\Gamma(\eta_m-\bar R)\,a(\eta_m-\bar R)^4\,\bar R(\bar R+L)\,\overline{\sigma\gamma}(\eta;\eta_m-\bar R)\,,
% \ee
% and $\langle\nabla^2 q\rangle_{\rm rem}=0$ for $\Delta\eta\ge2L$. The lower limit $\bar R=\Delta\eta/2$ is the smallest midpoint radius of a wall still crossing $\partial\mathcal D_L$ at $\eta$.}

\subsection{Scalar potentials}
Computation of $\langle v\rangle_L^{(>j_c)}$ and $\langle \Pi\rangle_L^{(>j_c)}$ follows the same scheme as for their Laplacians. Averaging over nucleation times and distances of late bubbles, their ensemble average applied to~\eqref{eq:potentials} gives
\begin{align}
\label{eq:v_late_prev}
    \langle v\rangle_L^{(>j_c)} &= -\frac{3\mathcal H}{(\bar\rho+\bar p)\,a(\eta)L^3}\int_{\eta_*}^{\eta}\!\td\tilde\eta\int_0^\infty\!\td\tilde d\;\tilde d^2\,\mathcal N(\tilde\eta,\tilde d)\,\overline{\sigma\gamma}(\eta;\eta_n)\,V^{(L)}(R_n,\tilde d)\,\partial_\eta R_n + C_v\,, \\
    \langle \Pi\rangle_L^{(>j_c)} &=\frac{\mathcal H^2}{(\bar\rho+\bar p)} \frac{4\pi}{5a(\eta)L^3}\int_{\eta_*}^{\eta}\!\td\tilde\eta\int_0^\infty\!\td\tilde d\;\tilde d^2\,\mathcal N(\tilde\eta,\tilde d)\,\overline{\sigma\gamma}(\eta;\eta_n)\,R_n^4\,\mathcal{F}^{\Pi}(R_n,\tilde d) + C_{\Pi}\,,
\end{align}
with $V^{(L)}$ the overlap volume of Eq.~\eqref{eq:D_eq} and $\mathcal F^\Pi$ the kernel of Eq.~\eqref{eq:uncollided_kernels}. Once again we can reparametrize the outer integral to sweep over the nucleation time $\eta_n$. Splitting the resulting integrals at $\eta_*$, we identify the recent and remnant contributions to the potentials. For the recent contribution, bubbles nucleated after $\eta_*$ give $\int_0^\infty\td\tilde d\,\tilde d^2V^{(L)}=4\pi L^3R_n^3/9$ and $\int_0^\infty\td\tilde d\,\tilde d^2\mathcal F^\Pi=L^3/3$, which cancel the part of the constants $C_v$ and $C_\Pi$, Eq.~\eqref{eq:CvCPi}, that comes from $\eta_n>\eta_*$. The late potentials are therefore
\be \label{eq:potentials_late_split}
    \langle v\rangle_L^{(>j_c)}=\langle v\rangle_{\rm rem}+C_v^{(<)}\,,
    \qquad
    \langle \Pi\rangle_L^{(>j_c)}=\langle \Pi\rangle_{\rm rem}+C_\Pi^{(<)}\,,
\ee
where $C_v^{(<)}$ and $C_\Pi^{(<)}$ are the constants of Eq.~\eqref{eq:CvCPi} with the $\eta_n$-integral stopped at $\eta_*$.

For the remnant part, we again separate
\begin{equation}
    \begin{aligned}
        \label{eq:potentials_rem_piecewise}
\left<v\right>_{\rm rem}
& =
\Theta(2L-\Delta\eta)\,
\left<v\right>_{\rm rem}^{(<)}
+
\Theta(\Delta\eta-2L)\,
\left<v\right>_{\rm rem}^{(>)},\\
\left<\Pi\right>_{\rm rem}
& =
\Theta(2L-\Delta\eta)\,
\left<\Pi\right>_{\rm rem}^{(<)}
+
\Theta(\Delta\eta-2L)\,
\left<\Pi\right>_{\rm rem}^{(>)},
    \end{aligned}    
\end{equation}
to distinguish between cases with or without active full overlap branch. For $\Delta\eta < 2L$ all bubbles lie in the partial overlap branch, and at any nucleation time the nucleation distance is integrated between $\tilde d_*$ and $L+R_n$,
\begin{align}
\left<v\right>_{\rm rem}^{(<)}
& =
-\frac{\mathcal H}{\bar\rho+\bar p}\,\frac{\pi}{4\,a(\eta)L^3}
\int_{-\infty}^{\eta_*}\!\td\eta_n\,\mu_n \notag\\
&\times \int_{\tilde d_\star(\eta_n)}^{L+R_n}\!\td\tilde d\;\tilde d\,(R_n+L-\tilde d)^2
\left[\tilde d^{\,2}+2\tilde d(R_n+L)-3(R_n-L)^2\right],
\label{eq:v_potential_rem_po}\\
\left<\Pi\right>_{\rm rem}^{(<)}
& =
\frac{\mathcal H^2}{\bar\rho+\bar p}\,
\frac{\pi}{40\,a(\eta)L^3}
\int_{-\infty}^{\eta_*}\!\td\eta_n\,
\frac{\mu_n}{R_n} \notag\\
&\times \int_{\tilde d_\star(\eta_n)}^{L+R_n}\!\td\tilde d\;
\tilde d\,(L+R_n-\tilde d)^3\,
\mathcal I_\Pi(L,R_n,\tilde d)\,.
\label{eq:Pi_potential_rem_po}
\end{align}
with $\mathcal{I}_\Pi(L,R_n,d) = d^3 + 5(L-R_n)^3 + 3d^2(L+R_n) - d\bigl(9L^2 - 12L R_n - R_n^2\bigr)$ defined in Eq.~\eqref{eq:I_Pi_kernel_def}.
In the opposite ($\Delta \eta > 2L$) case, the partial overlap branch spans the range $[R_n-L, R_n+L]$. Combined with the integral $\int_{\tilde d_*}^{R_n-L}\,\td\tilde d \,\tilde d^{\,2} L^3$ or $\int_{\tilde d_*}^{R_n-L}\,\td\tilde d \,\tilde d^{\,2} L^3(5R_n^2 - 3L^2 -5\tilde d^{\,2})$ for bubbles fully overlapping $\mathcal D_L$, this gives
\begin{align}
\left<v\right>_{\rm rem}^{(>)}
& =
-\frac{\mathcal H}{\bar\rho+\bar p}\,\frac{4\pi}{3\,a(\eta)}
\int_{-\infty}^{\eta_*}\!\td\eta_n\,\mu_n(R_n^3 - \tilde d_*^{\,3}),
\label{eq:v_potential_rem_fo}\\
\left<\Pi\right>_{\rm rem}^{(>)}
& =
\frac{\mathcal H^2}{\bar\rho+\bar p}\,
\frac{2\pi}{15\,a(\eta)}
\int_{-\infty}^{\eta_*}\!\td\eta_n\,
\frac{\mu_n}{R_n}\left[3\tilde d_*^{\,5} + \tilde d_*^{\,3}(3L^2-5R_n^2) + 2R_n^5\right] \,.
\label{eq:Pi_potential_rem_fo}
\end{align}
For $\Delta\eta>2L$ and with $C_v^{(<)}$ and $C_\Pi^{(<)}$ added as in Eq.~\eqref{eq:potentials_late_split}, these late potentials cancel the mean contribution of the bubbles that reached $\mathcal D_L$ before $\eta_*$, which all enclose it, as $\langle\nabla^2\Pi\rangle_{\rm rem}^{(>)}$ does in Eq.~\eqref{eq:Pi_rem_regime2_prev}.

%% ---------------------------------------------------------------------
\section{Continuation of the tail}
\label{app:tail}

The survival $P(>x)$ is measured down to about one history in the sample per given $x$, which at most rates is reached well below the threshold $x=1$, Fig.~\ref{fig:survival}. The abundance, Eq.~\eqref{eq:beta_by_parts}, needs $P(>x)$ at $x\geq1$, so the measured tail must be continued. The data single out no functional form, so we carry four that bracket the plausible decays, fit them to the same sample of histories, and read the uncertainty off their spread. The continuations are
\bea \label{eq:tail_forms}
    S_{\rm exp}(x) &= A\,e^{-\lambda x} \,, && \text{exponential,}\\
    S_{\rm comp}(x) &= A\,e^{-(x/x_0)^{c}} \,, && \text{compressed exponential,}\\
    S_{\rm gauss}(x) &= A\,e^{-\lambda_2 x^{2}} \,, && \text{Gaussian,}\\
    S_{\rm DF2}(x) &= N\,\Gamma(1/b)\,\bigl[\,\Theta(u-1)\,Q_b+\Theta(1-u)\,(2-Q_b)\,\bigr] \,, && \text{double exponential.}
\eea
The compressed exponential is the form of the main text, Eq.~\eqref{eq:S_comp}, whose prefactor is the measured $A=P(>0)$. The other prefactors are fitted. The double exponential is the survival of the density of Ref.~\cite{Lewicki:2024ghw}, generalised from $b=2$,
\be \label{eq:DF2_density}
    f_{\rm DF2}(x)\propto\exp\Bigl[\tfrac{\epsilon}{2}(x-\mu)-\lambda\,|1-u|^{b}\Bigr]\,,\qquad u=e^{\epsilon(x-\mu)/2}\,,
\ee
with $Q_b\equiv Q\bigl(\tfrac1b,\lambda|1-u|^{b}\bigr)$ and $Q$ the regularised upper incomplete gamma function. Its far tail, $\exp(-\lambda u^{b})$, is a double exponential in $x$. Down to $x=1$ the exponential decays the slowest and the Gaussian the fastest, so the four bracket the continuation rather than compete to be the right one.

Only the exponential gives the abundance in closed form. With the bracket of Eq.~\eqref{eq:Mcrit_linear} set to one, Eq.~\eqref{eq:beta_by_parts} gives
\be
\beta(L_{\rm max})\;=\;\mathcal K\,\bar\delta_c^{\,\gamma_{\rm c}}\,A\,
\Gamma(1+\gamma_{\rm c})\,\lambda^{-\gamma_{\rm c}}\,e^{-\lambda}\,.
\label{eq:beta_exp_closed}
\ee
The abundance falls as $e^{-\lambda}$, exponentially in the decay rate of the tail, which is why the continuation dominates the uncertainty at fast rates. The figures evaluate Eq.~\eqref{eq:beta_by_parts} in full. 

\begin{figure}
\centering\includegraphics[width=\textwidth]{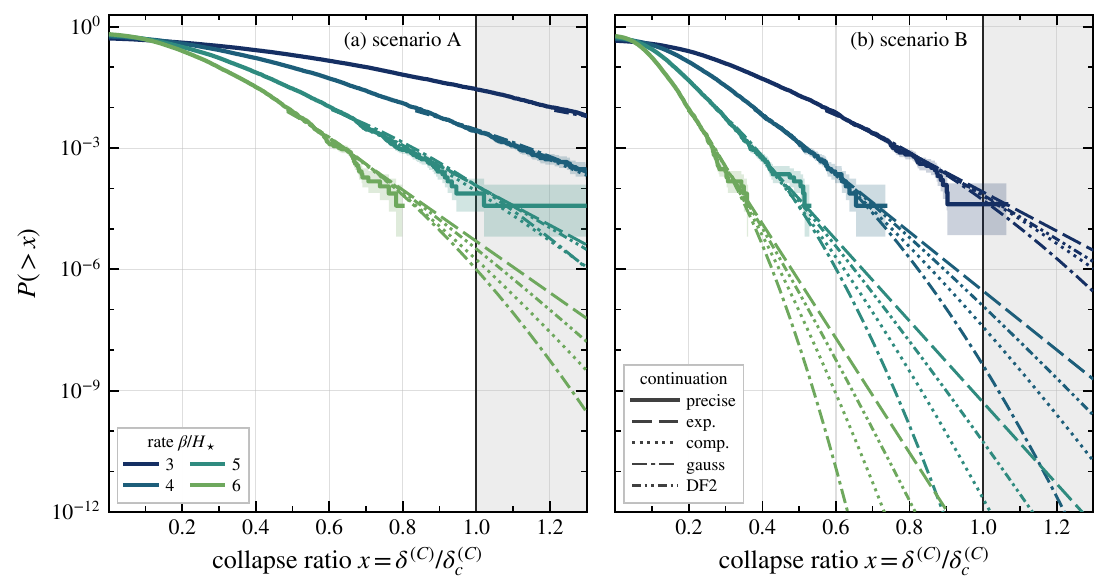}
\caption{The measured survival $P(>x)$ of the precise estimate (solid, with its $1\sigma$ binomial uncertainty band) and its four continuations of Eq.~\eqref{eq:tail_forms}, fitted jointly over the rates, Eq.~\eqref{eq:joint_fit}, in scenario~A (a) and~B (b), at $\beta/H_\star=3$ to $6$. PBHs form in the shaded region $x\geq1$.}
\label{fig:survival_forms}
\end{figure}

Fitted rate by rate, the continuation to $x=1$ carries a statistical error of up to several decades at the fast rates, and the abundance scatters from one rate to the next. We therefore fit all rates at once. Each form keeps one scale $x_{0,\beta}$, fitted at each rate, and its other parameters $\boldsymbol\theta$ vary linearly with the rate,
\be \label{eq:joint_fit}
    S_\beta(x)=S\bigl(x;\,x_{0,\beta},\,\boldsymbol\theta_0+\boldsymbol\theta_1\,\beta/H_\star\bigr)\,.
\ee
The scale is $x_0$ of $S_{\rm comp}$, $1/\lambda$ of $S_{\rm exp}$, $\lambda_2^{-1/2}$ of $S_{\rm gauss}$ and $1/\epsilon$ of $S_{\rm DF2}$. The linear parameters are the exponent $c$ of $S_{\rm comp}$, $\ln A$ of $S_{\rm exp}$ and $S_{\rm gauss}$, and $\ln N$, $\epsilon\mu$, $\ln\lambda$ and $b$ of $S_{\rm DF2}$. With its measured prefactor, the compressed exponential is a straight line in $\ln x$,
\be \label{eq:joint_comp}
    \ln\Bigl[-\ln\frac{P(>x)}{P(>0)}\Bigr]=c_\beta\,\ln\frac{x}{x_{0,\beta}}\,,\qquad c_\beta=c_0+c_1\,\beta/H_\star\,,
\ee
with the parameters of Table~\ref{tab:joint_fit}.

Equation~\eqref{eq:joint_comp} and the logarithms of $S_{\rm exp}$ and $S_{\rm gauss}$ are fitted by linear least squares, each history one point, in a window common to the precise and fast estimates. It runs from $P(>x)=10^{-2}$ up to the most extreme precise history, covering the $1\%$ of histories with the largest $x$. $S_{\rm DF2}$ is fitted to the whole survival. Statistical errors come from resampling the histories with replacement and repeating the fit. This continuation reproduces the measured $P(>1)$ wherever the data reach $x=1$, while the same form fitted from $x=0$ overestimates it by up to an order of magnitude.

For the mass function, Fig.~\ref{fig:psi_mass_function}, each band of $L_{\rm max}$ holds too few histories for this window, and is fitted on its $10\%$ with the largest $x$, with one exponent shared by the bands of a rate.

Figure~\ref{fig:survival_forms} shows the four continuations on the measured survival of both scenarios, and Table~\ref{tab:tail_fits} lists the abundance each implies, for both estimates. At the slowest rate the four forms agree, since the data nearly reach the threshold. At faster rates the measurement ends further below $x=1$ and the forms fan out, with the exponential above and the Gaussian below the compressed exponential. They spread far more than the precise and fast estimates differ, so the continuation, not the estimator, sets the uncertainty.

\begin{table}
\centering
\renewcommand{\arraystretch}{1.15}
{
\begin{tabular}{@{}c cccc cccc@{}}
\hline
 & \multicolumn{4}{c}{precise, $2.5\times10^{4}$ histories per rate} & \multicolumn{4}{c}{fast, $10^{6}$ histories per rate}\\
\cline{2-5}\cline{6-9}
$\beta/H_\star$ & exp. & comp. & gauss & DF2 & exp. & comp. & gauss & DF2\\
\hline
$3$ & $-4.22$ & $-4.34$ & $-4.47$ & $-4.31$ & $-5.10$ & $-5.51$ & $-5.73$ & $-5.42$\\
$4$ & $-6.73$ & $-7.68$ & $-8.68$ & $-7.13$ & $-8.19$ & $-10.27$ & $-11.70$ & $-10.29$\\
$5$ & $-9.54$ & $-11.99$ & $-15.26$ & $-10.55$ & $-11.74$ & $-16.93$ & $-21.53$ & $-17.17$\\
$6$ & $-13.67$ & $-19.10$ & $-29.10$ & $-15.73$ & $-15.97$ & $-26.06$ & $-37.60$ & $-25.73$\\
$7$ & $-17.94$ & $-27.25$ & $-47.75$ & $-21.00$ & $-20.83$ & $-37.65$ & $-62.27$ & $-37.69$\\
$8$ & $-22.91$ & $-37.53$ & $-75.36$ & $-27.09$ & $-26.02$ & $-50.73$ & $-96.11$ & $-48.85$\\
\hline
\end{tabular}}
\caption{Abundance $\log_{10}\beta_{\rm PBH}$ of scenario~B, Eq.~\eqref{eq:beta_tot}, for the four continuations of Eq.~\eqref{eq:tail_forms} fitted jointly over the rates, Eq.~\eqref{eq:joint_fit}, with the precise and fast estimates. Each column is one continuation, fitted as described above.}
\label{tab:tail_fits}
\end{table}

\begin{table}
\centering
\renewcommand{\arraystretch}{1.15}
\begin{tabular}{@{}c cc cc@{}}
\hline
 & \multicolumn{2}{c}{scenario A} & \multicolumn{2}{c}{scenario B}\\
\cline{2-3}\cline{4-5}
$\beta/H_\star$ & $P(>0)$ & $x_{0,\beta}$ & $P(>0)$ & $x_{0,\beta}$\\
\hline
$3$ & $0.517$ & $0.477$ & $0.454$ & $0.226$\\
$4$ & $0.576$ & $0.324$ & $0.506$ & $0.147$\\
$5$ & $0.625$ & $0.234$ & $0.549$ & $0.105$\\
$6$ & $0.654$ & $0.187$ & $0.588$ & $0.074$\\
$7$ & $0.693$ & $0.151$ & $0.616$ & $0.057$\\
$8$ & $0.716$ & $0.123$ & $0.644$ & $0.044$\\
\hline
$c_0$, $c_1$ & \multicolumn{2}{c}{$1.419$, $0.0176$} & \multicolumn{2}{c}{$1.492$, $-0.0086$}\\
\hline
\end{tabular}
\caption{Joint fit of the compressed exponential, Eq.~\eqref{eq:joint_comp}, to the precise estimate: the measured prefactor $P(>0)$ and the scale $x_{0,\beta}$ fitted at each rate, and the two coefficients of the exponent $c_\beta=c_0+c_1\,\beta/H_\star$ shared by the rates.}
\label{tab:joint_fit}
\end{table}

\begin{table}
\centering
\renewcommand{\arraystretch}{1.18}
\small
\begin{tabular}{@{}l@{\ \ }>{\raggedright\arraybackslash}p{0.36\textwidth}@{\quad}l@{\ \ }>{\raggedright\arraybackslash}p{0.36\textwidth}@{}}
\hline
Symbol & Meaning & Symbol & Meaning\\
\hline
\multicolumn{4}{@{}l}{\rule{0pt}{2.6ex}\textbf{Background and transition}}\\[1pt]
$\eta$, $t$ & conformal time, cosmic time in units of $H_\star^{-1}$ & $\mathcal H$ & $a'/a$, comoving Hubble rate\\
$\Gamma$, $\beta$ & nucleation rate and its growth rate, Eq.~\eqref{eq:Gamma} & $H_\star$ & Hubble rate at $t=0$, Eq.~\eqref{eq:Gamma}\\
$\Delta V$ & vacuum energy gap, Eq.~\eqref{eq:L_thin_wall} & $\sigma$ & wall surface tension, Eq.~\eqref{eq:L_thin_wall}\\
$\bar F$ & false-vacuum fraction, Eq.~\eqref{eq:F_bkg} & $M_{\rm P}$ & reduced Planck mass, Eq.~\eqref{eq:Friedmann}\\
$t_{\max}$ & time at which $\mathcal H$ is largest, Eq.~\eqref{eq:tmax_def} & $\mathcal H_{\max}$ & $\mathcal H(t_{\max})$, Eq.~\eqref{eq:tmax_def}\\
$T_{\rm reh}$ & reheating temperature, Eq.~\eqref{eq:MH_of_L} & $M_\star$ & horizon mass at $H=H_\star$, Eq.~\eqref{eq:MH_of_L}\\
\multicolumn{4}{@{}l}{\rule{0pt}{2.6ex}\textbf{Bubbles and coarse-graining}}\\[1pt]
$R_j$, $\gamma_j$ & comoving radius and Lorentz factor of bubble $j$, Eqs.~\eqref{eq:Rapprox} and~\eqref{eq:EOM_wall} & $\gamma_{ab}$ & induced metric on the wall, Eq.~\eqref{eq:Nambu_Goto_app} (appendices)\\
$\eta_j$, $\tilde\eta_j$ & nucleation time of bubble $j$ and time at which it first reaches $\mathcal D_L$, Eq.~\eqref{eq:eta_entry} & $d_j$ & distance of its nucleation point from the centre of $\mathcal D_L$, Eq.~\eqref{eq:D_eq}\\
$\mathcal D_L$ & comoving ball of radius $L$, Eq.~\eqref{eq:spatial_avg} & $\langle\cdot\rangle_L$ & volume average over $\mathcal D_L$, Eq.~\eqref{eq:spatial_avg}\\
$F_L$ & false-vacuum fraction in $\mathcal D_L$, Eq.~\eqref{eq:Fk} & $\bar N_L$ & expected bubble count in $\mathcal D_L$, Eq.~\eqref{eq:Nkbar}\\
$j_c$ & number of bubbles tracked individually, Eq.~\eqref{eq:F_L_split} & $t_L$ & horizon re-entry of $L$, Eq.~\eqref{eq:tL_general}; of $L_{\rm max}$ in Sec.~\ref{sec:pbh_abundance}\\
\multicolumn{4}{@{}l}{\rule{0pt}{2.6ex}\textbf{Perturbations}}\\[1pt]
$\Phi$, $\Psi$ & potentials in Newtonian gauge, Eq.~\eqref{eq:metric_Newtonian} & $v$, $\Pi$ & potentials of velocity and anisotropic stress, Eq.~\eqref{eq:vPi_decomp}\\
$\delta^{(N)}$, $\delta^{(C)}$ & Newtonian and comoving density contrasts, Eq.~\eqref{eq:gauge_rel} & $q$ & momentum density, Eq.~\eqref{eq:Euler}\\
$\mathcal R$ & comoving curvature perturbation, Eq.~\eqref{eq:R_def} & $\sigma^2_{\mathcal R}$, $\mathcal P_\mathcal R$ & its variance on $\mathcal D_L$ and its power spectrum, Eqs.~\eqref{eq:sigmaR_def} and~\eqref{eq:sigmafromP}\\
\multicolumn{4}{@{}l}{\rule{0pt}{2.6ex}\textbf{Collapse and abundance}}\\[1pt]
$C_{\rm lin}$, $C$ & linear and non-linear compaction, Eq.~\eqref{eq:compaction_nl} & $f$ & maximal compaction, $2/3$ for radiation, Eq.~\eqref{eq:compaction_nl}\\
$L_{\rm max}$ & collapse scale, the $L$ maximising $C$, Eq.~\eqref{eq:Lmax_def} & $\mathcal Q$ & shape of the compaction profile, Eq.~\eqref{eq:q_shape}\\
$C_c$ & threshold on $C$, Eq.~\eqref{eq:egs_threshold} & $\delta$ & comoving density contrast on $L_{\rm max}$ at re-entry, equal to $C_{\rm lin}$, Eq.~\eqref{eq:C_delta_map}\\
$\delta_c$ & threshold on $\delta$, Eq.~\eqref{eq:dc_linear} & $\Delta$ & $C-C_c$, distance to the threshold, Eq.~\eqref{eq:Mcrit_linear}\\
$x$ & ratio $\delta/\delta_c$, Eq.~\eqref{eq:ratio_def} & $P(>x)$ & fraction of histories above $x$, Eq.~\eqref{eq:S_comp}\\
$\bar\delta_c$ & mean of $\delta_c$ over the $5\%$ of histories with the largest $x$, Eq.~\eqref{eq:Delta_of_x} & $x_f$ & $2f/\bar\delta_c$, where the compaction is maximal, Eq.~\eqref{eq:beta_tot}\\
$\gamma_{\rm c}$, $\mathcal K$ & exponent of critical collapse, $0.36$, and prefactor $\simeq3$, Eq.~\eqref{eq:Mcrit} & $M_{L_{\rm max}}$ & horizon mass at re-entry of $L_{\rm max}$, Eq.~\eqref{eq:MH_of_L}\\
$\xi$ & mean of $[H(t_{L_{\rm max}})/H_\star]^{1/2}$ over the $1\%$ of histories with the largest $x$, Eq.~\eqref{eq:PBH_final} & $\bar M$ & single horizon mass $M_\star/\xi^2$, Eq.~\eqref{eq:psi_single}\\
$L_\star$, $x_\star$ & scale of the fast estimate and the ratio on it, Eq.~\eqref{eq:fast_subs} & $\beta_{\rm PBH}$ & mass fraction at formation, Eq.~\eqref{eq:beta_tot}\\
$\psi(M)$ & mass function, Eq.~\eqref{eq:psi_M} & $\Omega_{\rm PBH}$ & abundance today, Eqs.~\eqref{eq:Omega_PBH} and~\eqref{eq:PBH_final}\\
$f_{\rm PBH}$ & $\Omega_{\rm PBH}/\Omega_{\rm DM}$, Eq.~\eqref{eq:PBH_final} & & \\
\hline
\end{tabular}
\caption{Recurring symbols, grouped by topic, with the equation where each is introduced. A bar marks a background value or a mean over histories, and $\langle\cdot\rangle_L$ the average over the comoving ball $\mathcal D_L$.}
\label{tab:notation}
\end{table}

\clearpage

\bibliographystyle{JHEP}
\bibliography{main}

\end{document}